\documentclass[12pt]{article}
\usepackage{graphicx} 
\usepackage{amsmath}
\usepackage{newtxtext,newtxmath}
\usepackage[letterpaper,textwidth=18.4cm]{geometry}
 \usepackage{bbold} 
 \usepackage{anyfontsize}
 
\renewenvironment{abstract}
	{\quotation}
	{\endquotation}

\date{}

\renewcommand\refname{References and Notes}

\makeatletter
\renewcommand{\fnum@figure}{\textbf{Figure \thefigure}}
\renewcommand{\fnum@table}{\textbf{Table \thetable}}
\makeatother

\usepackage{scicite}
\usepackage{url}

\usepackage{matlab-prettifier}
\usepackage{newtxtext,newtxmath}
\usepackage{chemformula} 
\usepackage[T1]{fontenc} 
\usepackage[font=small]{caption}
\usepackage[mathlines]{lineno} 
\usepackage{lipsum}
\usepackage{placeins}
\usepackage[acronyms,shortcuts]{glossaries}
\usepackage{amsmath}
\usepackage{textcomp}
\usepackage{gensymb}
\usepackage{float}
\usepackage{braket}
\usepackage{cleveref}
\usepackage{bbold}
\usepackage{nameref}
\usepackage{titletoc}

\usepackage{bibunits}
\defaultbibliographystyle{sciencemag}   
\defaultbibliography{science_template}            
\def\scititle{
   Fej\'er-Averaged Operator Fourier Sawtooth Expansion for Effective Hamiltonian Optimal Control
}
\title{\bfseries \boldmath \scititle}

\author{
	Thomas S. Untidt$^{1\ast}$,  \and José P. Carvalho$^{1}$, \and Anders B. Nielsen$^{1}$,  \and 
	Niels Chr. Nielsen$^{1\ast}$ \and
    \\
	\small$^{1}$ Department of Chemistry, Aarhus University,  Gustav Wieds Vej 14, DK-8000 Aarhus C, Denmark\\	%
	\small$^\ast$Corresponding authors: Email: ncn@chem.au.dk and tu@chem.au.dk
}
\begin{document}
\begin{bibunit}

\maketitle

\begin{abstract} \bfseries \boldmath

Engineering effective Hamiltonians is central to quantum information processing and coherent spectroscopy. Current analytical approaches suffer from time-ordering complexities and limited convergence, while numerical matrix logarithms are computationally demanding and lack analytical derivatives for optimal control. Here, we introduce Fejér-Averaged SawTooth Effective Hamiltonian Theory (FAST-EHT) as a fast, accurate framework for this purpose. By pairing an operator-form Fourier sawtooth spectral decomposition with Fejér averaging, it yields a convergent description without timescale separation or tailored interaction frames. This inherently confines the extracted matrix logarithm to the proper linear vector space, ensuring physically valid Hamiltonians at all expansion orders. Evaluating purely via efficient matrix multiplications, FAST-EHT provides exact, low-cost analytical derivatives while circumventing numerical instabilities. We demonstrate this new method by designing broadband nuclear magnetic resonance (NMR) inversion pulses and pulsed dynamic nuclear polarization (DNP) sequences, achieving exceptional convergence and numerical stability while setting new experimental benchmarks in both areas.

\end{abstract}

\textbf{Teaser:} High-precision effective Hamiltonians with analytical derivatives for efficient quantum optimal control is established using operator Sawtooth Fourier and the Fej\'er-Averaged Fourier Sawtooth expansions.

\section{INTRODUCTION}
\label{sec:Introduction}
Many modalities of quantum information technology rely on, or may strongly benefit from, accurate description and control of the effective Hamiltonian of the quantum system. This applies in particular, but not exclusively, to quantum systems controlled by unitary transformations where the system propagator relates to the Hamiltonian via an exponential mapping. Notable examples include low-energy qubits and quantum many-body systems \cite{Schrieffer_Wolff_1966,BRAVYI20112793}, superconducting quantum processors \cite{Blais_2004,Blais_2021,Consani_2020}, trapped-ion quantum computing \cite{Molmer_Sorensen_1999,Sorensen_Molmer_2000}, quantum simulation and Hamiltonian engineering \cite{Goldman_2014,Bukov04032015,Blatt:2012aa}, quantum error correction and logical qubits \cite{Kempe_2006,Puri:2017aa}, and coherent spectroscopy methods \cite{AHT,Van_Vleck_1929,Magnus,Maricq_1982} with the latter being intrinsic in some of the most powerful analytical tools ever invented. Taking the constantly evolving modalities of  spectroscopy as the example proceeded with in this work, methods like nuclear magnetic resonance (NMR) \cite{Ernst-book}, magnetic resonance imaging (MRI), electron-paramagnetic resonance (EPR) \cite{Jeschke_book}, and lately their hybrid dynamic nuclear polarization (DNP) strongly rely on quantum control realized using different variants of average (or effective) Hamiltonian theory\cite{AHT} which intrinsically relate to the Baker-Campbell-Haussdorf (BCH)\cite{baker,campbell,hausdorff} and Magnus\cite{Magnus} expansions. The underlying methodological process is often referred to as coherent averaging, which has been used with particular success in NMR spectroscopy and associated magnetic resonance imaging (MRI), which by Nature is blessed by relatively long-lived coherences and spin states with the spin dynamics often being well described by unitary evolution. In such cases, the effective Hamiltonian provides direct physical insight into quantum evolution in terms of the effective fields of the quantum system.

\begin{figure}
    \centering
    \includegraphics[width=0.8\linewidth]{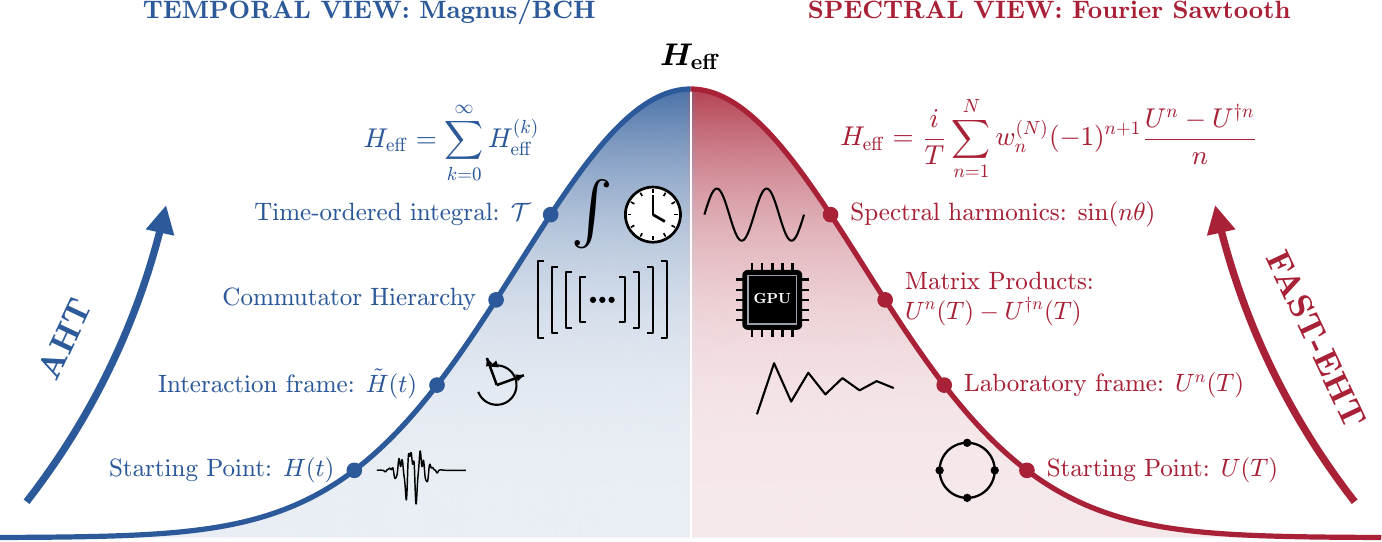}
    \caption{\textbf{Temporal and spectral effective Hamiltonian expansions.} Left: Average Hamiltonian Theory (AHT), Magnus, and BCH approaches start from the time-dependent Hamiltonian $H(t)$ and construct $H_{\text{eff}}$ via time-ordered integration and nested commutator hierarchies. Convergence is restricted to sufficiently short periods or weak driving. Right: The operator Fourier sawtooth expansion starts directly from the unitary propagator $U(T)$, whose eigenvalues lie on the complex unit circle, reconstructing $\log U(T)$ from propagator powers and spectral harmonics $\sin(n\theta)$. Matrix multiplications yield a hardware-friendly  structure that remains valid across the spectrum away from the $\pm\pi$ branch cut. The use of Fejér averaging suppresses Gibbs oscillations. 
    }
    \label{Fig:fig1}
\end{figure}

Effective Hamiltonian theory (EHT) based on the Magnus expansion \cite{Magnus} was introduced to NMR in the late sixties by Haeberlen and Waugh\cite{AHT} as a coherent averaging tool to analyze complicated multiple-pulse experiments and systematically design experiments removing undesired interactions to highest possible order. The underlying principle is a time-ordered collection of terms which convergence depends on the size of their contributions to the spin system Hamiltonian as well as time modulations of external manipulations \cite{AHT,Maricq_1982}. To cope with more complicated time dependencies, methods like the semi-continuous BCH expansion\cite{scBCH}, various variants of Floquet theory\cite{Shirley,Floquet_review_vega,IVANOV202117}, and lately single-spin vector effective Hamiltonian theory (SSV-EHT)\cite{shankar,SSV-EHT,SVEHT_EEHT} have been introduced. While the latter, in particular, may improve convergence, they all rely on a time ordered expansion as illustrated in the left-hand side of Fig. \ref{Fig:fig1}. With this comes considerations on convergence that critically depends on significant magnitude differences between desired and undesired terms to be handled by demodulation of the Hamiltonian in appropriate interaction frame(s). This challenge was solved by the introduction of Exact Effective Hamiltonian Theory (EEHT) \cite{EEHT,EEHT2} which through exploitation of the Cayley-Hamilton theorem\cite{Caley,horn_johnson_1985} provides exact analytical solutions and removed the convergence issue as well as the dependency on the establishment of an appropriate interaction frame. 
The remaining challenge is that EEHT requires determining the propagator's eigenvalues, which limits its practical use to  low-dimensional spin systems and complicates gradient-based optimal control.
 
Numerical insight into the effective Hamiltonian may alternatively be obtained directly be taking the matrix logarithm to the propagator $U$, i.e., $H_{\text{eff}}=i \log(U)/T$ where $T$ represents the time interval over which $H_{\text{eff}}$ is effective. This is efficient, in particular when finely discretized in time, but it has the distinct disadvantages that ($i$) analytical insight into the various Hamiltonian components may be lost, ($ii$) that the matrix logarithm is a relative expensive numerical operation, and ($iii$) when used for optimization,  in particular relating to optimal control optimization with many variables, it may be difficult to establish a stable gradient. 
To overcome these limitations and avoid the eigenvalue challenge of EEHT, we here introduce operator variants of the 
so-called Fourier Sawtooth expansion and  the related operator form of the Fej\'er-averaged Fourier Sawtooth expansion \cite{Fejer:1903aa} as a highly efficient means to establish convergent laboratory-frame high-order effective Hamiltonians
in a cost efficient manner without the need for computationally expensive matrix logarithm operations.
Henceforth the method will be referred to as FAST-EHT (Fejér-Averaged SawTooth - Effective Hamiltonian Theory). 
While the theory is completely general and applies to a much wider area of quantum control problems, we focus here on applying FAST-EHT to establish highly efficient optimal control \cite{Control_review}, critically relying on convergence and analytical derivatives for fast optimization.
The power of FAST-EHT will be demonstrated by developing broad-band pulsed DNP and liquid-state NMR broadband inversion pulses with exceptional performance.

\section{RESULTS}

In the first part of this section (subsections 2.1 to 2.3), we present the derivation and essentials of the operator Fourier Sawtooth  and Fej\'er-averaged  Fourier Sawtooth expansions for efficient calculation of effective Hamiltonians (formulated as $\log U$) and analytical gradients critical for time-efficient optimal control optimization. The latter involves specific optimization of individual (or linear combinations) of Hamiltonian components as well as optimization of a figure of merit function balancing bilinear and linear Hamiltonian terms in SU(4) relevant establishment of broadband resonances for polarization transfer in coupled spin-1/2 systems. Both may form a central ingredient in effective Hamiltonian optimal control \cite{OCEffHam,rCW_EEHT_DNP} which for complex quantum systems proves to be highly beneficial relative to the more widespread state-to-state optimal control  \cite{grape,OCsolid,SIMPSONOC,OCKuprov,Control_review}.  
To establish the right perspective already at this point, we note that the operator Fourier Sawtooth and Fejér-averaged Fourier Sawtooth methods adopt an operator-spectral view (right-hand side of Fig. \ref{Fig:fig1}), in contrast to time-ordered temporal expansions (Magnus, BCH, and SSV-EHT) or the intra-cycle frequency-sideband expansions of Floquet theory. Here, the term spectral refers strictly to the eigenvalue spectrum of the propagator $U(T)$ on the complex unit circle, with $\log U(T)$ reconstructed through a Fourier series over the phases of its eigenvalues. Importantly, however, the method never requires diagonalizing $U(T)$ or explicitly computing its eigenvalues. The matrix polynomial acts implicitly across the entire spectrum at once via powers $U^n(T)$ and $U^{\dagger n}(T)$, enabling hardware-friendly matrix multiplications and smooth, degeneracy-safe analytical derivatives.

In the second part of this section (subsections 2.4 to 2.7), we demonstrate the application of the operator Fourier Sawtooth and Fejér-averaged Fourier Sawtooth expansions in optimal control optimization of effective Hamiltonians for spin-1/2 radio-frequency (RF) universal rotation broadband pulses in SU(2) and broadband  DNP pulse sequences for transfer of electron-spin polarization to nuclear spin polarization in SU(4). These examples  demonstrate broadband capabilities significantly exceeding what have been reported  earlier using optimal control or other development procedures. Importantly, this reinforce the immense value of, and the need for, exact effective Hamiltonians and analytical gradients. Along with much more efficient advanced pulse sequence design comes the additional benefit of analytical insight through well-defined effective Hamiltonians (or effective fields) - being a key reporter on physical function and potential errors where analytical insight may be key for further improvement.

\subsection{The operator Fourier Sawtooth expansion}
 
The classical Fourier Sawtooth expansion for a real angle $\theta \in (-\pi, \pi)$ is 
given by the formula 
\begin{equation}
\theta = 2 \sum_{n=1}^{\infty} (-1)^{n+1} \frac{\sin(n\theta)}{n} \quad ,
\label{Eq:saw}
\end{equation} 
which by applying Euler's identity, $\sin(n\theta) = \frac{1}{2i} (e^{in\theta} - e^{-in\theta})$, can be recast into its complex exponential form 
\begin{equation}
i \theta =  \sum_{n=1}^{\infty} (-1)^{n+1} \frac{ e^{in\theta} - e^{-in\theta} }{n} \quad .
\label{Eq:saw1m}
\end{equation}
Because any point $z$ on the complex unit circle can be parameterized as $z = e^{i\theta}$, its principal logarithm is exactly $\log z = i\theta$. Consequently, Eq. (\ref{Eq:saw1m}) establishes a direct harmonic expansion for the complex logarithm, providing the mathematical foundation necessary to transition into the operator formalism.

The scalar Fourier Sawtooth expansion may be readily generalized into operator form for any unitary transformation. Because unitary matrices are normal, the spectral theorem guarantees they are unitarily diagonalizable, with all eigenvalues strictly confined to the complex unit circle as sketched in Fig. \ref{Fig:fig1}. By mapping the real scalar angles of the basic Fourier series directly to these eigenphases, the expansion naturally extends to the matrix domain. As explicitly derived in the Supplementary Materials Text, this spectral mapping yields the central exact operator Fourier Sawtooth expansion
\begin{equation}
 \log U =  \sum_{n=1}^{\infty} (-1)^{n+1} \frac{ U^n - {U^\dagger}^n }{n} \quad  .
 \label{Eq:SawU}
\end{equation}
Importantly, the full Hermitian conjugate portion is obtained for free at the very end by simply subtracting the conjugate transpose of the final accumulated sum of the $U^n$ terms. 
In numerical implementations, we truncate the expansion in Eq. (\ref{Eq:SawU}) at a finite upper limit $N$, hereafter referred to as the expansion order.
For the examples presented herein $N$ around $10$ proves sufficient, which, through efficient matrix polynomial evaluation techniques, requires only 5 matrix multiplications (\textit{vide infra}).

We note that all terms in the expansion are skew-Hermitian, i.e.,
$
(  U^n - {U^\dagger}^n)^\dagger=-(  U^n - {U^\dagger}^n)$,
implying each term in the series belongs to the 
Lie algebra.  In a numerical optimization context this constraint is extremely important as the gradient updates will never leave the Lie algebra. 
In contrast, in the classical Mercator series (Taylor expansion for the natural logarithm) for the $\log$ function every term is not skew-Hermitian. This may cause drift outside the Lie algebra in numerical optimizations resulting in non-physical solutions with Hamiltonians not conforming with unitary evolution and thereby is practically impossible to realize.
Also, unlike the Mercator series, which is a local representation close to the identity, the operator Fourier Sawtooth expansion is not restricted by this constraint. Instead, its domain is determined by the branch cut of the principal logarithm. As long as the unitary matrix do not have eigenvalues equal to $-1$ the operator Fourier Sawtooth expansion converges to $\log U$. If one or more eigenvalues equal $-1$, the series remains convergent but returns zero corresponding to the midpoint of the Fourier discontinuity, and the resulting matrix cannot be identified with the principal logarithm.

\begin{figure}
    \centering
    \includegraphics[width=0.90\linewidth]{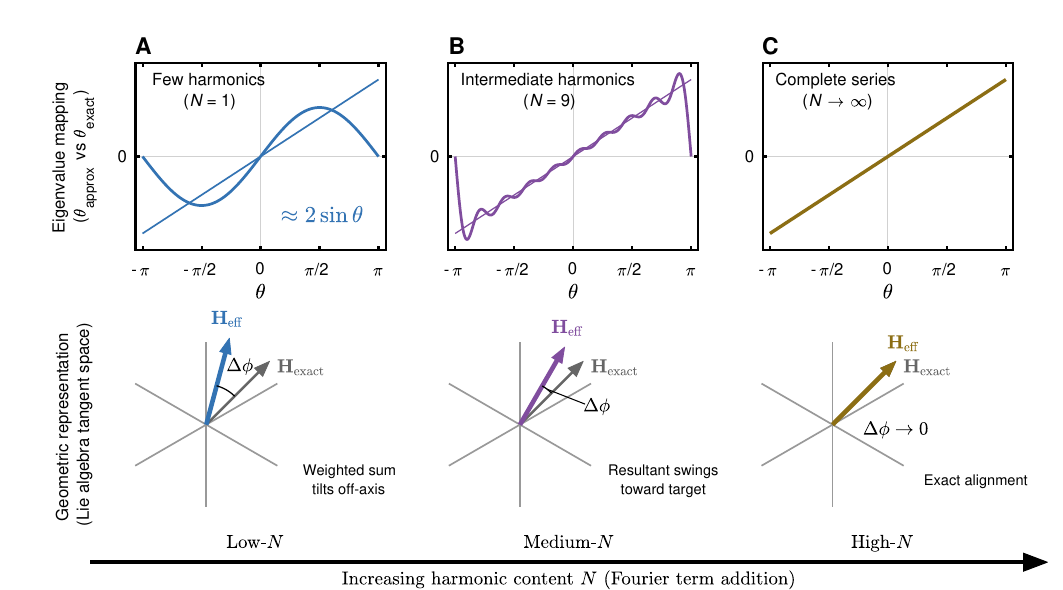}
    \caption{\textbf{Gradual refinement of the effective Hamiltonian by the operator Fourier Sawtooth expansion.} All the terms $U^n-U^{\dagger n}$ share the same eigenvectors (the skeleton) for all $n$, implying the operator Fourier Sawtooth expansion essentially fine-tunes the coefficients (the sharpness) to these directions by gradually adding higher harmonics of $U^n-(U^\dagger)^n$.}
    \label{Fig:fig2}
\end{figure}

To establish physical intuition, the operator Fourier Sawtooth expansion provides a multiscale representation of the effective generator. Its $n$'th term is constructed from the propagator after $n$ repeated cycles.
Every contribution is skew-Hermitian and therefore remains in the Lie algebra. The factor $1/n$ compensates for the increasing repetition number, while the alternating sign reconstructs the principal eigen-phase through the Fourier Sawtooth series.
The first term gives the leading coarse-grained direction of the effective evolution, whereas higher harmonics refine that description. Importantly, the expansion does not discover an unrestricted collection of new dynamical directions at higher order. All terms are functions of the same propagator and therefore act within the invariant spectral space already encoded in $U$. Repetition changes the weights of these channels through the factors $\sin(n\theta_j)$, where $\theta_j$ is the eigenphase associated with the $j$-th eigenvalue of $U$ such that $\lambda_j = e^{i\theta_j}$     , but it does not change the underlying spectral projectors.
This distinction is especially transparent in $SU(2)$, where every nonzero term is aligned with the same rotation axis. In larger systems, several invariant channels contribute, and their changing harmonic weights cause the direction of the partial sum to tilt as it converges towards $\log U$. The propagator may therefore be interpreted as performing a system audit: it determines the complete algebraic space in which the effective generator can reside, while the Fourier Sawtooth expansion progressively resolves the coordinates of $\log U$ within that space. The principle of the Fourier Sawtooth coefficient fine-tuning is illustrated in Fig. \ref{Fig:fig2}.

 A pulse in SU(2) provides  a textbook example: A rotation $U$ by an angle $\theta$ around an axis $\hat v$ is given by
\begin{equation}
    U = \cos\left(\frac{\theta}{2}\right)E - i \sin\left(\frac{\theta}{2}\right)(\hat{v} \cdot \vec{\sigma}) \quad ,
\end{equation}
where $\hat v$ is a unit vector, $\vec{\sigma}$ = $(\sigma_x,\sigma_y,\sigma_z)$ is the vector of Pauli matrices, and $E$ is the identity matrix. From this follows the  extension to 
$  U^n = \cos\left(\frac{n \theta}{2}\right)E - i \sin\left(\frac{n \theta}{2}\right)(\hat{v} \cdot \vec{\sigma})
$. 
Accordingly, the skew-Hermitian terms entering the Fourier Sawtooth expansion are $U^n - {U^\dagger}^n$  =  $-2 i \sin\left(\frac{n \theta}{2}\right)(\hat{v} \cdot \vec{\sigma})$,
leading to
\begin{equation}
 \log U =  \sum_{n=1}^{\infty} (-1)^{n+1} \frac{ U^n - {U^\dagger}^n }{n} =   -2 i \left(\sum_{n=1}^{\infty} \frac{(-1)^{n+1}}{n}  \sin\left(\frac{n \theta}{2}\right)\right)(\hat{v} \cdot \vec{\sigma})  
  = -i \frac{\theta}{2}(\hat{v} \cdot \vec{\sigma}) \quad  ,
\end{equation}
 revealing that the matrix logarithm is equivalent to a Fourier reconstruction of the rotation angle. 

\subsubsection{\textit{Gradient of the operator Fourier Sawtooth $\log U$}}

The operator Fourier Sawtooth expansion has the highly attractive property that it is possible to establish a gradient at low cost, which is exceedingly important in optimal control. Working in a setting where the full propagator is described by $m$ slices as 
$U=U_m U_{m-1} \cdots U_1$, the computational cost is dominated by the first-order derivative of the single-period propagator $U$ with respect to the control $c_i$. This involves finding the derivative of the individual $U_i$ slices with respect to the control variable $c_i$,  e.g., through the Wilcox  \cite{wilcox:1967aa} or the Van Loan \cite{VanLoan} formulation. This acts as the seed for a recursive construction. Once these  first-order gradients are available 
the gradients of all higher-order terms, $U^n$, follow directly through matrix multiplications alone. Thus, the expensive operator differentiation is performed only once. While the operator Fourier Sawtooth approach incurs the same initial computational cost as standard propagator-based optimal control methods, it subsequently exploits these baseline calculations via highly efficient matrix multiplications, yielding straightforward analytical derivatives directly in the attractive effective Hamiltonian space. 

Examining this in greater detail, the first-order gradient with respect to control parameter $c_i$ is given as
\begin{equation}
G_i^{(1)} = U_m \cdots U_{i+1} \frac{\partial U_i}{\partial c_i} U_{i-1} \cdots U_1 \quad .
\end{equation}
Evaluating $G_i^{(1)}$ for all $i$ is computationally inexpensive:  the prefix products $\{U_1, U_2 U_1, \dots, U_{m-1}\cdots U_2 U_1\}$ are already available in memory, while the remaining suffix products $\{U_m \cdots U_2, U_m \cdots U_3, \dots, U_m\}$ require only $m - 2$ additional matrix multiplications.

Using the product rule, a key observation is that the derivatives of higher powers of \(U\) are recovered using this simple 
linear recurrence for $n > 1$
\begin{equation}
G_i^{(n)}
= \frac{\partial U^n}{\partial c_i}=
G_i^{(1)}U^{n-1}
+
UG_i^{(n-1)}.
\end{equation}
The accumulated $U^n$ contribution to the gradient of the truncated Fourier Sawtooth expansion at order $N$ can then be assembled term-by-term as
\begin{equation}
G_i
=
G_i^{(1)}
-\frac12 G_i^{(2)}
+\cdots
+\frac{(-1)^{N+1}}{N}G_i^{(N)} \quad ,
\end{equation}
while the Hermitian-conjugate contribution is obtained essentially for free at the end, yielding the full gradient as $G_i - G_i^\dagger$.
The important consequence is that increasing the expansion order does not require new operator derivatives. Once $G_i^{(1)}$ and the powers $\{U,U^2,\ldots,U^N\}$ are available, each additional Fourier Sawtooth operator term incurs only a small and constant matrix-multiplication overhead. The gradient therefore scales linearly with expansion order, making high-order truncations, Fejér averaging, and other coefficient-based regularization schemes computationally inexpensive, as will be addressed below. This linear scaling represents a major algorithmic advantage, mapping a traditionally complex operator derivative into a highly efficient recursive loop. Furthermore, as detailed in the Supplementary Materials, this structural elegance extends to second-order optimization, where the exact Hessian is generated through an analogous recurrence relation. Included in the Supplementary Materials Text is a section detailing the physical intuition underlying this algebraic structure.
The recursive framework applies identically to systems with multiple control parameters per time slice (e.g., pulse amplitude and phase). 

\subsubsection{\textit{Computational acceleration via the Paterson-Stockmeyer Method}}

While the operator Fourier Sawtooth expansion provides an analytically differentiable representation of the effective generator, numerical evaluation requires truncation at a finite expansion order $N$. Sequential construction of the powers $U^2, \dots, U^N$ requires $N - 1$ dense matrix multiplications. For high expansion orders, this computational cost can be significantly reduced by evaluating the finite-order expansion using the Paterson-Stockmeyer  method \cite{PatersonStockmeyer1973}. While we have not experienced computational bottlenecks for the systems investigated in this work, this algorithmic adaptation provides a robust safeguard against potential scaling limitations.

\begin{figure}
    \centering
    \includegraphics[width=0.7\linewidth]{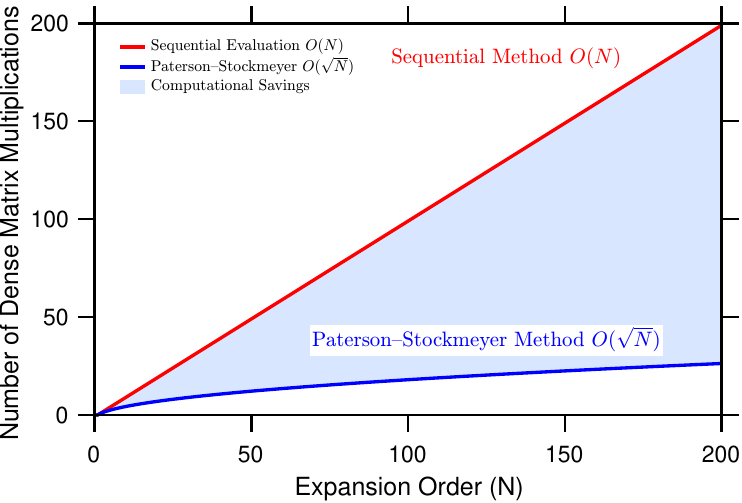}
    \caption{\textbf{Reduction of matrix evaluations using the Paterson-Stockmeyer method.} The number of dense matrix multiplications associated with sequential evaluation (red line) relative to Paterson-Stockmeyer evaluation (blue line) and the associated computational savings (shaded area) is given as function of the expansion order $N$.}
    \label{Fig:PS}
\end{figure}

By isolating the forward propagation terms, we define a matrix polynomial $P(U) = \sum_{n=1}^N c_n U^n$ of degree $N$, utilizing the standard operator Sawtooth coefficients $c_n = (-1)^{n+1}/n$. Because $P(U)$ is a standard matrix polynomial, the Paterson-Stockmeyer method can break the linear scaling of sequential evaluation by partitioning the polynomial into nested blocks separated by a base matrix $U^k$, utilizing an optimal step size of $k \approx \sqrt{N}$. This reduces the required number of dense matrix multiplications from $\mathcal{O}(N)$ to approximately $2\sqrt{N}$. In the Supplementary Materials, we explicitly illustrate how a degree-25 matrix polynomial can be evaluated using only 8 matrix multiplications, and a degree-100 polynomial with only 18, drastically outperforming standard sequential evaluation. The significant computations savings using the Paterson-Stockmeyer method is illustrated in Fig. \ref{Fig:PS}.

\subsection{Fej\'er-averaged operator Fourier Sawtooth Expansion}

Although the operator Fourier Sawtooth expansion converges to $\log U$, its finite-order truncations inherit the familiar Gibbs-type oscillations \cite{wilbraham1848,gibbs1899} of Fourier series. Near eigen-phases close to the branch points $\theta=\pm \pi$, the partial sums may converge non-uniformly and display oscillatory overshoot. A remedy is the Fej\'er averaging, which replaces a single truncation by the arithmetic mean of all lower-order truncations.

With the $N$'th order operator Fourier Sawtooth partial sum (i.e., $ \approx\log U$) defined as
\begin{equation}
S_N(U)
=
\sum_{n=1}^{N}
(-1)^{n+1}
\frac{U^n-{U^\dagger}^n}{n} \quad , 
\end{equation}
the  Fej\'er average is defined as $F_N(U)$ =
$\frac{1}{N+1} \sum_{n=0}^{N} S_n(U)$ noting that $S_0(U) \equiv 0$.
By exchanging the order of summation one obtains the Fej\'er-averaged operator Fourier Sawtooth expansion
\begin{equation}
F_N(U)
=
\sum_{n=1}^{N}
w_n^{(N)}
(-1)^{n+1}
\frac{U^n-{U^\dagger}^n}{n} \quad , 
\label{Eq:Fej\'erSaw}
\end{equation}
with  
the Fej\'er weights
$w_n^{(N)}$
=
$(N+1-n)/(N+1)$
decreasing linearly with order and thereby suppressing the high-frequency oscillations responsible for truncation artifacts. Mathematically, this linear weighting acts as an apodization function that dampens higher-order multi-cycle dynamics, guaranteeing uniform convergence and strictly eliminating the Gibbs phenomenon. Henceforth $n$ will be referred to as the averaging order.
The resulting reconstruction remains entirely within the Lie algebra since every basis element
\(
U^n-{U^\dagger}^n
\)
is skew-Hermitian.

A very important practical feature is that Fej\'er averaging introduces essentially no additional computational cost. The matrices $\{U,U^2,\ldots,U^N\}$
are already available from the Fourier Sawtooth calculation, and Eq.~(\ref{Eq:Fej\'erSaw}) merely replaces the coefficients
$(-1)^{n+1}/n$ 
with $w_n^{(N)}(-1)^{n+1}/n$.
No new matrix powers, commutators, or operator derivatives are required.
The same observation applies to the gradient. If
$G_i^{(n)}$
has already been constructed recursively, the Fej\'er-averaged gradient is obtained simply as
\begin{equation}
G_{i , \mathrm{Fej\acute er}}
=
\sum_{n=1}^{N}
w_n^{(N)}
\frac{(-1)^{n+1}}{n}
G_i^{(n)}.
\end{equation}
Consequently, the additional cost of Fej\'er smoothing is negligible: only the final scalar weights are modified.

\begin{figure}
    \centering
    \includegraphics[width=0.9\linewidth]{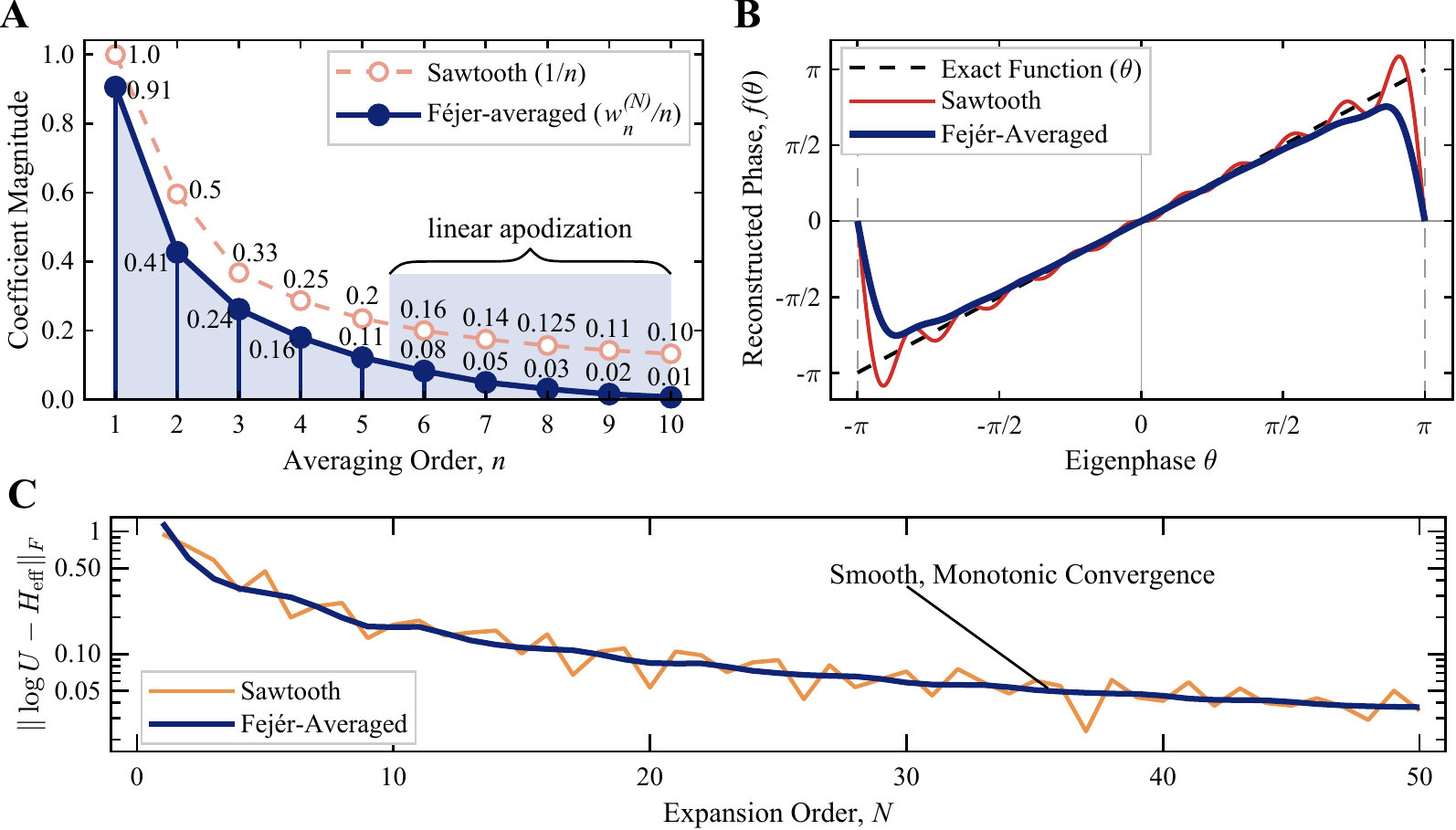}
    \caption{\textbf{Comparison of standard and Fejér-averaged operator Fourier sawtooth expansions.} 
\textbf{(A)} Expansion coefficient magnitudes for $N = 10$, comparing the standard sawtooth weights ($1/n$, coral) with the linearly apodized Fejér-averaged weights ($w_n^{(N)}/n$, blue). 
\textbf{(B)} One-dimensional phase reconstruction $f(\theta)$ for $N = 10$ against the exact $\log U$ limit (dashed), showing how Fejér averaging (blue) suppresses the Gibbs ringing of the standard sawtooth series (red) near $\theta = \pm\pi$. 
\textbf{(C)} Frobenius-norm error relative to the exact $\log U$ in $\mathrm{SU}(4)$ versus expansion order $N$, contrasting the strongly oscillatory convergence of the standard sawtooth expansion (orange) with the heavily damped, nearly monotonic convergence of the Fejér-averaged FAST-EHT expansion (blue). All calculations are based on a random propagator $U$ as given in Supplementary Materials Text.}
    \label{Fig:Fejer}
\end{figure}

From a signal-processing perspective, the operator Fourier Sawtooth expansion reconstructs $\log U$ through Fourier modes of increasing temporal extent, while Fej\'er averaging performs an automatic low-pass filtering of the reconstruction. The accessible dynamical directions identified in the first cycle remain unchanged; Fej\'er averaging merely alters how strongly the higher-order corrections contribute. The result is often a smoother and more rapidly convergent approximation to $\log U$, particularly for moderate expansion orders, as illustrated in Fig. \ref{Fig:Fejer}.

\subsection{Merits of the operator Fourier Sawtooth and Fej\'er-averaged Sawtooth Expansions}

The principal advantage of the operator Fourier Sawtooth and Fejér formulations is not the evaluation of $\log U$ itself, which can be obtained directly through standard matrix-logarithm routines, but rather the recursive and structure-preserving representation they provide. The expansion expresses the effective Hamiltonian entirely in terms of skew-Hermitian powers of the propagator, yielding in-expensive analytical derivatives, straightforward regularization through coefficient filtering, and a physically transparent decomposition into dynamically accessible channels. Fejér averaging further improves the convergence of finite-order expansions without requiring any additional matrix powers or derivative evaluations. For numerical optimal control, these properties make the expansion substantially more attractive than repeatedly evaluating the matrix logarithm and its Fréchet derivatives \cite{Frechet1906}.

\subsection{Convergence of the  Fourier Sawtooth expansion and the effect of Fejér averaging}

\begin{figure}
    \centering
    \includegraphics[width=0.90\linewidth]{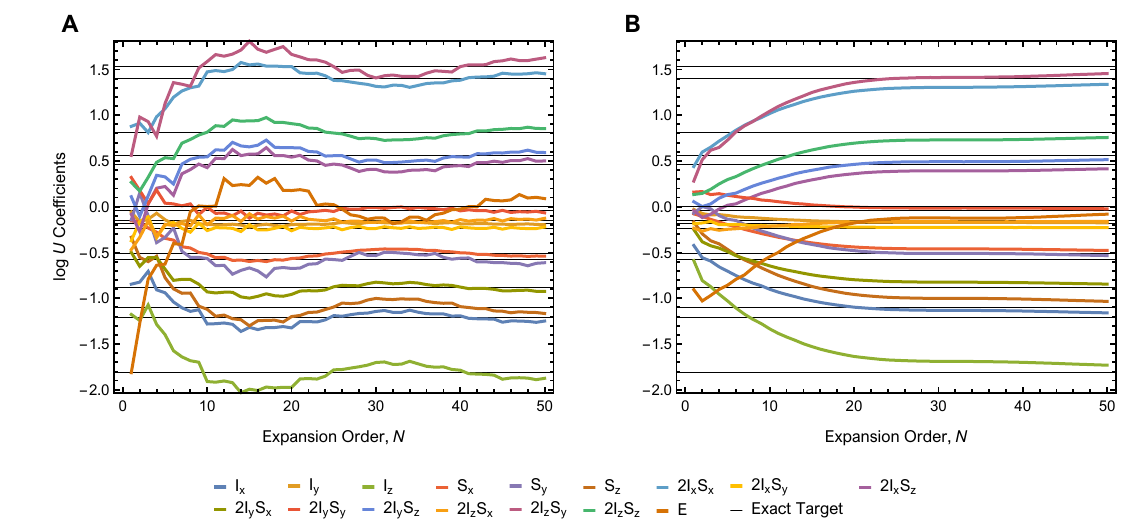}
    \caption{\textbf{Convergence of the operator Fourier Sawtooth expansions of a propagator in SU(4).} Imaginary parts of the expansion coefficients of $\log U$ in the Hermitian two-spin product-operator basis for (A) the standard Fourier sawtooth and (B) the Fejér-averaged Fourier sawtooth (FAST-EHT) expansions. Curves show the convergence toward a randomly generated exact $\log U \in \mathfrak{su}(4)$ (thin black horizontal lines) as a function of the number of expansion terms $N$. The propagator and the exact target Hamiltonian coefficients are given in Supplementary Materials Text.}
    \label{Fig:fig3}
\end{figure}

Before proceeding to numerical optimal control applications documenting the operational power of FAST-EHT, it is instructive to compare the convergence behaviors of the operator Fourier-Sawtooth and its extension with Fejér averaging. To illustrate this, we generated an arbitrary effective Hamiltonian in SU(4), representing a generic two-spin-1/2 system of the type commonly encountered in NMR, EPR, and DNP. Figure \ref{Fig:fig3} demonstrates the iterative reconstruction of $\log U$ from a Hamiltonian constructed using the complete basis of 15 orthogonal Cartesian product operators 
 each assigned a random real coefficient drawn from the interval $(-\pi, \pi)$.
It is clearly evident that both expansions converges towards the exact target (represented by solid lines) but also that the Fejér averaging effectively dampens the transient high-frequency oscillations characteristic of the abruptly truncated Fourier-Sawtooth series. This leads to smoother and more stable convergence. This smoothing is not merely a cosmetic improvement; it is highly advantageous for optimal control. Because the Fejér-averaged coefficients converge without un-physical ringing, the resulting optimization landscape is significantly better behaved. Consequently, the analytical derivatives extracted from this expansion are intrinsically more stable, preventing gradient-based algorithms from being derailed. 

 In this work, sufficient convergence was achieved at an expansion order of around $N = 10$ which in the presented cases represent a good compromise between accuracy and effort. Evaluating a matrix polynomial to this degree is highly efficient on modern computational architectures, relying exclusively on fast, hardware-optimized matrix multiplications as touched upon earlier. Notably, this reliance on pure matrix multiplication makes the formulation exceptionally robust. Unlike standard algorithms for computing the matrix logarithm (which frequently depend on matrix inversions, Schur decompositions, or diagonalizations that can become numerically unstable) the operator Sawtooth expansion circumvents these conditioning issues entirely, ensuring high numerical stability throughout the optimal control procedure. 

\subsection{Comparison with Average Hamiltonian Theory: Homonuclear dipolar decoupling}

\begin{figure}
    \centering
    \includegraphics[width=1.0\linewidth]{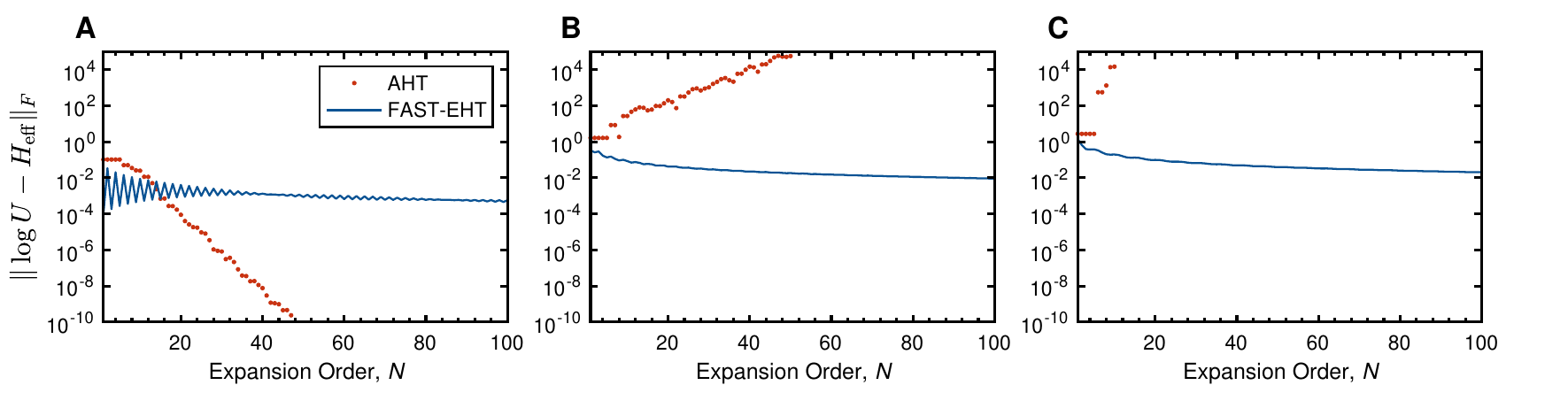}
    \caption{\textbf{FAST-EHT versus AHT exemplified for homonuclear dipolar decoupling.} The Frobenius error relative to the true matrix log for the MSHOT-3 homonuclear dipolar decoupling pulse sequence is evaluated across three coupling regimes: (A) $\omega_D/\omega_{\mathrm{rf}} = 0.5$,  (B) $1.0$, and (C) $2.0$. In the weak coupling limit (A), both methods converge. Although FAST-EHT converges slower, AHT requires a high order expansion just to match its accuracy. At strong couplings (B) and (C), the Magnus radius is breached, causing AHT to diverge. The  inherent stability in FAST-EHT  provides the robust, differentiable landscape required for numerical optimization. Note FAST-EHT converges on the order of $O(1/n)$.}
    \label{Fig:AHTMSHOT3}
\end{figure}

To contextualize the practical necessity of the FAST-EHT framework to conduct laboratory frame effective Hamiltonian calculations, it is instructive to contrast it directly against standard Average Hamiltonian Theory (AHT) under laboratory frame conditions. This dichotomy is clearly demonstrated using the MSHOT-3 homonuclear dipolar decoupling sequence \cite{MSHOT3}. By tracking the Frobenius error relative to the true matrix logarithm, we evaluate the convergence of both AHT and FAST-EHT as a function of the expansion order as shown in Figure \ref{Fig:AHTMSHOT3}.

Because AHT relies on the Magnus expansion, it guarantees  convergence only when the system perturbation is strictly bounded within its theoretical radius: $\int_{0}^{\tau} \|H(t)\| \, dt < \pi$, where the integral represents the total accumulated norm of the time-dependent Hamiltonian over the sequence duration $\tau$.
For weak coupling to RF amplitude ratios (e.g., $\omega_D/\omega_{\text{rf}} = 0.5$), AHT has fast numerical convergence in line with FAST-EHT. If a system is guaranteed to remain strictly confined to this perturbative regime, AHT is an efficient tool  albeit the orders are very cumbersome to calculate directly. The critical vulnerability of AHT is its finite convergence boundary. In modern solid-state NMR, strict hardware limits on RF power may restrict driving fields. This or sample-related wishes on keeping the RF power low or the wish to lower the probe-Q to reduce probe ringing may force the system into a strong-coupling regime ($\omega_D/\omega_{\text{rf}} \ge 1.0$) where the total phase accumulation of the concatenated MSHOT-3 sequence breaches the Magnus condition. In this regime, which may be extremely important for emerging low-power pulse sequence engineering, AHT quickly fails. The Magnus series diverges  as higher-order terms are added, rendering the effective Hamiltonian completely unphysical and yielding very large Frobenius errors.
This conditional convergence fundamentally disqualifies AHT from being used as a general-purpose engine for numerical effective Hamiltonian optimization. Derivative-based optimal control algorithms must freely explore wide, unpredictable parameter landscapes to discover optimal pulse shapes. If an optimization trajectory even temporarily steps into a strong-coupling regime, the AHT expansion blows up, yielding infinite or unphysical gradients that immediately crash the optimization routine. An algorithm simply cannot optimize a landscape that mathematically shatters under strong driving.

The limitations of AHT also present a severe bottleneck for hardware scalability. Modern quantum modalities as illustrated also in this paper, consist of numerous strongly coupled elements. As system size and connectivity increase, the overall norm of the system Hamiltonian scales up dramatically. The Magnus condition  is violated almost instantly even for short cycle times, rendering AHT very challenged for simulating or characterizing modern, many-body quantum architectures.
FAST-EHT  bypasses the Magnus bottleneck, making both robust numerical optimization and complex system scaling possible. FAST-EHT remains globally bounded regardless of the generator norm, ignoring the strong driving at $\omega_D/\omega_{\text{rf}} \ge 1.0$ and maintaining its stable, monotonic envelope of convergence.
This dichotomy presents a specific mathematical trade-off: FAST-EHT sacrifices the exponential, localized speed of a Taylor series for global, algebraic $\mathcal{O}(1/N)$ stability. It acts as a necessary global safety net, guaranteeing a well-behaved, computable effective Hamiltonian everywhere. Finally, because FAST-EHT evaluates the unitary propagator directly, it eliminates the need for a strictly periodic interaction frame.  As a result, optimization algorithms can safely explore asynchronous sequences in the laboratory frame without being tethered to a  stroboscopic grid. At the same time, FAST-EHT remains fully compatible with interaction-frame descriptions whenever they are convenient: absorbing large, dominant interactions into a cyclic frame preserves exact stroboscopic dynamics while pulling the remaining propagator closer to the identity. Because the eigenphases then sit closer zero, the expansion converges accurately with  fewer terms.

\subsection{Computational Efficiency and Algorithmic Stability}

\begin{figure}
    \centering
    \includegraphics[width=0.6\linewidth]{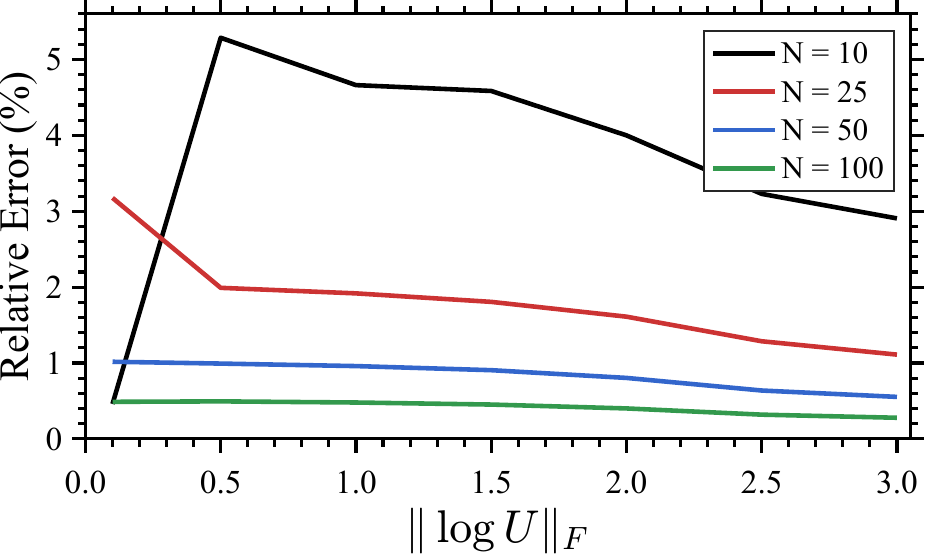}
    \caption{\textbf{Relative error of the FAST - EHT matrix logarithm as a function of generator size.}  The accuracy of the polynomial approximation is evaluated for $4\times 4 $ random unitary matrices. The horizontal axis represents the true size of the generator, quantified by the Frobenius norm of the exact matrix logarithm, $\Vert {}\log U\Vert {} _F$. The vertical axis displays the relative approximation error in percentage, evaluated via the Frobenius norm and averaged over an ensemble of 100 independent random matrix realizations per data point. 
    While the $N = 10 $ expansion is mathematically optimal for highly localized states (norm $\le 0.5 $) before structurally saturating, extending the framework to $N = 100 $ terms serves as a prudent benchmark, guaranteeing a flat, sub - $1\%$ relative error across the entire physical landscape.}
    \label{Fig:numerics}
\end{figure}

As illustrated in Figure \ref{Fig:numerics}, the relative error of the FAST-EHT matrix logarithm depends heavily on the physical operating regime. For highly localized states, a low-order $N=10$ expansion is optimal, offering negligible error alongside maximum computation hardware speedup. Indeed, it is precisely because our experimental work operated strictly within this constrained regime that an $N=10$ truncation proved both sufficient and highly successful. However, as the matrix norm grows and eigenvalues spread, the 10-term polynomial reaches its maximum absolute capacity. This causes an apparent spike in relative error near norm $0.5$ (the subsequent downward slope is simply an artifact of dividing this capped absolute error by a continuously growing generator norm). Therefore, we present the $N=100$ expansion not as a strict general-use requirement, but as a prudent benchmark. It demonstrates that the method functions as a robust, generalized solver capable of guaranteeing a flat, sub-$1\%$  relative error for arbitrary global operations across the entire physical landscape.
Furthermore, the computational advantage of this framework is independent of the physical state. Relative to conventional Schur decomposition, the method runs roughly $10\times$, $5\times$, and $2\times$ faster for $N = 10, 25,$ and $50$, respectively, and reaches parity ($1\times$) at $N = 100$, with these speedups remaining strictly constant regardless of the generator norm.  Moreover, because the FAST-EHT algorithm reduces the complex matrix logarithm to a pure sequence of dense matrix multiplications, it is uniquely positioned for extreme computation hardware acceleration. Unlike the branch-heavy decomposition routines used in standard software libraries, pure matrix multiplication is highly parallelizable and can seamlessly leverage advanced SIMD vectorization or GPU tensor cores, unlocking performance ceilings far beyond what traditional methods can achieve. 

This predictable efficiency transfers directly to the evaluation of the analytical gradients. Crucially, this pure-loop approach guarantees strict algorithmic consistency. By computing the exact analytical derivative of the truncated FAST-EHT polynomial itself, the function evaluation and its gradient are perfectly tethered. This eliminates the conflicting directional data that can cause optimization solvers to crash when a continuous true gradient is paired with a discrete surrogate model. Consequently, the numerics are inherently self-consistent, ensuring highly stable, artifact-free convergence during large-scale simulations and optimization tasks. In practice, the optimization framework proved incredibly stable throughout our experimental work, a robustness we directly attribute to this consistency.

\subsection{SU(2) broadband NMR universal inversion pulses}

For decades one of the classical objects of advanced pulse design methods has been to develop broadband RF  pulses which with low or modest RF power to accomplish excitation or inversion over broad ranges of chemical shift offsets and/or with tolerance towards RF inhomogeneity. This includes a large variety of composite pulses \cite{LEVITT_compositepulses},  optimal control designed pulses \cite{Control_review}, and lately artificial intelligence designed pulses \cite{MANU2026108158}. A major driver for such developments is the ability to handle the very large chemical shift ranges applying at high-field instrumentation (now up to 1.3 GHz) using probes (e.g., cryo-probes) with the modest RF power. 

One type of such broad-band pulses are the so-called SORDOR (Second-Order Dispersion by Optimized Rotation) pulses \cite{SORDOR_PhysRevResearch,SORDOR-2022,SIMPSON-PP} which through phase modulation provides almost quadratic excitation or inversion pulse offset profiles over large bandwidth using low RF power and typically shorter pulse durations than adiabatic pulses.
Such pulses may be optimized in a typical setting of an  optimal control problem relying on the propagator for the total pulse consisting of $m$ slices $U = U_m U_{m-1}\dots   U_1$, 
taken as a cascade of propagators representing each time slice in the sequence
$U_k$ = $\exp(-i  H_k \Delta T)$
with each propagator $U_k$ having a fixed duration ($\Delta T$) and the total duration of the pulse being $T=m \Delta T$. In the case of SORDOR, the Hamiltonian of each slice takes the form 
\begin{equation}
H_k = \omega_{\text{rf}} (\cos c_k I_x + \sin  c_k I_y) + \omega_{\text{off}} I_z \quad ,
\end{equation}
where the coefficient $c_k$ defines the phase of the pulse, $\omega_{\text{rf}}$ and $\omega_{\text{off}}$ denote the RF field amplitude and the chemical shift offset, respectively, in angular frequency units. The set of $c_k$'s is the target to optimize for a given RF amplitude, total length of the pulse sequence, and the desired offset bandwidth $\Delta \omega_{\text{off}}$. This approach is fully compatible with our previous description and may provide instructive insight into the relation between the underlying Lie algebra and the operator Fourier Sawtooth expansion. 

\subsubsection{\textit{The Lie Algebra Approach and Sawtooth Expansion}}

The overarching idea of our new approach is that since $U$ is parameterized, we can extract $\log U$ with high accuracy using the operator Fourier Sawtooth  expansion. Crucially, this framework natively supplies the exact analytical derivative of this matrix logarithm. We denote this gradient with respect to a control parameter $c_k$ as $G_k = \partial \log(U)/\partial c_k$. This implies  that we can define our fidelity measure directly in the Lie algebra rather than in the Lie group, allowing the optimization algorithm to seamlessly utilize these exact algebraic derivatives.

We define our optimization cleanly by setting the error, $\mathcal{E}= \log(U) + i H_{\text{target}} T$, as the difference between the achieved log-propagator and the target.
The loss function $L$ to be minimized is then given by the squared Frobenius norm of the error $L = \| \mathcal{E} \|^2 = \operatorname{Tr}(\mathcal{E}^\dagger \mathcal{E})$.
With the leverage of the operator Fourier Sawtooth expansion, the gradient of the loss function is readily calculated as
\begin{equation}
\frac{\partial L}{\partial c_k} = \operatorname{Tr}(G_k^\dagger \mathcal{E} + \mathcal{E}^\dagger G_k) = 2 \operatorname{Re} \left[ \operatorname{Tr}(\mathcal{E}^\dagger G_k) \right] \quad .
\end{equation}
The optimization is now fully defined in the Lie algebra. Furthermore, while we focus here on first-order optimization, the analytical nature of the gradients inherently guarantees high algorithmic stability and extends naturally to calculation of the exact Hessian, providing a straightforward, robust path to second-order methods.

\begin{figure}
    \centering
    \includegraphics[width=0.85\linewidth]{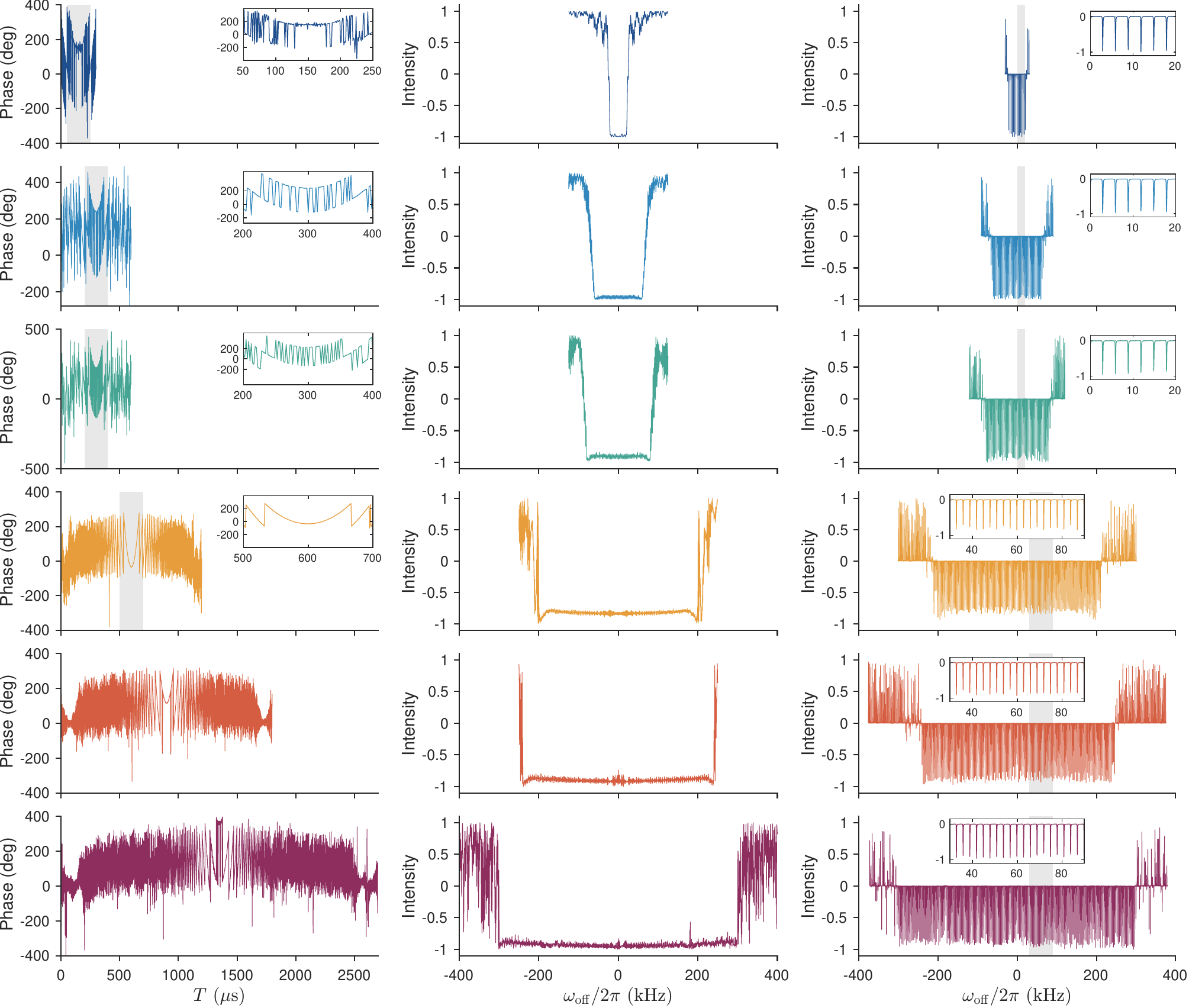}
    \caption{\textbf{Illustration of FAST-EHT effective Hamiltonian optimal control designed SORDOR inversion pulses in SU(2).} The left column illustrates the phase profiles (see pulse shape parameters in Supplementary Materials Table S1) of RF pulses with 10 kHz RF amplitude and durations of 300, 600, 600, 1200, 1800, and 2700 $\mu$s from top to bottom (the 600 $\mu$s pulses were discretized in steps of 2 $\mu$s, while the others were discretized in steps of 1 $\mu$s). The targeted bandwidth ($\Delta \omega_{\text{off}}/(2\pi)$), as illustrated by SIMPSON simulations in the middle column, was 40, 120, 160, 400, 500, and 600 kHz, with experimental $^1$H NMR demonstrations in the right column recorded for a sample of deuterated water (residual protons) doped with 50 mM Gd-CDTA on a 950 MHz NMR spectrometer complying with the targeted bandwidths.}
    \label{Fig:fig_sordor}
\end{figure}

\subsubsection{\textit{Target Parameters}}
The optimal control procedure needs specification of the target Hamiltonian, which for SORDOR inversion is
\begin{equation}
i H_{\text{target}}T = i \pi \left(\cos [ \alpha (\omega_{\text{off}})] I_x + \sin [\alpha (\omega_{\text{off}})] I_y\right) \quad ,
\end{equation}
where the parabolic phase dispersion $\alpha (\omega_{\text{off}})$ is defined as
$\alpha (\omega_{\text{off}})$ = $\pi b Q \left( 1 - \omega_{\text{off}}^2/\Delta\omega_{\text{off}}^2 \right)$
with $\Delta\omega_{\text{off}}$ representing the desired bandwidth, $b$ the bandwidth factor, and $Q$ a quadratic coefficient as described in Refs. \cite{SORDOR_PhysRevResearch,SORDOR-2022}. Rather than optimizing for a single resonance, our objective is to design a single, universal pulse that maintains high fidelity across a wide band of offsets. To achieve broadband performance, we evaluate the loss over a discrete set of $M$ offset frequencies leading to the accumulated loss function
$L_{\text{broadband}}$ = $\sum_{k=1}^{M} L_k$,
where $L_k$ represents the loss for the $k$'th offset value. With differentiation being a linear operation, the total gradient and Hessian for the pulse are simply the sums of the individual gradients and Hessians evaluated at each offset. This linearity allows the broadband objective to be fed  efficiently into numerical optimizers.

With this setting, we optimized a series of SORDOR inversion pulses as presented in Figure \ref{Fig:fig_sordor} using Féjer averaged Fourier Sawtooth based optimal control with $N$ = 9 expansion terms based on the gradient. The pulse sequence parameters are listed in Supplementary Table S1. Specifically, the figure illustrates broadband SORDOR inversion pulses optimized using an RF amplitude of $\omega_{\text{rf}}/(2\pi)$ = 10 kHz, a quadratic coefficient of $Q$ = 0.84, and a time slice digitization of $\Delta T$ = 1 (300, 1200, 1800, and 2700 $\mu$s pulses) or 2 $\mu$s (600 $\mu$s pulses). Pulses with targeted bandwidths of $\Delta\omega_{\text{off}}/(2\pi)$ = 40 - 600 kHz (i.e., offset spans of $\omega_{\text{off}}/(2\pi)$ $\in$ $[-\Delta\omega_{\text{off}}/2, +\Delta\omega_{\text{off}}/2]/(2\pi)$) were optimized with  pulse durations $T$ increasing from 300 to 2700 $\mu s$. The first observation is a very good match between numerical SIMPSON \cite{SIMPSON,SIMPSONint} simulations and experimental results. The observation that with the RF field amplitude being $\omega_{\text{rf}}/(2\pi)$ = 10 kHz, the relative broadbandedness $\Delta \omega/\omega_{\text{rf}}$ in the selected examples extends  from 4 to impressive 60 which is remarkable considering the fast optimization of suitable pulses using FAST-EHT optimal control. 
Leveraging the speed and power of the Fourier Sawtooth method, we can efficiently optimize the parameter $Q$, a necessary step outlined in the original work \cite{SORDOR_PhysRevResearch,SORDOR-2022}. This optimization is performed by generating a table of $Q$ values, calculating the average fidelity over the bandwidth for each, and choosing the one that delivers the highest average fidelity. The low computational overhead is a significant advantage in making this parameter sweep feasible.

Historically, optimal control problems in this domain have been heavily cast within the Lie-group formalism. While exact, navigating the group manifold often introduces severe computational bottlenecks during gradient evaluation. Our work shows that the operator Fourier Sawtooth framework, formulated directly in the Lie algebra, bypasses these numerical hurdles. By shifting the optimization to the algebra, we retain the exact physics while offering a substantially faster and more direct route to optimal solutions. A compelling secondary outcome of this approach is the spontaneous emergence of largely palindromic symmetry in the optimal phase sequences. Viewed through the lens of Trotterization \cite{Trotter1959} and the BCH formula \cite{baker,campbell,hausdorff}, palindromic sequences are known to suppress odd-order effective Hamiltonian error terms \cite{AHT,scBCH,Rhim0,Rhim1}. While conventional optimal control methods typically impose this symmetry a priori to ensure stability, our unconstrained operator Fourier Sawtooth algorithm recovers it organically. 

\subsection{SU(4) broadband pulsed dynamic nuclear polarization}

With efficient access to effective Hamiltonians, as provided by the operator Fourier Sawtooth and  Féjer-averaged Fourier Sawtooth expansions, it is relevant to address control problems aiming at optimizing desired effective Hamiltonian components while efficiently suppressing others. The latter aspect has been intrinsic in higher-order AHT, for example, focusing on homonuclear decoupling in $^1$H based solid-state NMR spectroscopy \cite{Rhim0,Rhim1,Rhim3,BURUM1981173,MSHOT3,scBCH}, while the latter has recently been addressed in relation to developing broadband pulsed DNP experiments transferring polarization from electron to nuclear spins\cite{rCW_EEHT_DNP,OC_DNP}.

To illustrate the versatility of FAST-EHT in establishing analytical gradients for optimizations emphasizing part of the effective Hamiltonian while actively suppressing other terms, we consider design of broadband pulsed DNP experiments in an $e^{-}$-$^{1}$H system (both spin-1/2) characterized by the Hamiltonian
\begin{equation}
    \mathcal{H}(t) = \omega_{0I} I_z + \Delta\omega_S S_z + B I_xS_z  + \mathcal{H}_{MW}(t) \quad ,
    \label{DNP_ham}
\end{equation}
with $\omega_{0I}$ being the nuclear Larmor frequency, $\Delta\omega_S$ the electron-spin offset relative to the microwave (MW) carrier frequency, $B$ the pseudo-secular hyperfine coupling, and $\mathcal{H}_{MW}(t)$ the time-dependent MW irradiation on the electron spins.
The objective is to optimize $S_x \rightarrow I_z$ or $S_z \rightarrow I_z$ transfers  via the pseudo-secular hyperfine coupling, assuming irradiation only on the electron spins while diminishing the influence from the offset term over a desired broad range of electron spin offsets. This is accomplish using a multi-pulse MW pulse sequence active in an overall mixing period $t_M = n t_m$ repeating a basic pulse sequence element of duration $t_m$. 

\subsubsection{\textit{Operator Fourier Sawtooth  Figure-Of-Merit based optimal control}}

One way to balance desired and non-desired parts of the effective Hamiltonian is to calculate a so-called Figure-Of-Merit (FOM) function \cite{SVEHT_EEHT} that defines the evolution of the density operator from time 0 to $t_M$ using $n$ identical pulse elements each of length $t_m$ under influence of Hamiltonians confined to either the zero-quantum (ZQ) or the double-quantum (DQ) subspace of fictitious operators as described recently \cite{rCW_EEHT_DNP}. This relies on  that the pulse sequence element ($i$) has a finite effective field (typically in the order of $B$) to average components not natively being in the ZQ (or DQ) subspace and ($ii$)  a modulation time $t_m$ that ensures selection of a ZQ (or DQ) resonance sufficiently distant from alternative DQ (or ZQ) resonances to avoid destructive overlap. 
 
 We introduce the shorthand notation $\Omega_q = \, \omega_{ZQ_q}t_m $ to represent the  projection of $\log U$ onto the relevant axis, see details in Supplementary Materials. Using this notation, the FOM transfer function for the ZQ case can be formulated as \cite{rCW_EEHT_DNP} 
\begin{equation}
    \epsilon(\mathcal{B}, \mathcal{L}) = \left( \frac{\mathcal{B}^2}{\mathcal{B}^2 + \mathcal{L}^2} \right) \sin^2 \left( \frac{n}{2} \sqrt{\mathcal{B}^2 + \mathcal{L}^2} \right) \quad ,
\end{equation}
where $\mathcal{B} = \sqrt{\, \Omega_x^2 + \Omega_y^2 \,}$ and $\mathcal{L} = |\Omega_z|$ designate the effective bilinear (planar) and linear ($z$) field induced rotation angles within the ZQ subspace. The three ZQ angular frequencies ($\omega_{ZQ_q}$, $q$ = $x,y,z$) relate to the fictitious spin-1/2 operators \cite{fictitious_wokaun_ernst,fictitious_vega} $ZQ_x$ = $I_xS_x+I_yS_y$, $ZQ_y$ = $I_yS_x-I_xS_y$, and $ZQ_z$ = $\frac{1}{2}(I_z-S_z)$. We note that $\mathcal{B}$ and $\mathcal{L}$ are calculated only for the individual pulse sequence element, while the time progression into maximum fidelity is ensured by a priority selecting the number $n$ of repetitions of this element. This detail reduces the computation cost enormously and is, in addition to  the effective separation of ZQ and DQ operators and simplicity of the optimized pulse sequences, one of the major arguments for building periodic sequences with repetitive elements rather than optimizing a full shape over the total length $t_M$.

A distinct advantage of the operator Fourier Sawtooth approach is that the effective frequencies are extracted natively and exactly from the matrix logarithm of the sequence propagator, $\log U$, equaling the effective Hamiltonian multiplied by $-i t_m$. The components are evaluated directly via algebraic projections $\Omega_q$ = $\text{Im} [ \text{Tr}(\log U \cdot ZQ_q)/\text{Tr}(ZQ_q^2)]$
with $q \in \{x, y, z\}$. Consequently, the exact gradient of the fidelity with respect to any control parameter $c_i$ is established straightforwardly using the chain rule  
\begin{equation}
    \frac{\partial \epsilon}{\partial c_i} = \frac{\partial \epsilon}{\partial \mathcal{B}} \frac{\partial \mathcal{B}}{\partial c_i} + \frac{\partial \epsilon}{\partial \mathcal{L}} \frac{\partial \mathcal{L}}{\partial c_i} \quad .
\end{equation}
While the analytical scalar derivatives $\frac{\partial \epsilon}{\partial \mathcal{B}}$ and $\frac{\partial \epsilon}{\partial \mathcal{L}}$ are easily computed (see Supplementary Materials Text for explicit trigonometric expressions), evaluating the inner parameter gradients $\frac{\partial \mathcal{B}}{\partial c_i}$ and $\frac{\partial \mathcal{L}}{\partial c_i}$ for a multi-spin system under continuous, time-dependent irradiation is historically a formidable mathematical task. The operator Fourier Sawtooth framework completely sidesteps this complexity. Because the exact analytic derivative of the matrix logarithm, $\frac{\partial \log U}{\partial c_i}$, is the native algorithmic output, these gradients are extracted exactly via corresponding derivative operator projections $\frac{\partial \Omega_q}{\partial c_i} =  \text{Im} \left[ \text{Tr}\left( \frac{\partial \log U}{\partial c_i} \cdot ZQ_q \right) \right]/\text{Tr}(ZQ_q^2)$ 
allowing for rapid, purely algebraic gradient evaluations.

To ensure correct allocation of the fictitious spin-1/2 operators, it is necessary to transform the description into a frame where the effective field of the pulse sequence is aligned along $z$, which in this case is relevant for only the electron spin as the nuclear spins are not subject to RF irradiation. While simplifying the physical interpretation of the DNP matching conditions, this transformation introduces a key geometric nuance. Because the frame is dictated by the MW pulse sequence itself, its axes are not static. When adjusting a control parameter $c_i$, both the effective Hamiltonian ($\log U$) and the orientation of the projection frame ($\tilde{O}$) change simultaneously. Computing the exact differential of the projection therefore requires the product rule
\begin{equation}
    \frac{\partial}{\partial c_i} \text{Tr}(\log U \cdot \tilde{O}) = \text{Tr}\left(\frac{\partial \log U}{\partial c_i} \cdot \tilde{O}\right) + \text{Tr}\left(\log U \cdot \frac{\partial \tilde{O}}{\partial c_i}\right) \quad ,
\end{equation}
where the first term corresponds to a Direction Cosine Matrix (DCM) strictly accounting for the shifting orientation, while the second term isolates the moving-frame dynamics. Because the DCM is constructed from elementary rotation matrices, it is readily differentiated using standard calculus, ensuring the exact analytical calculation of the necessary gradients is fully preserved.

Crucially, applying standard vector calculus to differentiate the DCM requires the exact derivative of the effective field itself, $\frac{\partial \log U}{\partial c_i}$. While standard numerical algorithms for the matrix logarithm lack closed-form derivatives, traditionally forcing a reliance on computationally expensive and unstable finite differences, the algebraic nature of the operator Fourier Sawtooth expansion natively yields this exact Fréchet derivative. By feeding this analytical input directly into the frame construction, the exact, artifact-free calculation of the necessary gradients is fully preserved for second-order optimization. Ultimately, this algebraic framework opens a new dimension in optimal control, unlocking exact geometric trajectory tracking in moving-frame coordinate systems that were previously computationally inaccessible.

\subsubsection{\textit{Numerical optimization strategy and regularization}}

In a numerical implementation of FOM-based  optimal control, the objective is to determine a set of control variables $\{c_i\}$ that drive the transfer efficiency, $\epsilon$, toward unity (in the SU(4) case, otherwise the maximum possible transfer as defined by unitary bounds on spin dynamics \cite{Soerensen:1989aa,Stoustrup_unitary_bounds_PhysRevLett.74.2921,Unitary_bounds_Science,UnitaryBounds_UNTIDT20061999}). This is achieved by minimizing the quadratic loss function $  L = (1 - \epsilon)^2$.
To utilize gradient-based optimization algorithms without relying on computationally expensive finite-difference approximations, the exact analytical gradient of the loss function is formulated via the chain rule
\begin{equation}
    \frac{\partial L}{\partial c_i} = \frac{\partial L}{\partial \epsilon} \frac{\partial \epsilon}{\partial c_i} = -2(1 - \epsilon) \frac{\partial \epsilon}{\partial c_i} \quad .
\end{equation}
Extending this framework to broadband optimization across a distribution of experimental conditions (e.g., electron spin offsets or MW inhomogeneity) is mathematically straightforward. Summing over $M$ discrete offset evaluation points, the accumulated loss function becomes $L_{\text{broadband}} = \sum_{k=1}^{M} (1 - \epsilon_k)^2$ 
with the corresponding accumulated gradient  across the bandwidth 
    $\nabla L_{\text{broadband}}$ = $- \sum_{k=1}^{M} 2(1 - \epsilon_k) \nabla \epsilon_k$.

It is noteworthy, that the availability of exact analytical gradients, along with their corresponding analytical Hessians, unlocks standard, powerful machine-learning optimization techniques. Auxiliary physical constraints can be natively incorporated into the objective function, provided their analytical derivatives are known. For example, to restrict total MW power deposition, a Tikhonov (Ridge) regularization penalty can be added to the loss function 
$ L_{\text{power}} = \alpha \sum_i c_i^2$, 
where $\alpha$ is a real-valued weighting constant and the summation is over the  number of pulse amplitudes. The derivative of this regularization term is mathematically simple. 
Beyond  power restrictions, experimental hardware including Arbitrary Waveform Generators (AWGs) and high-$Q$ microwave resonators may not accommodate infinitely fast phase or amplitude transients. To enforce physical realizability, a smoothness penalty 
can be simultaneously introduced to penalize sharp variations between adjacent sequence slices taking the form 
$ L_{\text{smooth}} = \beta \sum_i (c_{i+1} - c_i)^2$
where $\beta$ controls the smoothing strength. This term also have a well known gradient that is easy to incorporate.

In summary, substituting the formal matrix logarithm with a truncated operator Fourier Sawtooth expansion provides a fully analytical, deterministic pathway to exact gradients and Hessians. Because the Fourier Sawtooth evaluation relies strictly on dense matrix multiplication and addition, it bypasses the prohibitive computational bottleneck of repeated eigensystem decompositions at every integration step. By mathematically anchoring the first and second derivatives, the operator Fourier Sawtooth expansion easily accommodates complex, physics-informed regularization terms, fundamentally transforming broadband quantum control from a brittle, derivative-free search into a robust and experimentally scalable architecture.

The translation of mathematically optimal quantum control sequences into physical reality is frequently bottle-necked by their sensitivity to experimental imperfections. Traditional optimization techniques struggle to navigate the chaotic, non-convex loss landscapes created by severe resonance offsets, such as wide chemical shift distributions, structural variations, and field inhomogeneities. While researchers often default to derivative-free heuristics like Nelder-Mead \cite{simplex} or finite differences to avoid the formidable mathematical burden of exact analytical derivations, these simplifications result in computationally prohibitively slow and experimentally brittle solutions. Though formulating exact analytical derivatives through complex matrix logarithms is notoriously challenging, we demonstrate that this mathematical groundwork  bridges  simulation and reality. By utilizing the operator Fourier Sawtooth approach to establish exact analytical derivatives for  $\log U$, we systematically eliminate cross-terms across a broad spectrum of resonance offsets, carving out a larger, continuous basin of high-fidelity robustness. Ultimately, this framework provides a scalable engine for real-world broadband quantum control, which we here validate for pulsed DNP, a state-of-the-art testbed where absolute transfer fidelity across wide bandwidth of electron spin offsets may be  paramount. Identical parameter landscapes constrain pulse design in ultra-high field MRI $B_1^+$ shimming, broadband pulsed EPR, solid-state NMR, and quantum sensing with NV centers. Consequently, establishing exact analytical gradients for the $\log U$ Hamiltonians offers a scalable control architecture for ensemble quantum manipulation across these diverse platforms.

To illustrate the optimization dynamics, we first map the fidelity profile of the initial guess  across a wide sweep of electron spin offsets ($\Delta\omega_S$). We then apply the full FAST-EHT optimization framework with the FOM fidelity function, demonstrating a meaningful expansion of the sequence's high-fidelity bandwidth. While our primary focus here is demonstrating robustness against electron spin offset, the exact same analytical machinery can be seamlessly extended to concurrently optimize against MW field inhomogeneity. We should note here, that by adhering to FOM-based optimization, it is sufficient to optimize only on a single-crystallite orientation and by selecting a resonance corresponding to a finite, but relatively low effective field, the pulse sequence itself is compensated as much as possible towards MW inhomogeneity without explicitly taking it into account in the optimization \cite{rCW_EEHT_DNP}.
It is also worth highlighting that our optimized sequence maintains an overall energy content comparable to the reference sequences. Because our primary design objective was to maximize operational bandwidth, the minor reduction in peak fidelity represents a controlled and expected trade-off inherent to broadband pulse shaping. This performance aligns precisely with theoretical expectations. Moreover, should higher-performance amplifiers become available to deliver stronger MW fields, this optimization framework can be readily adapted to exploit those hardware improvements.

An alternative strategy is to increase the sequence discretization, for instance in case of a 150 ns pulse sequence element, scaling from 30 to 60 pulses while keeping the total duration fixed. This yields individual slice durations of 2.5 ns, operating at the leading edge of modern pulsed DNP and AWG capabilities. While navigating a 60-dimensional parameter space is traditionally a major bottleneck for standard numerical or gradient-free algorithms, the analytical conditioning of the operator Fourier Sawtooth expansion makes this tractable. 
Remarkably, the optimization algorithm readily scales to 120 pulses for a 150 ns element (1.25 ns slice duration), however, while computationally straightforward within our framework, implementing such sequences experimentally pushes the boundary of modern AWG timing resolution and MW amplifier bandwidths.

\subsubsection{\textit{Operator Fourier Sawtooth propagator-power-based optimal control design of periodic sequences}}

While the previous section demonstrated the direct optimization of the effective Hamiltonian within the Lie algebra, this framework also harbors a powerful advantage for traditional state-to-state control problems. Once the matrix logarithm $\log U$ is extracted via the operator Fourier Sawtooth  expansion, the macroscopic time evolution of the system is radically simplified. Here, we outline the requisite algebraic derivation to engineer broadband pulse sequences, demonstrating how the operator Fourier Sawtooth approach completely bypasses the standard computational bottlenecks of multi-cycle optimization.

In quantum optimal control, the objective of a state-to-state transfer is to maximize the overlap between a target state $C$ and an initial state $A$. For experiments involving periodic pulse trains, such as Magic Angle Spinning (MAS) solid-state NMR or pulsed DNP, the sequence is repeated $n$ times, yielding an overall unitary propagator $U^n$. The transfer fidelity is evaluated via the normalized trace inner product 
\begin{equation}
    \Phi = \frac{\text{Tr}[U^n A (U^n)^\dagger C]}{\text{Tr}[C^\dagger C]} \quad ,
\end{equation}
as recently described by Carvalho et al \cite{OC_DNP} and here boosted by exploiting the attractive features of the operator Fourier Sawtooth methods. Optimization via gradient-based methods requires the derivative of $\Phi$ with respect to the control parameters $c_i$. Applying the product rule to the trace yields the analytical gradient
\begin{equation}
    \frac{\partial \Phi}{\partial c_i} = \frac{1}{\text{Tr}[C^\dagger C]} \text{Tr}\left[ \frac{\partial U^n}{\partial c_i} A (U^n)^\dagger C + U^n A \left( \frac{\partial U^n}{\partial c_i} \right)^\dagger C \right] \quad .
\end{equation}
The computational efficiency of this gradient evaluation hinges entirely on computing $\frac{\partial U^n}{\partial c}$. Traditional approaches evaluate this derivative using the product rule, which expands into an $\mathcal{O}(n)$ sequence of matrix multiplications. Because the base matrix $U$ and its derivative $\frac{\partial U}{\partial c_i}$ generally do not commute,  the algorithm is forced to iteratively compute every permutation in the chain. For large $n$, this continuous chain rapidly degrades evaluation speed. This bottleneck can be circumvented  using the operator Fourier Sawtooth expansion which natively extracts the exact $\log U$ and its analytic derivatives for a single base block, in this manner bypassing the product-rule chain entirely. By mapping these algebraic derivatives directly into the Fréchet derivative of the matrix exponential, the computational cost of evaluating $\frac{\partial U^n}{\partial c}$ is fundamentally decoupled from the physical duration of the pulse train.

Using the exact matrix logarithm of the base sequence, $\ell = \log U$, the full multi-cycle propagator $U^n = \exp(n\ell )$ and its inner algebraic derivative $n \frac{\partial \ell }{\partial c}$ scale linearly. To compute the multi-cycle gradient $\frac{\partial U^n}{\partial c}$ without invoking the computationally prohibitive $\mathcal{O}(n)$ product rule, we employ the Van Loan formulation for Fréchet derivative \cite{VanLoan}. By constructing a 
block upper-triangular matrix $\mathcal{K}$ and computing its exponential, both the macroscopic propagator and its exact analytical derivative are evaluated simultaneously
\begin{equation}
    \exp(\mathcal{K}) = \exp \begin{bmatrix} 
        n \ell  &  \frac{\partial }{\partial c} (n \ell ) \\ 
        0 & n \ell  
    \end{bmatrix} 
    = \begin{bmatrix} 
        U^n & \frac{\partial U^n}{\partial c} \\ 
        0 & U^n 
    \end{bmatrix} \quad .
\end{equation}
Extracting the multi-cycle gradient $\frac{\partial U^n}{\partial c}$ from the upper-right block fundamentally decouples the computational complexity from the physical duration of the pulse train. Because the Lie-algebraic scaling $n \frac{\partial \ell }{\partial c}$ is handled entirely by a single scalar multiplication before exponentiation, the computational cost to evaluate the gradient for $n = 10,000$ is identical to $n = 1$. This reduces the gradient evaluation to a strict $\mathcal{O}(1)$ operation with respect to cycle number, entirely bypassing traditional algorithmic bottlenecks. Finally, we should note that propagator-power based state-to-state optimal control does require an effective field transformation as the effective Hamiltonian is not actively filtered to rely on specific operators in a ZQ or DQ subspace.  This alleviates the need for assignment of these operators as was the reason for the coordinate transformation in FOM-based optimal control. Although this fidelity metric operates outside the Lie algebra, the seamless adaptation of the $U^n$ machinery underscores a broader applicability of the underlying method across diverse optimal control paradigms. With a simpler casting of gradients, the propagator-power optimal control design of periodic pulse sequences may be significantly faster than the FOM-based approach, which on the other hand more actively controls the effective Hamiltonian through Hamiltonian filtering in the optimization process.

\subsubsection{\textit{Practical demonstration of FAST-EHT optimal control design of broadband pulsed DNP}}

\begin{figure}
    \centering
    \includegraphics[width=1.0\linewidth]{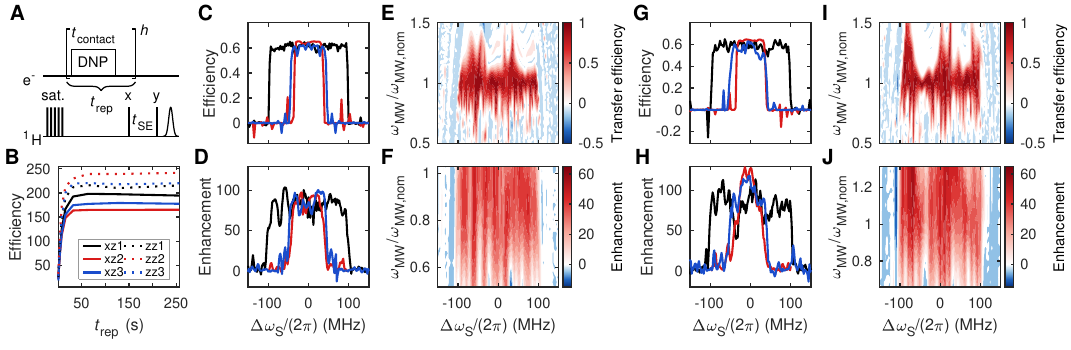}
    \caption{\textbf{FAST-EHT optimal control design of pulsed DNP experiments.} \textbf{(A)} Schematics of the DNP pulse sequence. \textbf{(B)} Experimental DNP buildup curves for the $S_x$ $\rightarrow$ $S_z$ (solid line) and $S_z$ $\rightarrow$ $S_z$ (dotted line) transfer pulse sequences with black and red curves corresponding to FAST-EHT-192 and FAST-EHT-64  DNP sequences (xz and zz variants, numbers refer to target bandwidth in MHz), respectively. xz3 and zz3 refers to cRW-OPT1 \cite{rCW_EEHT_DNP} and LOOP \cite{LOOP_Carvalho:2026aa} DNP sequences, respectively. Numerical \textbf{(C,E,G,I)} and experimental \textbf{(D,F,H,J)} offset profiles. Panels \textbf{(C,D,G,H)} follow the color coding of panel \textbf{B}. Two-dimensional offset-inhomogeneity profiles for FAST-EHT-192 are shown in \textbf{(E,I)} (numerical) and \textbf{(F,J)} (experimental), with the xz1 profiles in \textbf{(E,F)} and the zz1 profiles in \textbf{(I,J)}. The ratio $\omega_\text{MW}/\omega_\text{MW,nom}$  denotes the microwave-amplitude scaling factor relative to the nominal amplitude of the pulse waveform. The numerical profiles represent a single crystallite only; therefore, the intensity scale extends to 1 rather than $\sim 0.6$ as in the one-dimensional profiles. The experimental two-dimensional profiles were recorded with a 2 s buildup time, which accounts for the lower overall enhancement compared to the one-dimensional traces acquired with a 5 s buildup time.}
    \label{Fig:fig_DNP1}
\end{figure}

To demonstrate the versatility of the operator Fourier Sawtooth based FOM and propagator-product state-to-state optimal control to develop highly demanding pulse sequences, we optimized a series of  $S_x \rightarrow I_z$ and $S_z \rightarrow I_z$ DNP experiments of which buildup, offset, and offset vs MW field amplitude profiles are demonstrated for representative FAST-EHT and as well as reference DNP pulse sequences in Fig. \ref{Fig:fig_DNP1}.  The figure illustrates the numerical and experimental performance of FAST-EHT based optimal control designed broadband pulse DNP experiments serving to transfer polarization from electron (S) to nuclear (I) spins using transverse-longitudinal $S_x$ $\rightarrow$ $I_z$ and longitudinal-longitudinal $S_z$ $\rightarrow$ $I_z$ transfer via the electron-nuclear pseudo-secular hyperfine coupling. Pulse sequences starting with transverse electron spin coherence resembles cross-polarization-like NOVEL-type \cite{NOVEL} DNP pulse sequences requiring an initial $(\pi/2)_y$ excitation pulse (which here is kept on-resonance experimentally to focus on the broadbandedness of the DNP transfer element). The broadbandedness of such transfers has recently been improved markedly by the single-spin-vector and constrained random walk based non-linear optimization designed BEAM \cite{BEAM}, PLATO \cite{PLATO_adv}, and cRW-OPT \cite{rCW_EEHT_DNP} DNP pulse sequences. The pulse sequences starting with electron spin polarization, as recently explored in relation by the optimal control LOOP DNP pulse sequences \cite{LOOP_Carvalho:2026aa}, avoid the need for off-resonance susceptible initial excitation. 
 
Figure \ref{Fig:fig_DNP1} is organized as follows. Panel A shows the DNP pulse sequence including the DNP transfer element with an overall length of $t_{\text{contact}}$ (containing the $(\pi/2)_y$ excitation pulse for the  $S_x$ $\rightarrow$ $I_z$ transfer and a delay after contact) as well as the length of repetition $t_{\text{rep}}$ and the number of repetitions $h$ giving the overall build-time $t_{\text{DNP}}=h t_{\text{rep}}$. Panel B shows experimental buildup times for six DNP pulse sequences including four FAST-EHT DNP pulse sequences and for reference cRW-OPT and LOOP pulse sequences. For the same set of DNP pulse sequences, panels C-J illustrate simulated (top) and experimental (bottom) offset and offset vs relative MW amplitude dependencies. The applied MW amplitudes (as listed in Supplementary Materials Table S2 and exemplified in Fig. \ref{Fig:fig_DNP2} and Supplementary Materials Figs. S2-S6) was up to 40 MHz. The experiments were performed at 80 K for OX063 trityl in DNP juice (see Materials and Methods for details).

 It should be evident from Fig. \ref{Fig:fig_DNP1}, that FAST-EHT optimal control enables development of DNP pulse sequences with remarkably improved performance in terms of robustness towards electron spin offsets relative to previous pulse sequences while keeping the effect from MW inhomogeneity at a very low level. Pulse sequences designed to provide a bandwidth of 192 MHz reaches 200 MHz experimentally, and sequences optimized to provide 64 MHz bandwidth reaches 75 MHz experimentally. The increased bandwidth is ascribed to the natural width of the of the EPR line of OX063 trityl. For reference offset profiles for the hitherto most broadbanded  $S_x$ $\rightarrow$ $I_z$ (cRW-OPT) and $S_z$ $\rightarrow$ $I_z$ (LOOP) sequences only reaches around 100 MHz bandwidth (profiles marked with blue lines in panels C,D (cRW-OPT) and G,H (LOOP)). The very significant improvements are ascribed to faster, and thereby with finite computing resources, optimizations taking into account both phase and amplitude variants relative to earlier major focus on amplitude modulation (for cRW), and finer pulse digitization (2.5 ns for the most broadbanded sequences). The ability to included more variables in the optimization is crucial, an aspect that is realized by the computationally efficient operator Fourier Sawtooth algorithm including analytical gradients. We note that the pulse sequences were optimized for a single crystal orientation (see details in Materials and Methods) and did not include optimization towards MW inhomogeneity, as this is already partially coped with by optimizing sequences a pulse element duration of $\tau_m$ = 150 ns which by matching a ZQ resonance with an effective field with a size similar to the pseudo-secular hyperfine coupling by itself reduces susceptibility towards MW inhomogeneity \cite{rCW_EEHT_DNP}. This effect is clearly visible from the 2D contour plots in panels (E,F) and (I,J) with the upper ones being numerical simulations and the lower ones experimentally measured profiles. We note that the lower ones appear broader (more robust) in the vertical dimension, which is ascribed to the effect of the $\sim$10 MHz broad EPR line of trityl.

Aimed at efficient control of effective Hamiltonians, it is relevant to illustrate in more detail the performance and merits of the FAST-EHT designed pulsed DNP experiments. This is done in Fig. \ref{Fig:fig_DNP2} for the 192 MHz bandwidth $S_z$ $\rightarrow$ $I_z$ FAST-EHT-192zz DNP pulse sequence. Corresponding illustrations are given for the other DNP sequences in Supplementary Materials Figs. S1 - S5, and MW amplitude and phase for all pulse sequences are given in Supplementary Materials Table S2. Figure \ref{Fig:fig_DNP2}  shows the optimal control pulse sequences element, the polarization transfer buildup during the contact time $t_M$ = $t_{\text{contact}}$, and the offset profile in the first three panels (A-C). Here, it is interesting to note that the pulse sequences are composed of periodic pulse sequence elements with both amplitude (only minor variation, largely taking the maximum amplitude offered through upper limitation, 40 MHz) and phase variation which are repeated until maximum polarization transfer reached at 1.8 $\mu$s for the given spin-pair system (see Materials and Methods). At this point, numerical simulation of the offset profile illustrates a bandwidth matching the targeted 192 MHz. In the simulated build-up and offset profiles, blue and red curves illustrates single crystal and powder performance, respectively, where we note  the largely identical performance when accounting for a reduction in transfer to around 60-70 \% for the powder (ignoring the Fresnel type reduction in the build-up curve for larger contact periods). This is highly important, as previously described for FOM-based pulse sequence design \cite{DNP_SSNMR_Carvalho:2025aa,rCW_EEHT_DNP}, as this justifies single-crystal based optimal control tremendously speeding up computational effort relative to powder optimization. We note here,  that this feature applies not only to FOM-based optimization (as analytically demonstrated in Ref. \cite{DNP_SSNMR_Carvalho:2025aa}), but also to the faster propagator power optimal control optimization of periodic pulse sequences. 

 \begin{figure}
    \centering
    \includegraphics[width=0.9\linewidth]{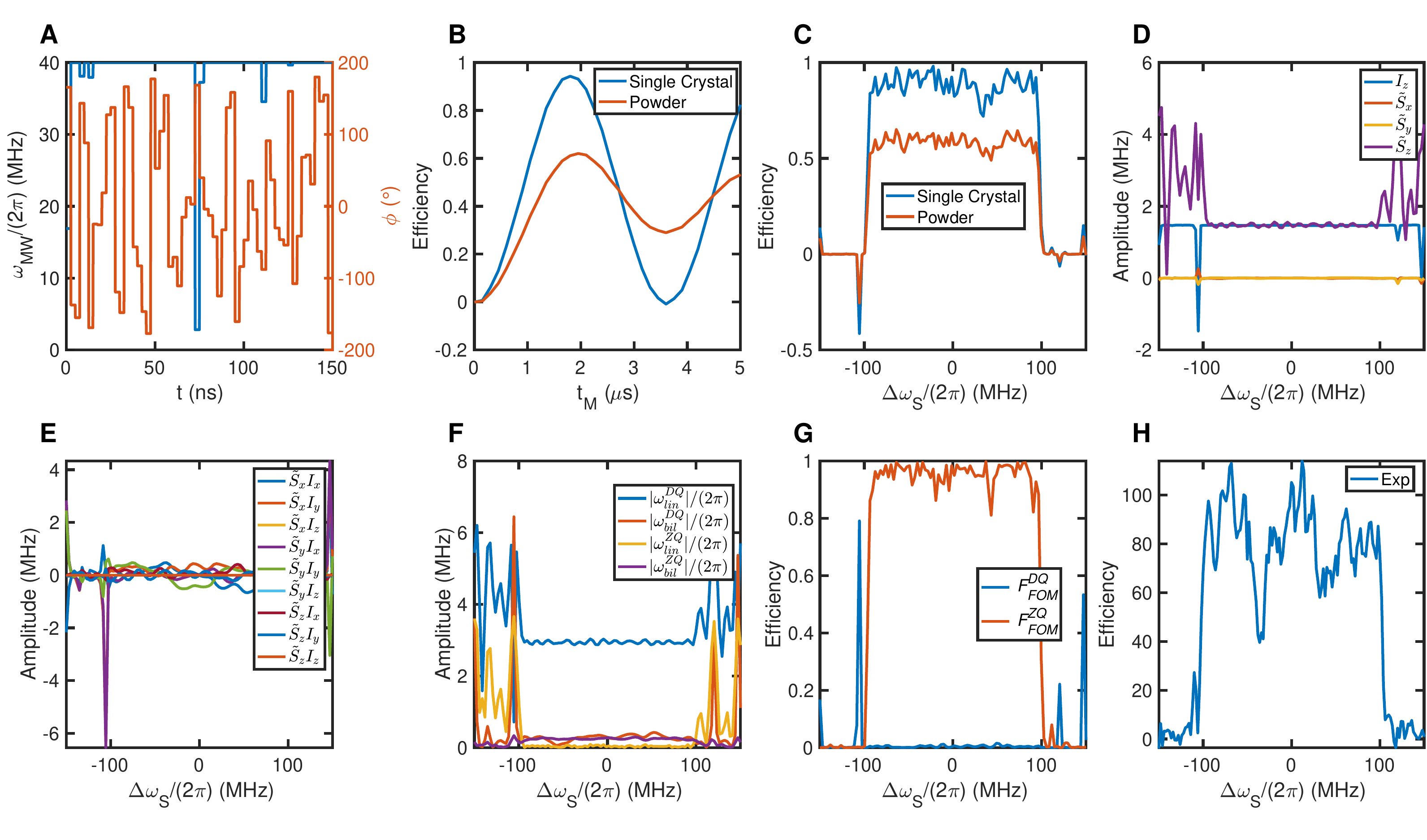}
    \caption{\textbf{Analysis of $S_z$ $\rightarrow$ $I_z$ transfer  pulsed DNP  experiment.} \textbf{(A)} Amplitudes and phases of the  150 ns FAST-EHT-192zz  pulse sequence element. \textbf{(B)} Density operator calculated DNP transfer efficiency as function of total contact time $t_M = M t_m$ (maximum for $M$ = 13). \textbf{(C)} Density operator calculated offset profile. \textbf{(D-F)} Amplitude of linear and bilinear components in the effective Hamiltonian for a single pulse sequence element. \textbf{(G)} Calculation of figure-of-merit (FOM) function using the Hamiltian projections in (D-F). \textbf{(H)} Experimental offset profile.     }
    \label{Fig:fig_DNP2}
\end{figure}

Panels D - F in Fig. \ref{Fig:fig_DNP2} provide projections of the Hamiltonian onto the basis operators serving to illustrate the interplay between linear (D) and bilinear (E,F) fields fundamental for the present ZQ-subspace involved polarization transfer. We should mention, in this respect, that both the FOM and the propagator power methods for periodic sequences with a finite effective field both provide good FOM functions, here relying on the stability of the linear field on the resonance condition over the targeted bandwidth. This is manifested by the projections of the effective Hamiltonian (in the effective field frame) onto $I_z$ and $S_z$ (panel D) forming the ZQ$_z$ field, and on effective bilinear field in panel F. The latter highlights that a good solution does not necessarily comply with optimization of, e.g., the $\tilde{S}_xI_x$ and $\tilde{S}_yI_y$ components in ZQ$_x$ but also the orthogonal components in ZQ$_y$ being less straightforward to interpret from panel E. The FOM function shown in panel G resembles very much the density operator calculated offset profile of the transfer in panel C. The latter comparing very to the experimental profile in panel H, reinforcing the remarkable properties of the FAST-EHT designed broadband DNP pulse sequences with impressive bandwidths.  

\subsection{FAST-EHT as an analytical tool: DNP resonances in the laboratory frame}

While the preceding sections have focused on the numerical efficiency of the operator Fourier Sawtooth expansion based optimal control, specifically its ability to evaluate the matrix logarithm and derivatives via straightforward matrix multiplications for high-precision numerical optimization of pulse sequences, the method may also serve as a useful analytical tool. To build intuition for how the expansion unpacks the effective Hamiltonian, we address here a relatively simple, albeit  instructive, example demonstrating how an analytically exact effective Hamiltonian can be obtained in SU(4). This may contribute to solving two outstanding challenges: ($i$) the complications of EEHT in  addressing SU($n$) problems with $n$ $\geq$ 4 analytically (as it needs analytically to derive eigenvalues), and ($ii$) importantly removes the need for complicating transformations into an interaction frame as at present needed to ensure convergence for all expansion based effective Hamiltonian methods. The effective Hamiltonian can be found in the laboratory frame. As such the operator Fourier Sawtooth expansion offers also an analytical alternative to AHT, EEHT, and Floquet theory. 

To illustrate this, we consider the basic  building block of a   DNP experiment with the aim of analytically unraveling the intrinsic structure of the NOVEL experiment \cite{NOVEL}.
The propagator responsible for longitudinal electron-to-proton polarization transfer ($S_z \rightarrow I_z$) may be expressed as
\begin{align}
U & = \exp\left(-i \frac{\pi}{2}S_y\right)\exp\left[-i  \left(\frac{B}{2} 2 I_x S_z + \omega_1 S_x + \omega_{0I} I_z\right)t\right]\exp\left(i \frac{\pi}{2}S_y\right) \quad ,
\end{align}
using the definitions from Eq. (\ref{DNP_ham}) and $\omega_1$ defining the amplitude (angular frequency) of the MW irradiation. The symmetry of this propagator, as discussed in the Supplementary Materials, restricts evolution to the Lie group $\mathrm{USp}(4)$, a subgroup of $\mathrm{SU}(4)$. The corresponding Lie algebra, $\mathfrak{usp}(4)$, is 10-dimensional and has a Cartan rank of 2. This symmetry implies the system is  governed by only two independent phases, forcing the four eigenvalues of the propagator to strictly emerge as two complex conjugate pairs. 
Since $\mathfrak{usp}(4)$ has Cartan rank two, the principal logarithm of the present propagator is completely specified by two independent commuting generator directions, $n_1$ and $n_2$, and their corresponding Cartan coordinates, $\phi_1$ and $\phi_2$, i.e.,
\begin{equation}
  \log U  =   \phi_1  n_1 + \phi_2  n_2 \quad .
    \label{Eq:logUDNPaxis}
\end{equation}
The operator Fourier Sawtooth expansion preserves these invariant Cartan directions at every order. Its successive harmonics reweight their spectral projectors and thereby reconstruct the scalar coefficients $\phi_1$ and $\phi_2$ as a Fourier Sawtooth series of the principal eigenphases. The group symmetry therefore determines the number and orientation of the independent commuting axes, while the operator Fourier Sawtooth expansion determines the principal rotation angle associated with each axis. 

Evaluating the propagator $U$ symbolically and projecting the leading sawtooth terms onto the zero-quantum (ZQ) and double-quantum (DQ) operators, $\mathrm{ZQ}_x = I_x S_x + I_y S_y$, $\mathrm{ZQ}_z = \frac{1}{2}(I_z - S_z)$, $\mathrm{DQ}_x = I_x S_x - I_y S_y$, and $\mathrm{DQ}_z = \frac{1}{2}(I_z + S_z)$, yields these two commuting contributions:
\begin{align}
   \phi_1 \, n_1 & =   -\frac{4i}{R_{ZQ}} \sum_{n=1}^{\infty} \frac{(-1)^{n+1}}{n} \sin\left(\frac{n R_{ZQ}}{4}\right) \Big[ B t\,\mathrm{ZQ}_x + 2 (\omega_{0I} + \omega_1) t\,\mathrm{ZQ}_z \Big] =  -\frac{i Bt}{2}\,\mathrm{ZQ}_x - i (\omega_{0I} + \omega_1)t\,\mathrm{ZQ}_z  \quad ,\\
    \phi_2 \, n_2 & = -  \frac{4i}{R_{DQ}} \sum_{n=1}^{\infty} \frac{(-1)^{n+1}}{n} \sin\left(\frac{n R_{DQ}}{4}\right) \Big[B t\,\mathrm{DQ}_x + 2  (\omega_{0I} - \omega_1)t\,\mathrm{DQ}_z \Big] = - \frac{i Bt}{2}\,\mathrm{DQ}_x - i (\omega_{0I} - \omega_1)t\,\mathrm{DQ}_z \quad ,
\end{align}
where $R_{\mathrm{ZQ}} = t\sqrt{B^2 + 4(\omega_{0I} + \omega_1)^2}$ and $R_{\mathrm{DQ}} =t \sqrt{B^2 + 4(\omega_{0I} - \omega_1)^2}$. In each subspace, the Fourier sawtooth series sums analytically to cancel the factor of $R_{\mathrm{ZQ}}$ or $R_{\mathrm{DQ}}$, recovering the exact effective Hamiltonian.

In DNP, the goal is to drive polarization transfer by allowing the electron–proton coupling to govern the effective Hamiltonian. Setting the matching condition $\omega_1 = -\omega_{0I}$ eliminates the longitudinal term in the ZQ subspace, leaving the transverse operator $\frac{B t}{2} \mathrm{ZQ}_x$ to drive the dynamics. Expressing the electron and proton polarizations as $S_z = \mathrm{DQ}_z - \mathrm{ZQ}_z$ and $I_z = \mathrm{DQ}_z + \mathrm{ZQ}_z$ , a $\pi$-rotation ($\theta =\frac{Bt}{2}= \pi$) within the ZQ manifold yields
\begin{equation}
U_{ZQ} S_z U_{ZQ}^{\dagger} =  e^{-i \pi ZQ_x} \left( DQ_z - ZQ_z \right) e^{i \pi ZQ_x}  =  DQ_z+ZQ_z = I_z \quad ,
\end{equation}
corresponding to complete polarization transfer from the electron to the proton. Simultaneously, in the off-resonant DQ subspace, the longitudinal offset far exceeds the transverse coupling ($\omega_{0I} \gg B/2$), aligning the effective rotation axis closely with $\mathrm{DQ}_z$. This truncates transverse nutation in the DQ manifold, keeping $\mathrm{DQ}_z$ invariant and preserving the transfer efficiency.

In the Supplementary Materials Text and Figure S6, we  demonstrate how this same analysis extends to the coupling of two pulses (as in the BEAM experiment \cite{BEAM}) without an electron offset alongside a numerical calculation including electron offset. 

\section{DISCUSSION}

In this work, we introduced a unified algebraic framework that reshapes the quantum optimal control landscape by establishing a fully differentiable bridge between the Lie group and its underlying Lie algebra. Historically, defining fidelity metrics entirely within the linear vector space of the Lie algebra has been prohibitively difficult due to the complex mapping required to extract the effective Hamiltonian. The introduced operator Fourier Sawtooth expansion and its Féjer-averaged variant forming the FAST-EHT framework eliminates this computational barrier, empowering users to optimize strictly in the Lie algebra, while simultaneously accelerating classical state-space optimization. Because the architecture yields exact analytical derivatives for both the sequence propagator and its matrix logarithm, traditional observable-based objective functions such as $\text{Tr}[U^n A^\dagger U^{\dagger n} C]$ can be evaluated with a computational cost that is strictly independent of $n$. By leveraging the  operator Féjer-averaged Fourier Sawtooth expansion,  FAST-EHT  extracts the effective Hamiltonian $\log U$ up to a predefined expansion order $N$ directly from the numerical sequence propagator, circumventing the cumbersome symbolic expansions typically required for operator differentiation in either domain. A defining feature of this architecture is its ability to natively output exact analytical derivatives, such as gradients and Hessians, of the matrix logarithm, bypassing the mathematically cumbersome and notoriously slow numerical approximations that traditionally cripple optimization runtimes. By evaluating the Lie-algebraic mapping entirely through  matrix multiplications and summations, the algorithm avoids the notoriously fragile numerical eigendecompositions and complex branch-cut tracking that usually plague matrix logarithms. Furthermore, incorporating Fejér averaging smoothly dampens the high-frequency cyclic oscillations (the Gibbs phenomenon) caused by abrupt truncation. This guarantees  convergence and yields a remarkably well-behaved optimization landscape, preventing gradient-based algorithms from becoming trapped in artificial local minima.

Physically, the FAST-EHT framework extends rigorously beyond the truncation assumptions inherent to classical AHT. It strictly reconstructs the fully dressed, non-linear multi-cycle dynamics, capturing exact active coupling strengths and rigorously bounding non-secular perturbative effects. The algebraic exactness of these analytical gradients is fully preserved even when the effective projection frame is dynamically shifting under time-dependent MW irradiation, a capability facilitated by the seamless integration of Direction Cosine Matrices. The broad validity of this method has been demonstrated experimentally on state-of-the-art hardware across highly distinct control challenges, natively handling both single-spin SU(2) broadband NMR inversion pulses and SU(4) multi-spin polarization transfer (pulsed DNP), resulting in new benchmark sequences in both areas. As an additional extremely important asset, the FAST-EHT method operates directly in the laboratory frame and thereby alleviates the need for complicated frequency-wise well-separated interactions frames. This not only ease the operation, but also opens up opportunities for designing asynchronous pulse sequences without design-wise binding to, e.g., MAS sample spinning or hetero-nuclear decoupling.

Importantly, because the algorithm operates strictly on the dimensionless boundary propagator rather than integrating temporal differential equations, it is fundamentally time-scale agnostic. While demonstrated here within the contexts of NMR and DNP, the purely algebraic nature of the framework extends to any field governed by finite-dimensional unitary evolution, including high-fidelity quantum gate synthesis, ultra-fast laser spectroscopy, and quantum error mitigation. Ultimately, by replacing complex symbolic derivative expansions with straightforward matrix multiplications, the FAST-EHT framework speaks the native language of modern computational hardware. This matrix-centric formulation ensures the optimization process can directly leverage the high-performance tensor processing and GPU acceleration driving modern data architectures, providing a robust, scalable, and universal toolkit for next-generation quantum control.

\section{MATERIALS AND METHODS}

\subsection{Computation and optimal control}
All numerical optimizations were implemented in WOLFRAM MATHEMATICA following the derivations in the Theory section. Examples of scripts used for FAST-EHT optimization of broadband SORDOR-type inversion pulses in SU(2) and broadband DNP pulse sequences in SU(4) can be found in Supplementary Materials. The latter contains scripts for figure-of-merit (FOM) based optimization as well as direct product of propagator in a state-to-state approach.

\subsection{SIMPSON and Matlab simulations}
The effective Hamiltonian optimal control pulse sequence derived using FAST-EHT was simulated using the open-source SIMPSON software package \cite{SIMPSON,SIMPSONOC,SIMPSONint} exploiting the recently incorporated EPR and DNP features \cite{SIMPSON-PP} and using simple Matlab \cite{MATLAB} scripts similar to those used in Ref. \cite{rCW_EEHT_DNP}. The SU(2) simulations of the SORDOR inversion pulses assumed a single $^1$H spin under conditions of a 950 MHz NMR spectrometer (22.3 T) and variation of the chemical shift offset relative to the isotropic chemical shift. The SU(4) simulations of pulsed DNP experiments assumed an $e^-$-$^1$H spin-pair with a hyperfine coupling constant is $T/(2\pi)$ = 0.8676 MHz (corresponding to an electron–nuclear distance of 4.5 Å), which for a single
crystallite with angle $\beta_{PL}$
= 45$^\circ$ between the electron–nuclear spin
axis and the external magnetic field corresponds to a pseudo-secular
coupling of $B/(2\pi)$ = $\frac{3}{2} \sin (2 \beta_{PL})/(2\pi)$ = 1.3015 MHz (see details in Ref. \cite{rCW_EEHT_DNP}).

\subsection{Samples}
FAST-EHT optimal control SORDOR-type  inversion-pulse experiments were performed using a 500 $\mu$l sample of deuterated water (observing residual protons) containing 50 mM Gd-CDTA to reduce $T_1$ relaxation. Fej\'er-averaged Fourier Sawtooth expansion based optimal control pulsed DNP and reference experiments were recorded at 80 K on a sample of 5 mM  trityl OX063 in a H$_2$O:D$_2$O:Glycerol-d$_5$ solution (1:3:6 by volume; we note that this sample has a higher concentration of protons relative to the commonly used DNP juice, which, due to a higher concentration of $^1$H, provides lower overall polarization transfer).

\subsection{Instrumentation and experimental parameters: NMR and pulsed DNP}
SORDOR-type inversion pulse experiments were performed on a 950 MHz Bruker Neo spectrometer (Bruker BioSpin, Rheinstetten, DE) equipped with a 5 mm TCI triple-resonance liquid-state NMR cryo probe. Optimal control broadband pulsed DNP experiments were carried out on a home-built X-band pulsed EPR/DNP spectrometer (based on the design of Doll \textit{et al.} \cite{Doll:2017wb}) equipped with a Keysight M8190A 14 bit/8GSa and Z\"urich Instruments HDWAG4 16 bit/2.4 GSa (Z\"urich Instruments, Z\"urich, CH) arbitrary waveform generators on electron and nuclear spins, respectively, a 2 kW Applied Systems Engineering 176 X TWT MW amplifier, a SpinCore  GX-5 iSpin NMR console (SpinCore Technologies Inc., Gainesville, FL), a 300 W NanoNord RF amplifier (NanoNord A/S, Aalborg, Denmark), and a Bruker MD4 electron-nuclear double resonance probe (Bruker BioSpin, Rheinstetten, DE) extended with an external tuning and matching circuit.

The NMR data were acquired with the FAST-EHT SORDOR pulses implemented as a shape with an RF field strength of 10 kHz followed by a 10.5 $\mu$s $\pi/2$ excitation pulse. The repetition delay was 6 s and the number of scans 4 for each offset value.

Pulsed DNP experiments were conducted using the  pulse sequence  shown in Fig. \ref{Fig:fig_DNP1}A using initial saturation of 
$^1$H with a set of 11 pulses of duration 1.44 $\mu$s, separated by 1 ms, and a solid-echo sequence  $\pi / 2 - t_{\text{SE}} - \pi / 2$  with $t_{\text{SE}}$ = 25 $\mu$s for readout. All RF pulses used an  RF field strength of 208.3 kHz, corresponding to a $\pi/2$ pulse time of 1.20 $\mu$s. For the transverse spin-locked sequences, the initial electron spin $(\pi/2)_y$ pulse used an MW field strength of 45.9 MHz with a pulse length of 4.75 ns. A repetition time of $t_{\text{rep}}=2$ ms was used for all experiments. A 5 s pumping time corresponding to 2500 pumps for the the one-dimensional offset profiles shown in panels D and H in Fig. 9 and panel H in Fig. 10 and Figs. S1 - S5. For the two-dimensional offset vs relative MW amplitude in panels F and J in Fig. 9, a 2 s pumping time (1000 pumps) was used. For all $S_x$ $\rightarrow$ $I_z$ offset profiles the flip pulse carrier frequency was kept at 0 MHz. Experimental polarization enhancements (denoted $\epsilon_{\text{p}}$) are defined as the ratio between the DNP-enhanced signal intensity and the thermal equilibrium signal intensity (recorded with a repetition time of 150 s, $5\cdot T_{1,n}=149$ s). All DNP transfer profiles were all phased so that a positive enhancement occurs at $\Delta\omega_S/(2 \pi)$ = 0 MHz. The experimentally optimized contact times and  MW amplitudes for the experimental DNP pulse sequences implemented in this work are shown in Supplementary Materials Table S3.

\subsection{FAST-EHT optimal control pulse sequences}
The FAST-EHT optimal control optimizations led to a number of SORDOR and DNP pulse sequences which are represented in Figures 8 - 10. The detailed pulse sequences are provided in Supplementary Materials Tables S1 and S2, also containing supplementary simulations in Figs. S1 - S5. 
For the DNP sequences we used an expansion order with around $N$ = 10 terms. A grid size of $0.01$ in the chemical offset dimension. The time of a typical optimization lasted around 10-15 minutes.  
The calculations were conducted on an Intel(R) Core(TM) i7-10700 CPU @ 2.90 GHz processor. 

\section*{Supplementary Materials}
Supplementary Text\\
Figures S1 - S6 \\
Tables S1 - S3\\

   \renewcommand{\refname}{References}  
 \putbib

\end{bibunit}

\section*{Acknowledgments}

 \paragraph*{Funding:}
 The authors acknowledge  support from the Novo Nordisk Foundation (NERD grant NNF22OC0076002), Novo Nordisk Foundation (NNF25OC0108443), the Carlsberg Foundation (grant CF24-1918), and the DeiC National HPC (g.a. DeiC-AU-L5-0078).
 
 \paragraph*{Author contributions:}
 Conceptualization:         T.U.,                 N.C.N.;
 Methodology:               T.U., J.P.C., A.B.N., N.C.N.;
 Software:                  T.U.,                 N.C.N.;
 Validations:               T.U., J.P.C., A.B.N., N.C.N.;
 Formal analysis:           T.U., J.P.C., A.B.N., N.C.N.;
 Investigation:             T.U., J.P.C., A.B.N., N.C.N.;
 Resources:                                       N.C.N.;
 Data curation:             T.U., J.P.C., A.B.N., N.C.N.;
 Writing original draft:    T.U.,                 N.C.N.;
 Writing-review \& editing: T.U., J.P.C., A.B.N., N.C.N.;
 Visualization:             T.U.,                 N.C.N.;
 Supervision:                                     N.C.N.;
 Project administration:                          N.C.N.;
 Funding acquisition:                             N.C.N.;

 \paragraph*{Competing interests:}
There are no competing interests to declare.

\paragraph*{Data and materials availability:}
All data needed to evaluate the conclusions of the paper are
present in the paper and/or the Supplementary Materials. 
This study did not generate new materials.

\clearpage
\begin{bibunit}

\newpage



\setcounter{figure}{0}
\setcounter{table}{0}
\setcounter{section}{0}
\setcounter{subsection}{0}
\setcounter{equation}{0}
\setcounter{page}{1} 

\Crefname{figure}{Fig.}{Figs.}
\renewcommand{\thefigure}{S\arabic{figure}}
\Crefname{table}{Table}{Tables}
\renewcommand{\thetable}{S\arabic{table}}
\renewcommand{\theequation}{S\arabic{equation}}

\renewcommand{\thesection}{S\arabic{section}}
\renewcommand{\thesubsection}{\arabic{subsection}}
\renewcommand{\thesubsubsection}{\arabic{subsection}.\alph{subsubsection}}
\renewcommand{\theparagraph}{\arabic{subsection}.\alph{subsubsection}.\arabic{paragraph}}


\begin{center}
\section*{Supplementary Materials:\\ \scititle}

\author{
	Thomas S. Untidt$^{1\ast}$,  \and José P. Carvalho$^{1}$, \and Anders B. Nielsen$^{1}$,  \and 
	Niels Chr. Nielsen$^{1\ast}$ \and
    \\
	\small$^{1}$ Department of Chemistry, Aarhus University,  Gustav Wieds Vej 14, DK-8000 Aarhus C, Denmark\\	%
	\small$^\ast$Corresponding authors: Email: ncn@chem.au.dk and tu@chem.au.dk
    }

\end{center}

\subsubsection*{This PDF file includes:}
Supplementary Text\\
Figures S1 - S6 \\
Tables S1 - S3\\

\newpage

\startcontents[supp]   
{\footnotesize
  \printcontents[supp]{}{1}{\section*{Contents}}
}

\section{Supplementary Text}
\label{S1}

The supplementary text includes a more detailed description of various aspects of the operator Fourier Sawtooth method, derivation of gradients (derivatives), an extended version of FOM optimization, analysis of numerical performance, the physics underlying the Fourier Sawtooth expansion, derivation of FOM gradients, and analytical derivation of DNP experiments to support the main text.

\subsection{The operator Fourier Sawtooth Expansion}

In this section, we provide a more detailed  derivation of the operator Fourier Sawtooth Expansion than presented in the main text.

\subsubsection{The classical scalar Fourier Sawtooth Expansion}

For a real phase $\theta \in (-\pi, \pi)$, the classical Fourier series for a sawtooth wave is given by
\begin{equation}
    \theta = 2 \sum_{n=1}^{\infty} \frac{(-1)^{n+1}}{n} \sin(n\theta) \quad .
\end{equation}
Using the complex exponential definition of the sine function, $\sin(n\theta) = \frac{1}{2i} \left( e^{in\theta} - e^{-in\theta} \right)$, we can rewrite this expansion directly in terms of phase
\begin{equation}
    i\theta = \sum_{n=1}^{\infty} \frac{(-1)^{n+1}}{n} \left( e^{in\theta} - e^{-in\theta} \right)\quad .
  \label{Eq:itheta}
\end{equation}
Because any complex scalar $z$ on the unit circle can be parameterized as $z = e^{i\theta}$, we inherently have $\log z = i\theta$. This phase identity serves as the foundation for the operator (or matrix) level expansion.

\subsubsection{Operator-valued Fourier Sawtooth Expansion}

By the spectral theorem, any unitary matrix $U$ is normal ($UU^\dagger = U^\dagger U$) and therefore unitarily diagonalizable. Its eigenvalues lie exactly on the complex unit circle. Thus, there exists a unitary matrix $V$ such that
\begin{equation}
    U = V \Lambda V^\dagger \quad ,
    \label{Eq:Uspec}
\end{equation}
where $\Lambda$ is a diagonal matrix whose elements are given by $\Lambda_{kk}=e^{i\theta_k}$.
The integer powers of $U$ and its conjugate transpose $U^\dagger$ follow directly
\begin{equation}
    U^n = V \Lambda^n V^\dagger \quad \text{and} \quad U^{\dagger n} = V \Lambda^{-n} V^\dagger  \quad .
\end{equation}
Subtracting these two expressions yields
\begin{equation}
    U^n - U^{\dagger n} = V \left( \Lambda^n - \Lambda^{-n} \right) V^\dagger \quad .
\end{equation}

The principal matrix logarithm of $U$ is defined by applying the scalar logarithm to its spectral decomposition in  Eq. (\ref{Eq:Uspec}) 
giving the diagonal elements $\log (\Lambda)_{kk}=i \theta_k$.
Because the scalar Fourier Sawtooth identity applies independently to every purely imaginary eigenvalue $i\theta_k$,  the series in   Eq. (\ref{Eq:itheta}) can be substituted directly into the  spectral decomposition. By factoring the sum outward and reapplying the basis transformation $V$, we arrive at the exact, operator-valued unitary Fourier Sawtooth expansion formula
\begin{equation}
    \log U = \sum_{n=1}^{\infty} \frac{(-1)^{n+1}}{n} \left( U^n - {U^\dagger}^n \right) \quad .
    \label{Eq:STsup}
\end{equation}

\subsubsection{Lie algebraic properties and numerical optimization}

Crucially, every individual term  in  Eq. (\ref{Eq:STsup}) evaluates to a strictly skew-Hermitian operator, since
\begin{equation}
    \left( U^n - {U^\dagger}^n \right)^\dagger = -\left( U^n -{U^\dagger}^n \right) \quad .
\end{equation}
Because the sum of skew-Hermitian matrices is strictly skew-Hermitian, any finite truncation of this series remains strictly confined within the
Lie algebra. 

This structural constraint is of massive importance in numerical quantum control. Standard approaches for evaluating $\log U$, such as the classical Mercator series 
\begin{equation}
\log U = \sum_{n=1}^{\infty} \frac{(-1)^{n+1}}{n} (U-E)^n \quad ,
\end{equation}
with $E$ being the identity matrix, produce terms that are not individually skew-Hermitian. Truncating the Mercator series introduces non-unitary drift, which corrupts exact matrix logarithms and degrades the analytical derivatives, such as gradients and Hessians, required for robust parameter optimization. Furthermore, while standard numerical solvers (such as inverse scaling and squaring) may avoid this drift, extracting exact analytical gradients through their recursive matrix roots and Padé approximants is computationally prohibitive. The introduced operator Fourier Sawtooth expansion completely circumvents this issue, ensuring that all dynamic updates natively respect the system's underlying geometry.

\subsection{Analytical coordinate transformation: Leveraging the Fourier Sawtooth expansion}
\label{sec:analytical_transformation}

In this section, we present features of the operator Fourier Sawtooth expansion induced by coordinate transformation.
In pulse-modulated spin dynamics, the system evolution over a modulation window of length $t_m$ is governed by a unitary propagator $U$. The effective Hamiltonian is obtained directly from the matrix logarithm of the propagator,
\begin{equation}
\label{eq:Heff_def}
H_{\text{eff}} =  \frac{i \log U}{ \ t_m  } \quad ,
\end{equation}
where the branch of the logarithm is chosen consistently with the effective-frame construction. A central advantage of the operator Fourier Sawtooth framework is that the gradient of $\log U$ with respect to the underlying control (e.g., RF or MW irradiation) pulse parameters is available analytically. Consequently, this gradient can be propagated downstream through the effective Hamiltonian, effective-field components, tilted-frame axes, and transformed operators without finite-difference evaluations of the coordinate transformation itself.

For a coupled two-spin system (I and S), the local effective-field components along the Cartesian axes are obtained by projecting $H_{\text{eff}}$ onto the corresponding single-spin basis operators using real projection maps
\begin{equation}
\label{eq:a_proj}
a_j^{(I)} = \frac{\text{Tr}\left[H_{\text{eff}} \, I_j\right]}{\text{Tr}\left[I_j^2\right]}, \quad j \in \{x, y, z\} \quad ,
\end{equation}
with an analogous definition for the S spin.
Recalling that the derivative may be obtained as
\begin{equation}
\label{eq:Heff_deriv}
\frac{\partial H_{\text{eff}}}{\partial c} = \frac{i}{ \, t_m } \frac{\partial \log U}{\partial c} \quad ,
\end{equation}
one immediately arrives at the following expression for the parameter derivatives
\begin{equation}
\label{eq:a_deriv}
a_j^{(I)\prime} = \frac{\partial a_j^{(I)}}{\partial c} = \frac{\text{Tr}\left[H_{\text{eff}}' \, I_j\right]}{\text{Tr}\left[I_j^2\right]} \quad ,
\end{equation}
using the notation $H_{\text{eff}}' = \partial H_{\text{eff}}/\partial c$.

\subsubsection{Construction of the Direction Cosine Matrices (DCM's)}
To maintain physical insight into spin dynamics, it may  prove useful to transform the description into a tilted frame with the effective field aligned along the $z$ direction. This provides a unique definition of transverse linear and bilinear operators such as planar mixing zero- or double-quantum Hamiltonians being an integral part in many magnetic resonance experiments.

To define the local tilted frame for spin $I$, the effective-field vector
\begin{equation}
\label{eq:a_vec}
\mathbf{a}^{(I)} = \left( a_x^{(I)}, a_y^{(I)}, a_z^{(I)} \right)^T
\end{equation}
is normalized to establish the primary local quantization axis,
\begin{equation}
\label{eq:z_axis}
\tilde{\mathbf{z}}^{(I)} = \frac{\mathbf{a}^{(I)}}{\|\mathbf{a}^{(I)}\|} \quad .
\end{equation}
A complete orthonormal basis $\{\tilde{\mathbf{x}}^{(I)}, \tilde{\mathbf{y}}^{(I)}, \tilde{\mathbf{z}}^{(I)}\}$ is then constructed using an adaptive reference vector in order to avoid the cross-product singularity that occurs when $\tilde{\mathbf{z}}^{(I)}$ is nearly parallel to the laboratory $y$-axis. Specifically,
\begin{equation}
\label{eq:r_ref}
\mathbf{r}_{\text{ref}}^{(I)} = \begin{cases} 
\mathbf{x}_{\text{Lab}}, & \|\tilde{\mathbf{z}}^{(I)} \times \mathbf{y}_{\text{Lab}}\|_2 < 10^{-10} \quad , \\ 
\mathbf{y}_{\text{Lab}}, & \text{otherwise} \quad . 
\end{cases}
\end{equation}
The transverse and binormal axes are subsequently defined as
\begin{equation}
\label{eq:x_raw}
\mathbf{x}_{\text{raw}}^{(I)} = \tilde{\mathbf{z}}^{(I)} \times \mathbf{r}_{\text{ref}}^{(I)}, \quad \tilde{\mathbf{x}}^{(I)} = \frac{\mathbf{x}_{\text{raw}}^{(I)}}{\|\mathbf{x}_{\text{raw}}^{(I)}\|} \quad ,
\end{equation}
and
\begin{equation}
\label{eq:y_axis}
\tilde{\mathbf{y}}^{(I)} = \tilde{\mathbf{z}}^{(I)} \times \tilde{\mathbf{x}}^{(I)} \quad .
\end{equation}
These mutually orthogonal unit vectors constitute the rows of the Direction Cosine Matrix (DCM) for spin $I$, which maps the laboratory frame coordinates into the local effective frame
\begin{equation}
\label{eq:dcm_def}
\text{DCM}^{(I)} = \begin{bmatrix} 
\left(\tilde{\mathbf{x}}^{(I)}\right)^T \\[4pt]
\left(\tilde{\mathbf{y}}^{(I)}\right)^T \\[4pt] 
\left(\tilde{\mathbf{z}}^{(I)}\right)^T 
\end{bmatrix} \quad .
\end{equation}
The same construction may be applied independently to spin $S$, yielding $\text{DCM}^{(S)}$. The resulting frame is locally nonsingular with respect to the cross-product construction, except at the intrinsic singularity $\|\mathbf{a}^{(I,S)}\| \to 0$.

\subsubsection{Analytical derivatives of the effective-frame axes}
\label{sec:analytic_derivs}

Since the effective-frame axes are constructed entirely from $H_{\text{eff}}$, their parameter derivatives follow directly from the derivative of the effective Hamiltonian established in Eqs.~\eqref{eq:Heff_deriv} and \eqref{eq:a_deriv}.

For notational simplicity, let $\mathbf{a} = (a_x, a_y, a_z)^T$ and $\mathbf{a}' = \partial \mathbf{a} / \partial c$. Applying the quotient rule to Eq.~\eqref{eq:z_axis} gives
\begin{equation}
\label{eq:z_deriv}
\tilde{\mathbf{z}}' = \frac{\mathbf{a}' \|\mathbf{a}\| - \mathbf{a} \|\mathbf{a}\|'}{\|\mathbf{a}\|^2} \quad ,
\end{equation}
using 
\begin{equation}
\label{eq:norm_a_deriv}
\|\mathbf{a}\|' = \frac{a_x a_x' + a_y a_y' + a_z a_z'}{\|\mathbf{a}\|} \quad .
\end{equation}
For a fixed reference vector $\mathbf{r}_{\text{ref}}$ within a given branch of Eq.~\eqref{eq:r_ref}, the derivative of the raw transverse vector is
\begin{equation}
\label{eq:x_raw_deriv}
\mathbf{x}_{\text{raw}}' = \tilde{\mathbf{z}}' \times \mathbf{r}_{\text{ref}} \quad ,
\end{equation}
while
\begin{equation}
\label{eq:norm_x_raw_deriv}
\|\mathbf{x}_{\text{raw}}\|' = \frac{\mathbf{x}_{\text{raw}} \cdot \mathbf{x}_{\text{raw}}'}{\|\mathbf{x}_{\text{raw}}\|} \quad .
\end{equation}
Consequently,
\begin{equation}
\label{eq:x_deriv}
\tilde{\mathbf{x}}' = \frac{\mathbf{x}_{\text{raw}}' \|\mathbf{x}_{\text{raw}}\| - \mathbf{x}_{\text{raw}} \|\mathbf{x}_{\text{raw}}\|'}{\|\mathbf{x}_{\text{raw}}\|^2} \quad ,
\end{equation}
and the binormal derivative follows from the product rule,
\begin{equation}
\label{eq:y_deriv}
\tilde{\mathbf{y}}' = \tilde{\mathbf{z}}' \times \tilde{\mathbf{x}} + \tilde{\mathbf{z}} \times \tilde{\mathbf{x}}' \quad .
\end{equation}
These expressions provide the analytical parameter sensitivities of the complete local effective frame.

\subsubsection{Extension to coupled two-spin product operators}

For a coupled spin system, the effective-frame single-spin operators are constructed by rotating the laboratory-frame operators into the local tilted frame. This transformation is compactly represented using the Direction Cosine Matrix defined in Eq.~\eqref{eq:dcm_def}. Let the vectors of single-spin basis operators be denoted as $\mathbf{I} = (I_x, I_y, I_z)^T$ and $\tilde{\mathbf{I}} = (\tilde{I}_x, \tilde{I}_y, \tilde{I}_z)^T$. The effective-frame operators are then given by
\begin{equation}
\label{eq:I_tilde}
\tilde{\mathbf{I}} = \text{DCM}^{(I)} \mathbf{I}, \quad \text{and} \quad \tilde{\mathbf{S}} = \text{DCM}^{(S)} \mathbf{S} \quad .
\end{equation}
Here the matrix multiplication acts on the operator-valued vectors component-wise. Because the laboratory-frame operators $\mathbf{I}$ and $\mathbf{S}$ are invariant with respect to the control parameter $c$, the parameter derivative of the transformed operators requires differentiating only the rotation matrices
\begin{equation}
\label{eq:I_tilde_deriv}
\frac{\partial \tilde{\mathbf{I}}}{\partial c} = \frac{\partial \text{DCM}^{(I)}}{\partial c} \mathbf{I}  \quad .
\end{equation}
Here, the differentiated DCM is simply the matrix whose rows are the vector derivatives evaluated in Section~2.b
\begin{equation}
\label{eq:dcm_deriv}
\frac{\partial \text{DCM}^{(I)}}{\partial c} = \begin{bmatrix} 
\left(\tilde{\mathbf{x}}^{(I)}\right)'^T \\[4pt]
\left(\tilde{\mathbf{y}}^{(I)}\right)'^T \\[4pt]
\left(\tilde{\mathbf{z}}^{(I)}\right)'^T 
\end{bmatrix} \quad .
\end{equation}

With the single-spin operator derivatives fully defined, the parameter sensitivities of the bilinear product operators follow directly from the product rule. For example, a transformed two-spin operator $\tilde{I}_j \tilde{S}_k$ differentiates as
\begin{equation}
\label{eq:product_rule}
\frac{\partial (\tilde{I}_j \tilde{S}_k)}{\partial c} = \left( \frac{\partial \tilde{I}_j}{\partial c} \right) \tilde{S}_k + \tilde{I}_j \left( \frac{\partial \tilde{S}_k}{\partial c} \right) \quad ,
\end{equation}
where $\frac{\partial \tilde{I}_j}{\partial c}$ and $\frac{\partial \tilde{S}_k}{\partial c}$ are simply the $j$-th and $k$-th elements of the vectors evaluated in Eq.~\eqref{eq:I_tilde_deriv}.

To make this computationally explicit, consider the calculation for the derivative of the transverse coupling operator $\tilde{I}_x \tilde{S}_x$. The tilted operator $\tilde{I}_x$ and its derivative are determined exclusively by the first rows of the rotation matrix and its parameter derivative, respectively
\begin{equation}
\label{eq:Ix_explicit}
\tilde{I}_x = \sum_{p \in \{x,y,z\}} \text{DCM}^{(I)}_{1,p} I_p, \quad \text{and} \quad \frac{\partial \tilde{I}_x}{\partial c} = \sum_{p \in \{x,y,z\}} \left[\frac{\partial \text{DCM}^{(I)}}{\partial c}\right]_{1,p} I_p  \quad .
\end{equation}
Applying the analogous row-extraction for the $S$ spin yields $\tilde{S}_x$ and $\partial \tilde{S}_x / \partial c$. The derivative of the bilinear operator is then constructed directly via the product rule
\begin{equation}
\label{eq:IxSx_deriv}
\frac{\partial (\tilde{I}_x \tilde{S}_x)}{\partial c} = \left( \sum_{p} \left[\frac{\partial \text{DCM}^{(I)}}{\partial c}\right]_{1,p} I_p \right) \tilde{S}_x + \tilde{I}_x \left( \sum_{q} \left[\frac{\partial \text{DCM}^{(S)}}{\partial c}\right]_{1,q} S_q \right)  \quad .
\end{equation}
Because this formulation relies solely on scalar multiplications of static laboratory-frame operators and matrix elements, it is highly optimized for vectorized numerical implementation.

This matrix-vector formulation provides a systematic differentiation pathway for effective-frame fidelity functions without requiring finite-difference evaluations of the coordinate transformation. In particular, when the operator Fourier Sawtooth expansion is truncated at a finite order, the resulting derivatives are exact for the corresponding Fourier Sawtooth approximation to $\log U$.

\subsection{Derivatives for the operator Fourier Sawtooth expansion}

The speed of numerical optimization is dramatically positively impacted upon knowledge of expressions for the gradient and Hessian. This is especially true in quantum problems where large matrices leads to expensive eigen-system routines that have to be called many times.

\subsubsection{The gradient of $\log U$  }
The expression for the operator Fourier Sawtooth formula makes it evident that numerically we only need to focus on the part containing the powers of $U$. The Hermitian conjugate part is numerically achieved very cheaply by taking the Hermitian conjugate to the part containing the powers of $U$. Also, as will be clear  from the following, including many terms from the operator Fourier Sawtooth expression, the gradient calculation is very cheap because we can leverage on already layered expressions in memory and cheap extra matrix multiplications. Crucially, the entire recursive architecture is anchored by the first-order gradient of the single-period propagator $G^{(1)}_i = \partial U / \partial c_i$. This term acts as the 'seed' for the entire expansion. Once this initial gradient is computed, using standard techniques like the Wilcox expansion\cite{wilcox:1967aa}  or the piecewise-constant approximation, the derivatives for all higher powers $U^n$ follow automatically through pure matrix multiplications. This eliminates the need for repeated, expensive operator differentiations. 

Let us recap what we already have in memory as a starting point, namely this list of propagators
\begin{equation}
\{U_m, \dots, U_1\} \quad ,
\end{equation}
alongside the full $U$ expression
\begin{equation}
U = U_m U_{m-1} \cdots U_1 \quad .
\label{Eq:Ucorrect}
\end{equation}
Next, for the numerical optimization and memory, we calculate the coefficients $G_i^{(1)}$ for $U$ defined as
\begin{align}
\frac{\partial U}{\partial c_1} &= U_m \cdots U_2 \dot{U}_1 = G_1^{(1)} \quad , \\
\frac{\partial U}{\partial c_2} &= U_m \cdots U_3 \dot{U}_2 U_1 = G_2^{(1)} \quad , \\
&\;\;\vdots \nonumber \\
\frac{\partial U}{\partial c_m} &= \dot{U}_m U_{m-1} \cdots U_1 = G_m^{(1)} \quad .
\end{align}
While the derivatives of the individual propagators $\dot{U}_i$ can be evaluated analytically via the Wilcox formula (1), assembling the full gradient requires chaining these local derivatives with the surrounding time evolution. To compute this efficiently and avoid redundant matrix multiplications during the recursion, we compute and store the lists of prefix and suffix propagators
\begin{align}
  &\{U_1,\, U_2 U_1,\, \dots,\, U_{m-1} \cdots U_2 U_1\}  \label{Eq:Ufwd} \quad , \\
&\{U_m \cdots U_3 U_2,\, U_m \cdots U_4 U_3,\, \dots,\, U_m U_{m-1},\, U_m\} \label{Eq:Ubwd}
\quad .
\end{align}
When we calculated the full propagator in Eq. (\ref{Eq:Ucorrect}), all terms in Eq. (\ref{Eq:Ufwd}) were already computed and are available in memory. However, we do need to calculate the list in Eq. (\ref{Eq:Ubwd}), amounting to $(m-2)$ new matrix multiplications.

In summary, to find the first part $G_i^{(1)}$ of the gradient calculation, we need to calculate the derivative of the individual propagators and the list in Eq. (\ref{Eq:Ubwd}). The derivative is potentially more expensive than the matrix multiplication. For a practical implementation in an algorithm, this can be written as
\begin{align}
\{G_1^{(1)}, \dots, G_m^{(1)}\} ={} &\{U_m \cdots U_2,\, U_m \cdots U_3,\, \dots,\, U_m,\, E\} \nonumber \\
&\{\dot{U}_1, \dots, \dot{U}_m\} \, \{E,\, U_1,\, U_2 U_1,\, \dots,\, U_{m-1} \cdots U_1\} \label{Eq:GradCorrect} \quad ,
\end{align}
where $E$ is the identity matrix and each entry in the lists is a matrix. The notation used means $\{A,B\}\{C,D\} = \{AC, BD\}$ with the lists containing matrices of the same dimension. This generates all the $G_i^{(1)}$.

Finding the gradient of $\log U$ in the operator Fourier Sawtooth expansion setting is equivalent to finding the gradient of the various powers of $U^n$. The cornerstone of why a  recursion appears is due to the product rule
\begin{equation}
       \frac{\partial U^n}{\partial c_k} = \left(\frac{\partial U}{\partial c_k}\right)U^{n-1} + U \left(\frac{\partial U^{n-1}}{\partial c_k}\right) \quad .
\end{equation}
The gradient of $\log U$ is conducted term by term and it is readily seen that higher orders are defined recursively from prior orders. 
More precisely, let the superscript indicate the averaging order of the operator Fourier Sawtooth expansion and the subscript $i$ refers to the $i$'th pulse variable
\begin{align}
 \frac{\partial U}{\partial c_i} &=    G_i^{(1)}   \\ 
   \frac{\partial U^2}{\partial c_i}&=    G_i^{(2)}=        G_i^{(1)} U  +U G_i^{(1)}  \label{Eq:G22} \\
      \vdots \nonumber \\
      \frac{\partial U^n}{\partial c_i}&= G_i^{(n)} =   G_i^{(1)}  U^{n-1}  +U G_i^{(n-1)} \quad . \label{Eq:GradientZero}
\end{align}
Adding the pieces together, for the $U^n$ part we end up with this calculation of the  gradient for the operator Fourier Sawtooth expansion at a truncation level $N$ 
\begin{equation}
     G_i = G_i^{(1)}-\frac{1}{2}G_i^{(2)}+ \dots + \frac{(-1)^{(N+1)}}{N} G_i^{(N) } \quad . \label{Eq:GSup}
\end{equation}
It should be kept in mind that if you want to look at the gradient to expansion order $N$, it is only relevant if the operator Fourier Sawtooth expansion is also calculated to order $N$. Therefore, all the powers of $U$ up to order $N$ are already in the memory alongside the necessary first order gradients  $G_i^{(1)}$.
The computational efficiency of this framework hinges entirely on this exact first-order linear recurrence relation. By dynamically generating higher-order derivatives from the cached $(n-1)$ states, the algorithm avoids redundant operator differentiations. Furthermore, because the underlying propagators are strictly unitary, we only need to compute the forward coefficients during this recursion. The corresponding Hermitian conjugate terms are simply reconstructed and subtracted during the final gradient assembly giving the total gradient $G_i - G_i^\dagger$.

From a computational perspective, extending the operator Fourier Sawtooth expansion to higher orders is highly efficient. Because the requisite matrix powers and their derivatives are evaluated recursively and stored in memory, the incremental computational overhead of adding an extra term is strictly constant, regardless of the expansion order. Furthermore, since the final operator and its total derivatives are constructed as linear combinations of these cached recursive terms, advanced regularization and smoothing techniques, such as Fejér averaging, can be implemented at zero additional computational cost. Suppressing truncation oscillations and accelerating convergence is achieved trivially by modifying the scalar weights during the final assembly.

\subsubsection{The Hessian of $\log U$ via the operator Fourier Sawtooth expansion}

The analytical evaluation of the Hessian of $\log U$ can also be achieved without incurring exponential scaling penalties. Following the recursive logic established for the gradient, we exploit the linearity of differentiation to compute the Hessian term-by-term. As established, incorporating exact second-order curvature information via the Hessian ensures rapid asymptotic convergence to the theoretical maximum fidelity, completely circumventing the stagnation in shallow local valleys that notoriously plagues first-order gradient methods.
The Hessian calculation heavily leverages on the matrices already stored in memory from the gradient evaluation. The primary new quantities required are the second-order partial derivatives of the individual slice propagators, denoted as $\ddot{U}_i =  \partial^2 U_i / \partial c_i^2$. 

Symbolically the Hessian $H$ takes the form of a symmetric block matrix
\begin{equation}
H = \begin{bmatrix} 
H_{11} & H_{12} & \dots & H_{1m} \\
H_{21} & H_{22} & \dots & H_{2m} \\
\vdots & \vdots & \ddots & \vdots \\
H_{m1} & H_{m2} & \dots & H_{mm} 
\end{bmatrix} \quad .
\end{equation}

Using the operator Fourier Sawtooth expansion, we first address the lowest-order approximation in the series expansion, namely the linear term $U$. As with the gradient, we temporarily omit the Hermitian conjugate part without loss of generality, as it can be reconstructed efficiently at the final assembly. We evaluate this base approximation step-by-step to demonstrate that higher-order terms are defined purely through recursive combinations of previously computed, memory-layered matrices. 

For the first linear term $U$ in the series expansion, the diagonal blocks $H_{ii} = \partial^2 U / \partial c_i^2$ require the second-order derivative of the individual propagators, evaluated analytically via the Wilcox expansion \cite{wilcox:1967aa}. The off-diagonal elements for the first term in the series expansion evaluate to 
\begin{equation}
\frac{\partial^2 U}{\partial c_i \partial c_j} = H_{ij} \quad . 
\end{equation}
To be concrete, the first block-row of the Hessian for the linear term ($k > 1$) takes the form
\begin{equation}
\frac{\partial^2 U}{\partial c_1 \partial c_k} = U_m \cdots U_{k+1} \dot{U}_k U_{k-1} \cdots U_2 \dot{U}_1 = H_{1k} \quad ,
\end{equation}
and in general, the off-diagonal elements ($i < j$) evaluating the $U$ term are expressed as
\begin{equation}
\frac{\partial^2 U}{\partial c_i \partial c_j} = U_m \cdots U_{j+1} \dot{U}_j U_{j-1} \cdots U_{i+1} \dot{U}_i U_{i-1} \cdots U_1 \label{Eq:Hess1}\quad .
\end{equation}
This mathematical structure translates  into an algorithmic implementation. Importantly, the intermediate propagator segments $U_{j-1} \cdots U_{i+1}$ in Eq. (\ref{Eq:Hess1}) never need to be constructed or stored separately. By exploiting the unitarity of the cached prefix products $P_k = U_k \cdots U_1$ 
, we can write $U_{j-1} \cdots U_{i+1} = P_{j-1} P_i^\dagger$. 
By simply retrieving these pre-layered matrices and combining them with the local first derivatives ($\dot{U_i}$), the first row of the Hessian (excluding the separately calculated diagonal  $H_{11}$) is structurally organized as
\begin{align}
\{H_{12}, \dots, H_{1m}\} ={} &\{U_m \cdots U_3,\, U_m \cdots U_4,\, \dots,\, U_m,\, E\} \, \{\dot{U}_2, \dot{U}_3, \dots, \dot{U}_m\} \nonumber \\
&\{E,\, U_2,\, U_3 U_2,\, \dots,\, U_{m-1} \cdots U_2\} \, \dot{U}_1 \quad .
\end{align}
Due to the symmetry of the Hessian matrix, elements such as $H_{21} = H_{12}$ are already known. The remaining elements of the second row (apart from the diagonal $H_{22}$) follow a similarly organized structure, again entirely reusing the memory-cached propagator lists
\begin{align}
\{H_{23}, \dots, H_{2m}\} ={} &\{U_m \cdots U_4,\, U_m \cdots U_5,\, \dots,\, U_m,\, E\} \, \{\dot{U}_3, \dot{U}_4, \dots, \dot{U}_m\} \nonumber \\
&\{E,\, U_3,\, U_4 U_3,\, \dots,\, U_{m-1} \cdots U_3\} \, \dot{U}_2 U_1 \quad .
\end{align}
As with the gradients, the list of $U_i$ products remains central, eliminating the need to recalculate the system's time evolution. The only newly introduced computations are the analytical diagonal elements $H_{ii}$ (which require $\ddot{U}_i$). With these base terms computed, the Hessian for the first term in the operator Fourier Sawtooth expansion is resolved strictly through matrix multiplications.

Next, we establish that the Hessian for higher-order terms can be derived directly from the linear term $U$ via a simple recursive relation. Taking the partial derivative with respect to $c_i$ and applying the product rule  yields
\begin{equation}
\frac{\partial}{\partial c_i}\left(\frac{\partial U^n}{\partial c_j}\right) = \frac{\partial}{\partial c_i}\left( \frac{\partial U}{\partial c_j} U^{n-1} + U \frac{\partial U^{n-1}}{\partial c_j} \right) \quad ,
\end{equation}
leading to the expansion
\begin{equation}
\frac{\partial^2 U^n}{\partial c_i \partial c_j} = \left(\frac{\partial^2 U}{\partial c_i \partial c_j}\right) U^{n-1} + \left(\frac{\partial U}{\partial c_j}\right)\left(\frac{\partial U^{n-1}}{\partial c_i}\right) + \left(\frac{\partial U}{\partial c_i}\right)\left(\frac{\partial U^{n-1}}{\partial c_j}\right) + U \left(\frac{\partial^2 U^{n-1}}{\partial c_i \partial c_j}\right) \quad . 
\end{equation}
Substituting our previously defined block matrix notation ($G_i$ for gradient elements and $H_{ij}$ for Hessian elements), this transforms into an explicit recurrence relation
\begin{equation}
\frac{\partial^2 U^n}{\partial c_i \partial c_j} = H_{ij}^{(1)} U^{n-1} + G_j^{(1)} G_i^{(n-1)}+ G_i^{(1)} G_j^{(n-1)}  + U H_{ij}^{(n-1)} \quad .
\end{equation}
This demonstrates that the entire Hessian hierarchy can be generated iteratively
\begin{align}
\frac{\partial^2 U}{\partial c_i \partial c_j} &= H_{ij}^{(1)} \\
\frac{\partial^2 U^2}{\partial c_i \partial c_j} &= H_{ij}^{(2)} = H_{ij}^{(1)} U+ G_j^{(1)} G_i^{(1)} + G_i^{(1)} G_j^{(1)}  + U H_{ij}^{(1)}  \\
&\vdots \nonumber \\
\frac{\partial^2 U^n}{\partial c_i \partial c_j} &= H_{ij}^{(n)} = H_{ij}^{(1)} U^{n-1}+ G_j^{(1)} G_i^{(n-1)} + G_i^{(1)} G_j^{(n-1)}  + U H_{ij}^{(n-1)} \quad . 
\end{align}
Consequently, relating to the $U^n$ part the full exact Hessian for a $N$'th order operator Fourier Sawtooth expansion is assembled via the weighted scalar sum of these recursive terms
\begin{equation}
H_{ij} = H_{ij}^{(1)} - \frac{1}{2}H_{ij}^{(2)} + \dots + \frac{(-1)^{(N+1)}}{N} H_{ij}^{(N)} \label{Eq:Hess}\quad . 
\end{equation}
We note that Eq. (\ref{Eq:Hess}) represents the forward contribution. The full Hessian of $\log U$ is recovered by subtracting its Hermitian conjugate, $H_{ij} - \bigl(H_{ij})^\dagger$.
By analytically establishing both the exact gradient and Hessian through this recursive architecture, we provide a highly robust, memory-optimized framework for  operator Fourier Sawtooth expansion based optimal control. Crucially, because these operations rely on cascading matrix multiplications rather than recursive numerical derivative approximations, this method successfully avoids the exponential computational scaling that traditionally limits the application of second-order techniques in complex quantum modeling.

\subsubsection{Propagator-based intuition for derivatives}

To gain physical intuition behind these recursive gradients and Hessians, it is instructive to view $U^n$ as a chronological sequence of $n$ identical quantum operations. Rather than analyzing all $n$ cycles at once, we imagine taking an existing $(n-1)$ cycle evolution $U^{n-1}$ and appending one new cycle $U$ to the end
\begin{equation}
U^n = U \cdot U^{n-1} \quad . 
\end{equation}
If we perturb a control variable $c_i$, the resulting first-order sensitivity of the new $n$-cycle system can arise in only two ways:
\begin{itemize}
    \item Perturbation in the newly added step: The prior $(n-1)$ cycles evolve unperturbed, and the variation occurs during the newly appended cycle: $G_i^{(1)} U^{n-1}$
    \item Perturbation in the prior system: The variation occurs somewhere within the existing $(n-1)$ cycle history, and the newly appended cycle propagates that perturbed state forward unchanged: $U G_i^{(n-1)}$
\end{itemize}
The total first-order response is simply the sum of these two pathways.

The same logic extends directly to the Hessian. When introducing simultaneous perturbations to two variables, $c_i$ and $c_j$, there are precisely four ways they can be distributed between the prior system and the newly added step:
\begin{itemize}
    \item Both variations occur in the newly added step: $H_{ij}^{(1)} U^{n-1}$
    \item Both variations occur within the prior $(n-1)$ steps: $U H_{ij}^{(n-1)}$
    \item Variable $c_i$ varies in the newly added step, while $c_j$ varies in the prior $(n-1)$  steps: $G_i^{(1)} G_j^{(n-1)}$
    \item Variable $c_j$ varies in the newly added step, while $c_i$ varies in the prior  $(n-1)$  steps: $G_j^{(1)} G_i^{(n-1)}$
\end{itemize}
Summing these four pathways directly recovers the algebraic recurrence relation for the Hessian. Physically, the cross-terms $G_i^{(1)} G_j^{(n-1)}$ and $G_j^{(1)} G_i^{(n-1)}$ capture how a perturbation earlier in the sequence propagates forward and alters the system's sensitivity to a subsequent perturbation in the newly added step.

In summary, advancing from order $n-1$ to $n$ does not require recalculating perturbations from scratch: the dynamical sensitivity of the first $n-1$ cycles is already encapsulated in $G_i^{(n-1)}$ and $H_{ij}^{(n-1)}$, so adding a new cycle $U$ simply updates that history recursively.

\subsection{Numerical Performance}

In practical applications of the operator Fourier Sawtooth and the Fejér averaged operator Fourier Sawtooth expansion for optimal control design of advanced pulse methods, it is relevant to address the numerical performance of the method. This is accomplished here by counting matrix operations and reducing these using the Paterson-Stockmeyer protocol \cite{PatersonStockmeyer1973}.

\subsubsection{Counting matrix operations}
To formalize the computational complexity of this framework, we evaluate the required matrix operations involved in establishing the gradient. Consider the first-order approximation of the operator Fourier Sawtooth expansion for a sequence of $m$ pulses
\begin{equation}
U = U_m U_{m-1} \dots  U_1 \quad . 
\end{equation}
The baseline memory accounting and computational cost for this initial first-order step is as follows:
\begin{itemize}
    \item Evaluating the individual slice propagators $U_i$ requires $m$ matrix exponentials.
    \item Constructing the  prefix and suffix propagators propagator lists Eqs. (\ref{Eq:Ufwd} - \ref{Eq:Ubwd}) requires around $2m$ matrix multiplications.
    \item Evaluating the local slice derivatives $\dot{U}_i$ requires another $m$ matrix operations (typically exponentials or exact Wilcox evaluations).
    \item Assembling the first-order gradient $G_i^{(1)}$ (Eq. (\ref{Eq:GradCorrect})) requires $2m$ matrix multiplications.
\end{itemize}
This initial setup constitutes the fixed overhead required for any exact gradient-based optimization on the unitary manifold. The operator Fourier Sawtooth expansion does not replace this infrastructure, rather it directly reuses it but now in the Lie algebra which forms a linear vector space. As demonstrated by the recursive relations in Eq. (\ref{Eq:GSup}), evaluating higher-order derivatives does not require calculating new operator commutators or matrix exponentials from scratch. Instead, the higher-order gradients are constructed entirely through simple matrix multiplications and permutations of the already cached $G_i^{(1)}$ and $U$ matrices. Because all the necessary dynamical information is already captured within these first-order arrays, computing higher-order expansions reduces strictly to computationally cheap linear combinations,  circumventing exponential scaling.

To illustrate this, consider the marginal cost of advancing to the second-order operator Fourier Sawtooth expansion. The incremental requirements are minimal:
\begin{itemize}
    \item The squared global propagator $U^2$ requires exactly $1$ matrix multiplication, as $U$ is already cached (the Hermitian conjugate part is obtained trivially)
    \item The second-order gradient $G_i^{(2)}$ (Eq. \ref{Eq:G22}) ) requires $2m$ matrix multiplications, as it simply involves linear combinations of the $m$ cached $G_i^{(1)}$ matrices with $U$
\end{itemize}
This highlights the strict recursive efficiency of the algorithm. Every subsequent expansion order incurs a fixed marginal cost of exactly $2m$ matrix multiplications. 

In summary, the operator Fourier Sawtooth expansion offers an efficient alternative to optimizing directly on the curved manifold of the Lie group by utilizing a linear recursive formulation. Because the primary computational overhead, evaluating the base propagators and local derivatives, is a shared prerequisite with standard first-order methods, the transition to higher-order approximations is computationally highly efficient. 
This structural efficiency makes the direct computation of both higher-order gradients and analytical Hessians computationally tractable. Consequently, the framework provides a scalable approach for navigating complex quantum control landscapes, helping to mitigate the convergence stalling often observed with standard first-order techniques and facilitating reliable convergence toward theoretical maximum fidelities.

\subsubsection{Reducing matrix multiplications using the Paterson-Stockmeyer protocol }

To explicitly illustrate the Paterson-Stockmeyer assembly \cite{PatersonStockmeyer1973}, consider a 25-term truncation ($M=25$) with an optimal base of $k=5$. We first compute the fundamental basis matrices $\{U^2, U^3, U^4, U^5\}$. Using this basis, we construct five distinct sub-polynomial blocks, denoted $B_j$ for $j \in \{0, 1, 2, 3, 4\}$, defined as
\begin{equation}
    B_j = c_{5j+5}U^5 + c_{5j+4}U^4 + c_{5j+3}U^3 + c_{5j+2}U^2 + c_{5j+1}U \quad ,
\end{equation}
where $c_n = (-1)^{n+1}/n$. Because all powers up to $U^5$ are already stored in memory, assembling each $B_j$ requires only scalar multiplication and matrix addition.
The full 25-term forward polynomial $P(U)$ is then evaluated by telescoping these blocks together, separated by the base multiplier $U^5$
\begin{equation}
    P(U) = ( ( ( B_4 \cdot U^5 + B_3 ) \cdot U^5 + B_2 ) \cdot U^5 + B_1 ) \cdot U^5 + B_0 \quad .
\end{equation}
This formulation clearly demonstrates the computational efficiency: 4 matrix multiplications are required to construct the initial basis up to $U^5$, and exactly 4 additional matrix multiplications link the 5 blocks together. This yields the full 25-order polynomial in just 8 matrix multiplications, compared to the 24 required by standard sequential evaluation. Along the same lines, should you want $100$ terms in the expansion  this would only require $18$ matrix multiplications. This reduces the dominant matrix-multiplication count and provides a more scalable evaluation strategy for high-order expansions.

\subsection{DNP resonances in the laboratory frame}

In this section, we address the use of the operator Fourier Sawtooth expansion to analytically establish DNP resonances in the laboratory frame - extending from the case presented in the main text. The major aspect here is that traditional time-ordered AHT and Floquet theory, as opposed to EEHT and the present derivation, both in regard to first (or low-order) theoretical evaluation and numerical evaluations based on effective Hamiltonians needs to transform into an interaction frame of dominant interactions. This is not needed here, which may be a distinct advantage in the search for new experimental methods.

\subsubsection{Hidden Symmetries: Time-Reversal and the $USp(4)$ Subgroup}
Although the class of experiments described below may represent only a small subset of the broader landscape of DNP sequences (and more generally dipolar recoupling experiments in MAS solid-state NMR), exploring symmetries to reduce the dimensionality of complex systems has always been a key aspect of physics. 

 For a basic DNP experiment aimed at transferring polarization from the electron to the nucleus using amplitude modulated MW irradiation along the $S_x$ axis with the control variable $\omega_1$, the propagator and its effective Hamiltonian argument can be expressed as
\begin{align}
    U &= \exp\left(-i \frac{\pi}{2}S_y\right)\exp(-i H t)\exp\left(i \frac{\pi}{2}S_y\right) \\
   H   &= \frac{B}{2} 2I_x S_z  + \omega_1 S_x + \omega_o S_z + \omega_{0I}I_z \quad ,
\end{align}
with same definition of parameters as used in the main text.
If we introduce a specific transformation matrix $J = \exp(i\pi(I_x + S_y))$ for this system, we observe a strict parity constraint. Applying $J$ to the Hamiltonian perfectly inverts the sign of the operators
\begin{align}
    J  H J^\dagger &= \exp[i\pi(I_x + S_y)] \left(\frac{B}{2} 2I_x S_z  + \omega_1 S_x + \omega_o S_z + \omega_{0I}I_z\right) \exp(-i\pi(I_x + S_y)) \nonumber \\
    &= -\left(\frac{B}{2} 2I_x S_z  + \omega_1 S_x + \omega_o S_z + \omega_{0I}I_z\right) = - H \quad .
\end{align}
Because the Hamiltonian is entirely real and Hermitian ($H = H^\dagger = H^T$), the relation $J H J^\dagger = -H$ is mathematically equivalent to $H^T J + J H = 0$. This specific identity is not merely an algebraic coincidence, it is the formal defining condition of the symplectic Lie algebra $\mathfrak{usp}(4)$.  Consequently, this relation serves as the definitive mathematical bridge demonstrating why the system's global dynamical evolution is permanently restricted to the $USp(4)$ subgroup. 

This specific condition means this class of DNP system belongs to a broader, fundamental class of anti-unitary  symmetries famously categorized in physics \cite{Dyson1962}. For the individual propagators in our sequence, this dictates that $\bar{U} = J U J^\dagger$, where the overbar denotes complex conjugation of the matrix elements, not to be confused with the conjugate transpose. 
Because the Hamiltonian is real ($\bar{H} = H$), complex conjugating the propagator yields $\bar{U} = \exp(iHt)$. Concurrently, applying the transformation $J \exp(-i H t) J^\dagger$ maps to $\exp(-i(JHtJ^\dagger))$. Substituting $JHJ^\dagger = -H$ demonstrates that both expressions evaluate to $\exp(i H t)$, thereby satisfying the anti-unitary relation $\bar{U} = J U J^\dagger$.

\vspace{1em}
\noindent \textbf{Group theoretical implications and sequence concatenation}

Crucially, because $J$ is unitary ($J^\dagger J = E$), this symmetry acts as a universal key that cascades through any product of basic sequence blocks. By inserting the identity between each propagator slice, we can prove that the overall macro-sequence natively inherits the exact same symmetry
\begin{equation}
     JU_m U_{m-1} \dots U_1J^\dagger = \bar{U}_m \bar{U}_{m-1} \dots \bar{U}_1 = \overline{U_m U_{m-1} \dots U_1} \quad .
\end{equation}
Because this parity is globally preserved, the sequence never explores the full $SU(4)$ group. Instead, the dynamics are strictly confined to the 10-dimensional compact symplectic subgroup $USp(4)$, governed by the $\mathfrak{usp}(4)$ Lie algebra.
From a geometric control perspective, this  confinement can also be understood through the system's Lie closure. Repeated commutation of the base generators $\{2I_xS_z, S_x, S_z, I_z\}$ does not span the full 15-dimensional $\mathfrak{su}(4)$ algebra, closely relating  to the reduced accessibility of operator space as defined by unitary bounds on spin dynamics \cite{UnitaryBounds_UNTIDT20061999}. Instead, the resulting Lie closure has  dimension  10, forming a subspace spanned exactly by the basis $\{I_z, S_x, S_y, S_z, 2I_xS_x, 2I_xS_y, 2I_xS_z, 2I_yS_x, 2I_yS_y, 2I_yS_z\}$. This 10-dimensional algebra is strictly isomorphic to $\mathfrak{usp}(4)$. The remaining five generators of $\mathfrak{su}(4)$ $\{I_x, I_y, 2I_zS_x, 2I_zS_y,2I_zS_z\}$) are explicitly excluded by the discrete time-reversal symmetry $JHJ^\dagger = -H$, a parity property that is strictly preserved under Lie brackets.

While the general $SU(4)$ group possesses a maximal rank of 3 (requiring three independent axes for rotation), $USp(4)$ has a maximal rank of 2. This theoretical constraint yields two major practical consequences for our DNP systems:
\begin{itemize}
    \item The eigenvalues for any overall sequence propagator $U$ within this class will always appear as $2$ complex conjugate pairs. As a side-note, these eigenvalues  can in fact be found analytically expressed as a function of  the trace of the propagator $U$. This means that EEHT \cite{EEHT,EEHT2} based on the Cayley-Hamilton \cite{Caley} formula can be used meaning everything becomes exact with no approximations involved opening up for further future investigations.
    \item The entire system operates by rotating around only two independent axes, rather than three.
\end{itemize}

\vspace{1em}
\noindent \textbf{Implications for the operator Fourier Sawtooth expansion}\\
This geometric confinement simplifies our operator Fourier Sawtooth analysis further. Because the effective generator $\log U$ is restricted to two independent axes, both axes can be fully identified simply by inspecting the linear $(U - U^\dagger)$ term of the expansion. Higher-order terms in the Sawtooth series do not introduce new orthogonal directions; they only scale the rotation angles along these two pre-determined axes.
Consequently, the exact matrix logarithm collapses into a bipartite sum
\begin{equation}
    \log U = \Phi_1(n)\hat{v}_1 + \Phi_2(n)\hat{v}_2 \quad .
\end{equation}
Note, if we introduce phase modulation into the control sequence  by incorporating $S_y$ operators into the Hamiltonian, the time-reversal parity is broken. The dynamical Lie algebra consequently expands to span the full $\mathfrak{su}(4)$ space, elevating the system's maximal rank to three. This makes a third independent rotation axis available, and the resulting Cartan subalgebra fundamentally mixes the isolated subspaces with the broader single-quantum transitions.
However, despite this geometric expansion into a fully coupled four-level landscape, the underlying objective of $S_z \rightarrow I_z$ polarization transfer remains bottlenecked by a bipartite exchange. The transfer must ultimately be mediated by the effective DNP coupling, which drives rotations specifically within the ZQ or DQ operator spaces. 
Consequently, while it no longer describes the exact global evolution of the system, projecting the dynamics onto the isolated two-level Rabi Figure of Merit (FOM) remains a  robust optimization strategy. Optimizing this specific FOM effectively forces the control algorithm to maximize the active transition amplitude within the relevant bipartite subspace, effectively decoupling the optimization objective from the broader, mixed dimensionality of the accessible $SU(4)$ Lie group.

\subsubsection{Two DNP blocks in the zero electron spin offset limit}

Coupling two DNP blocks in the absence of electron spin resonance offsets provides a straightforward path to analytical resonance conditions — a task that in the laboratory frame is cumbersome within the framework of standard Average Hamiltonian Theory (AHT).

Consider the total propagator composed of two back-to-back sequence blocks, $U = U_2 U_1$, expressed as
\begin{equation}
    U = \exp\left(-i \frac{\pi}{2}S_y\right)\exp\left[-i  \left(\frac{B}{2} 2 I_x S_z + \omega_1 S_x + \omega_{0I} I_z\right)t\right]\exp\left[-i \left(\frac{B}{2} 2 I_x S_z + \omega_2 S_x + \omega_{0I} I_z\right)t\right]\exp\left(i \frac{\pi}{2}S_y\right) \quad ,
\end{equation}
where $t$ represents the length of each of the two elements. A central advantage of the operator Fourier Sawtooth expansion over standard Magnus/AHT expansions \cite{Magnus,AHT} is that a complete operator audit of the effective Hamiltonian, $\log U$, is available directly in the laboratory frame at leading order. The leading-order term, $U - U^\dagger$, strictly establishes the full set of  axes that govern the dynamics. Higher-order terms serve exclusively to refine the scalar amplitudes along these pre-established axes, rather than generating new operator channels.
Consequently, evaluating the leading-order operator Fourier Sawtooth term provides a rigorous, closed-form, low-order analytical tool analogous to first-order AHT. For two-spin systems, this projection can be evaluated symbolically in computer algebra software (e.g., WOLFRAM MATHEMATICA \cite{mathematica}) in a fraction of a second.

In DNP,  polarization transfer requires promoting specific electron–nuclear coupling terms in the effective Hamiltonian while suppressing competing background channels. This is achieved by forcing either the $ZQ_z$ or $DQ_z$ coefficient to zero and safely ignoring the relatively small $B$ coupling. Projecting the leading-order operator Fourier Sawtooth expansion term onto these operator directions yields
\begin{align}
    \frac{\text{Tr}(\left(U - U^\dagger\right)  ZQ_z)}{\text{Tr}(ZQ_z^2)}  &= -4 i \sin\left[\frac{(\omega_1 + \omega_2 + 2  \omega_{0I})t}{2}\right] \quad , \\
    \frac{\text{Tr}(\left(U - U^\dagger\right)  DQ_z)}{\text{Tr}(DQ_z^2)} &=- 4i \sin\left[\frac{(2 \omega_{0I}-\omega_1-\omega_2)t}{2}\right] \quad .
\end{align}
Setting these projections to zero defines the exact resonance conditions for selective state transfer
\begin{align}
    \text{$ZQ_z$  Resonance:} \quad & (\omega_1 + \omega_2 + 2  \omega_{0I})t = 2n\pi, \quad (n \in \mathbb{Z}) \quad , \label{Eq:res1} \\
    \text{$DQ_z$  Resonance:} \quad & (2 \omega_{0I}-  \omega_1- \omega_2)t = 2n\pi, \quad (n \in \mathbb{Z}) \quad . \label{Eq:res2}
\end{align}
Extending this leading-order Fourier Sawtooth audit to $N$-block couplings reveals systematic recurring resonance patterns. However, the two-block formulation above establishes the core algebraic mechanics. The resonances in Eqs. (\ref{Eq:res1}) and (\ref{Eq:res2}) is identical to those of the BEAM experiment \cite{BEAM}. This experiment may be realized with amplitude modulation with identical timing for the two elements as given in the resonance conditions above, or recast as time-modulation with the two elements having the sample absolute amplitude but different timings as described in Fig. S6. This figure illustrates convergence of FAST-EHT with different expansion orders relative to the exact solution for the time-modulated (i.e., BEAM) experiment.

\subsubsection{Two DNP blocks including electron spin offset }

In the ideal limit with no electron spin offset, the ZQ sequence executes a pure $\pi$-rotation in the ZQ subspace to achieve complete polarization transfer from the electron ($S_z$) to the nucleus ($I_z$). Introducing an electron spin offset term ($ \Delta\omega_S S_z$) disrupts this symmetry by generating a non-vanishing ZQ$_z$ coefficient in the effective Hamiltonian. This tilts the overall rotation axis away from the ZQ plane, preventing a clean polarization transfer. In this case the propagator including electron spin offset can be described as 
\begin{multline}
      U = \exp\left(-i \frac{\pi}{2}S_y\right)\exp\left[-i \left(\frac{B}{2} 2 I_x S_z + \omega_1 S_x+ \Delta\omega_S S_z + \omega_{0I} I_z\right)t\right]\cdot\\\exp\left[-i \left(\frac{B}{2} 2 I_x S_z + \omega_2 S_x +\Delta\omega_S S_z+ \omega_{0I} I_z\right)t\right)\exp\left(i \frac{\pi}{2}S_y\right) .
\end{multline}
Closed-form symbolic evaluation of the effective Hamiltonian now becomes longer. Therefore, to evaluate the robustness of the selective polarization transfer, we transition to a strictly numerical framework. By fixing the pulse parameters to fulfill the primary ZQ resonance condition established in the previous section
and incorporating the $ \Delta\omega_S S_z$ offset, we evaluate  $\log U$ established via the FAST-EHT expansion for various orders as shown in Fig. \ref{Fig:fig14}. For good order, we have also included the exact effective Hamiltonian calculated via the conventional matrix logarithm. 
 The projection onto the target axis $ZQ_z$ and $ZQ$ plane allows us to directly visualize how the effective coefficient deviates  as the offset $\Delta\omega_S$ increases, in turn reducing the effectiveness of the ZQ channel.
A similar analysis can be conducted for the DQ channel.

\subsubsection{Analytical gradient derivation for the FOM function}

In this section, we derive the analytical gradient of the Figure of Merit (FOM) using the standard basis $\{I_q, S_q, 2 I_q S_q\}$ with $q \in \{x,y,z\}$ which is an orthonormal basis.  We begin by defining the projected effective Hamiltonian coefficients, introducing the integrated shorthand notation $\Omega_q = \, \omega_{ZQ_q}t_m $, alongside the derivative of the exact matrix logarithm
\begin{eqnarray}
  \Omega_q &=&\text{Im} \left[ \frac{\text{Tr}(\log U  ZQ_q)}{\text{Tr}(ZQ_q^2)}\right] \quad , \quad q \in \{x,y,z\} \quad , \\
G_i &=& \frac{\partial \log U}{\partial c_i}  \quad.
 \end{eqnarray}
Notably, for a given truncation of the operator Fourier Sawtooth series, the FAST-EHT algorithm directly outputs both the  matrix logarithm, $\log U$, and its analytical derivative, $G_i$, with respect to control variable $c_i$.  

For $n$ repetitions of the basic building block, the FOM expression, $\epsilon(B, L)$, is given as
 \begin{equation}
   \epsilon(\mathcal{B}, \mathcal{L}) = \left( \frac{\mathcal{B}^2}{\mathcal{B}^2 + \mathcal{L}^2} \right) \sin^2 \left( \frac{n}{2} \sqrt{\mathcal{B}^2 + \mathcal{L}^2} \right) \quad ,
    \label{Eq:FOM}
\end{equation}
with the effective field amplitudes $\mathcal{B}$ and $\mathcal{L}$ defined according to
\begin{eqnarray}
    \mathcal{B} &=& \sqrt{\Omega_x^2+\Omega_y^2} \quad , \\
   \mathcal{L} &=& | \Omega_z | \quad ,
\end{eqnarray}
alongside the auxiliary angle $\theta$ defined as
\begin{equation}
     \theta = \frac{n}{2} \sqrt{\mathcal{B}^2 + \mathcal{L}^2} \quad.
\end{equation}
The gradient of the FOM expression with respect to a control variable $c_i$ is obtained via the chain rule
\begin{equation}
  \frac{\partial \epsilon}{\partial c_i} =  \frac{\partial \epsilon}{\partial \mathcal{B}} \cdot \frac{\partial \mathcal{B}}{\partial c_i}  +  \frac{\partial \epsilon}{\partial \mathcal{L}} \cdot \frac{\partial \mathcal{L}}{\partial c_i}  \quad .
\end{equation}
Evaluating the standard partial derivatives of $\epsilon$ with respect to $\mathcal{B}$ and $\mathcal{L}$ yields
\begin{eqnarray}
     \frac{\partial \epsilon}{\partial \mathcal{B}} &=& \frac{2 \mathcal{B} \mathcal{L}^2}{(\mathcal{B}^2 + \mathcal{L}^2)^2} \sin^2(\theta) + \frac{n \mathcal{B}^3}{2  (\mathcal{B}^2 + \mathcal{L}^2)^{3/2}} \sin(2\theta) \quad , \\
     \frac{\partial \epsilon}{\partial \mathcal{L}} &=& -\frac{2 \mathcal{B}^2 \mathcal{L}}{(\mathcal{B}^2 + \mathcal{L}^2)^2} \sin^2(\theta) + \frac{n \mathcal{B}^2 \mathcal{L}}{2 (\mathcal{B}^2 + \mathcal{L}^2)^{3/2}} \sin(2\theta) \quad .
\end{eqnarray}
\\ 
The operator Fourier Sawtooth approach demonstrates its strength here, as exact analytical derivatives of the truncated $\log U$ expansion emerge natively from the algorithm using only standard matrix multiplications. While Fréchet derivatives of $\log U$ can in principle also be obtained via augmented block-matrix (Van Loan–type) constructions or eigendecomposition, and alternative workflows often fall back on costly finite-difference approximations, those methods either scale unfavorably with the number of optimization parameters (requiring repeated doubled-matrix logarithm evaluations) or introduce eigenvalue-degeneracy sensitivities. By contrast, differentiating the FAST-EHT matrix polynomial is fast and numerically stable. Noteworthy, because the analytical gradient is the exact derivative of the evaluated finite-$N$ series itself, the objective function and its gradient remain strictly consistent to machine precision.

Determining the derivatives of $\mathcal{B}$ and $\mathcal{L}$ requires the derivative of $\log U$ with respect to the control variables
\begin{equation}
      \frac{\partial \Omega_q  }{\partial c_i}=\text{Im} \left[ \frac{\text{Tr}(G_i \cdot ZQ_q)}{\text{Tr}(ZQ_q^2)}\right]    \quad , \, q \in \{x,y,z\} \quad .
     \end{equation}
   Applying this formulation to our effective field variables gives
\begin{eqnarray}
      \frac{\partial \mathcal{B}}{\partial c_i} &=& \frac{1}{\mathcal{B}} \left(  \Omega_x \frac{\partial \Omega_x}{\partial c_i} +\Omega_y \frac{\partial \Omega_y}{\partial c_i} \right) \quad , \\
      \frac{\partial \mathcal{L}}{\partial c_i} &=& \text{sgn} \, \Omega_z \frac{\partial \Omega_z}{\partial c_i} \quad .
     \end{eqnarray}
     Substituting these expressions back into the initial chain rule provides the final assembly of the analytical gradient.
 
By avoiding finite-difference approximations, this analytical formulation significantly accelerates the gradient evaluation of the FOM function, providing direct access to derivatives within the Lie algebra of the effective Hamiltonian. Moreover, the recursive structure of the operator Fourier Sawtooth expansion is not limited to first-order gradients: it extends naturally to the Hessian and higher-order derivatives within the same framework. Having direct access to these derivatives provides a flexible foundation for pulse-sequence design, supporting both standard gradient-based algorithms and second-order optimization routines.

\subsection{Supplementary parameters for figures}

\subsubsection{SU(4) propagator  for Figure \ref{Fig:Fejer}}
The propagator for the calculations in Fig. \ref{Fig:Fejer} is given as:
\begin{equation}
U = \begin{pmatrix}
0.5115 - 0.0815i & -0.0738 - 0.0288i & 0.3040 + 0.7752i & 0.1505 - 0.0973i \\
-0.0958 + 0.3524i & 0.2051 - 0.4132i & 0.2275 + 0.1572i & -0.7587 - 0.0426i \\
-0.3198 + 0.3504i & -0.5481 - 0.4351i & 0.1956 - 0.0106i & 0.3671 - 0.3349i \\
0.3026 + 0.5309i & 0.5390 + 0.0277i & 0.3226 - 0.2963i & 0.3766 - 0.0411i
\end{pmatrix} \quad .
\end{equation}

\subsubsection{SU(4) propagator and exact Hamiltonian for Figure \ref{Fig:fig3}}
The propagator for the calculation in Fig. \ref{Fig:fig3} is given as:
\begin{equation}
U = \begin{pmatrix}
0.1144 - 0.7648i & 0.0753 - 0.2737i & -0.2892 + 0.0473i & -0.4656 + 0.1368i \\
-0.1330 - 0.0381i & 0.1974 - 0.7310i & 0.0349 + 0.2290i & 0.3523 - 0.4793i \\
-0.3148 - 0.5124i & 0.0984 + 0.3697i & 0.4547 - 0.3091i & 0.1266 - 0.4168i \\
-0.0300 + 0.1425i & 0.4361 + 0.0976i & 0.4788 + 0.5736i & -0.4699 - 0.0089i
\end{pmatrix} \quad.
\end{equation}
The thin black lines in the figure being equal to  the exact effective Hamiltonian coefficients are given by:
\begin{equation}
\begin{aligned}
\{I_x,\, I_y,\, I_z\} &= \{-1.2105,\, -0.1843,\, -1.8093\}, \\
\{S_x,\, S_y,\, S_z\} &= \{-0.5087,\, -0.5783,\, -1.0961\}, \\
\{2I_x S_x,\, 2I_x S_y,\, 2I_x S_z\} &= \{1.3998,\, -0.2328,\, 0.4582\}, \\
\{2I_y S_x,\, 2I_y S_y,\, 2I_y S_z\} &= \{-0.8843,\, -0.0381,\, 0.5564\}, \\
\{2I_z S_x,\, 2I_z S_y,\, 2I_z S_z,\, E\} &= \{-0.1508,\, 1.5340,\, 0.8070,\, 0\}.
\end{aligned}
\end{equation}

\newpage 

\section{Supplementary Figures}

The section contains six figures. The first five, Figs. S1 - S5, providing effective Hamiltonian analysis, as in main text Fig. 10, for the other five pulse sequences analysed in main text Fig. 9. The last figure, Fig. S6,  relates to the discussion in Supplementary Text Section 5.c.

 \begin{figure}[H]
    \centering
    \includegraphics[width=0.85\linewidth]{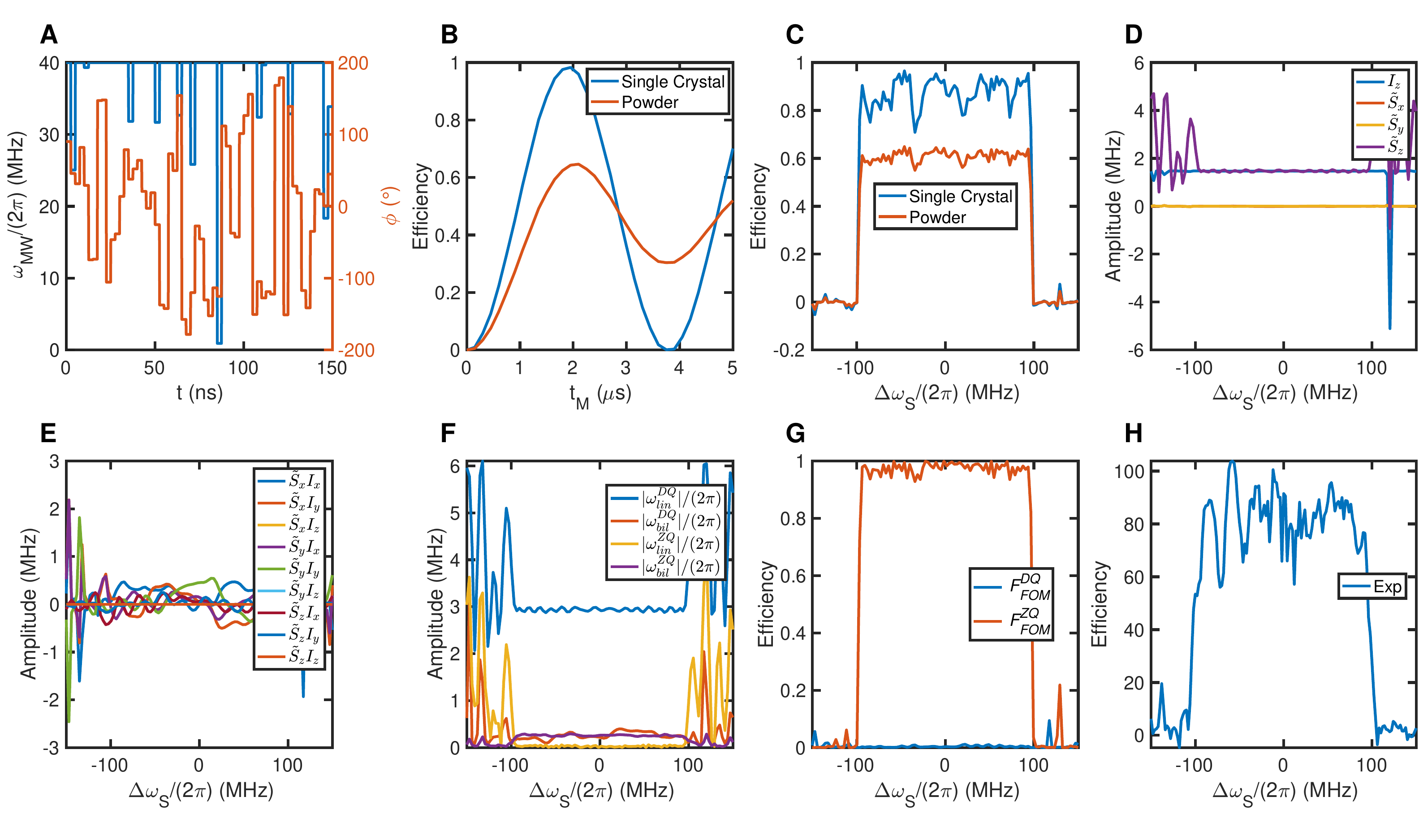}
    \caption{\textbf{Analysis of the $S_x$ $\rightarrow$ $I_z$ transfer FAST-EHT-192xz  pulsed DNP  experiment.} \textbf{(A)} Amplitudes and phases of 150 ns pulse sequence element. \textbf{(B)} Density operator calculated DNP transfer efficiency as function of total contact time $t_M = M t_m$ (maximum for $M$ = 13). \textbf{(C)} Density operator calculated offset profile. \textbf{(D-F)} Amplitude of linear and bilinear components in the effective Hamiltonian for a single pulse sequence element. \textbf{(G)} Calculation of figure-of-merit (FOM) function using the Hamiltian projections in (D-F). \textbf{(H)} Experimental offset profile.     }
    \label{Fig:fig_DNPxz1}
\end{figure}

 \begin{figure}
    \centering
    \includegraphics[width=0.85\linewidth]{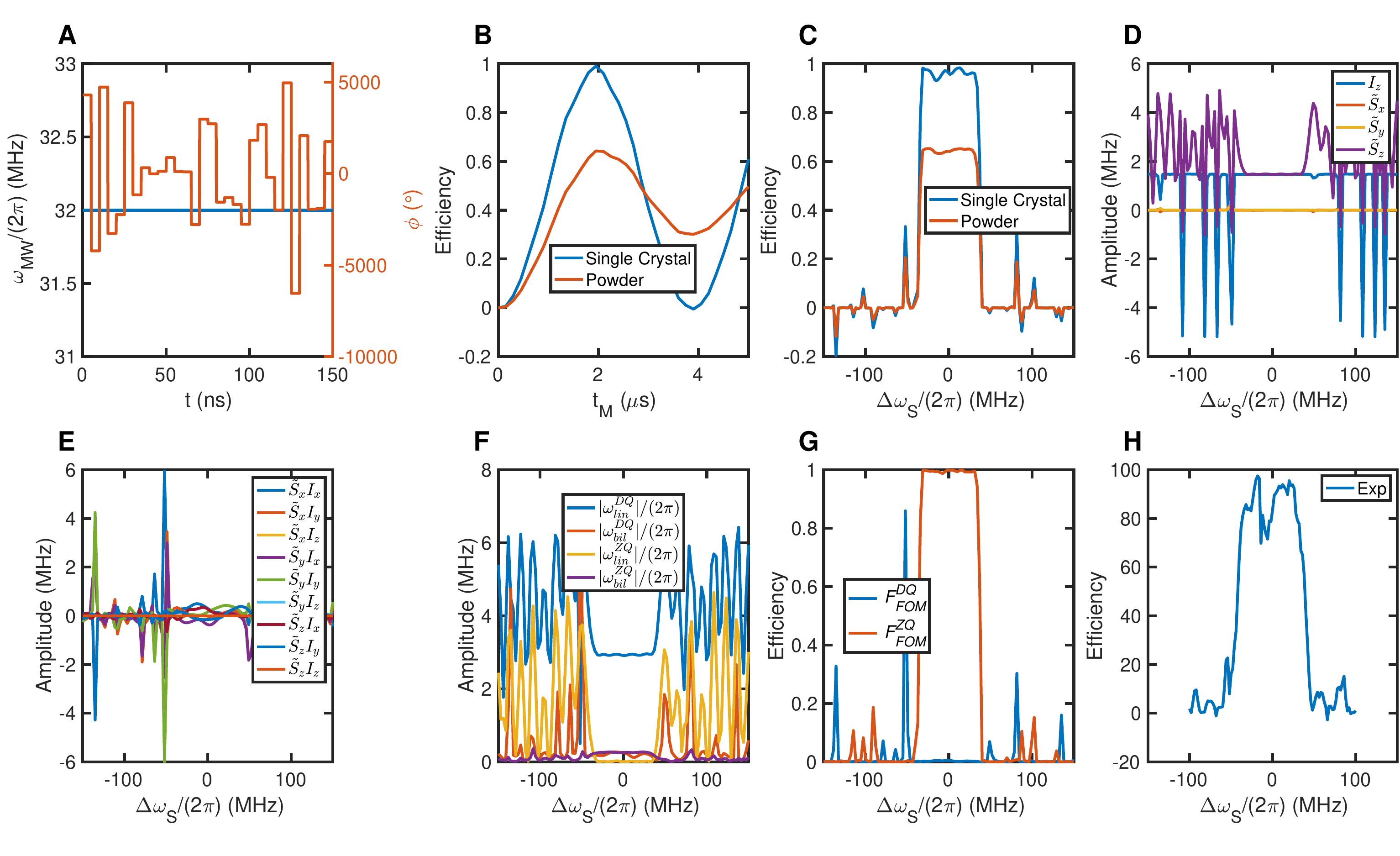}
    \caption{\textbf{Analysis of the $S_x$ $\rightarrow$ $I_z$ transfer FAST-EHT-64xz  pulsed DNP  experiment.} \textbf{(A)} Amplitudes and phases of 150 ns pulse sequence element. \textbf{(B)} Density operator calculated DNP transfer efficiency as function of total contact time $t_M = M t_m$ (maximum for $M$ = 13). \textbf{(C)} Density operator calculated offset profile. \textbf{(D-F)} Amplitude of linear and bilinear components in the effective Hamiltonian for a single pulse sequence element. \textbf{(G)} Calculation of figure-of-merit (FOM) function using the Hamiltian projections in (D-F). \textbf{(H)} Experimental offset profile.     }
    \label{Fig:fig_DNPxz2}
\end{figure}

 \begin{figure}
    \centering
    \includegraphics[width=0.85\linewidth]{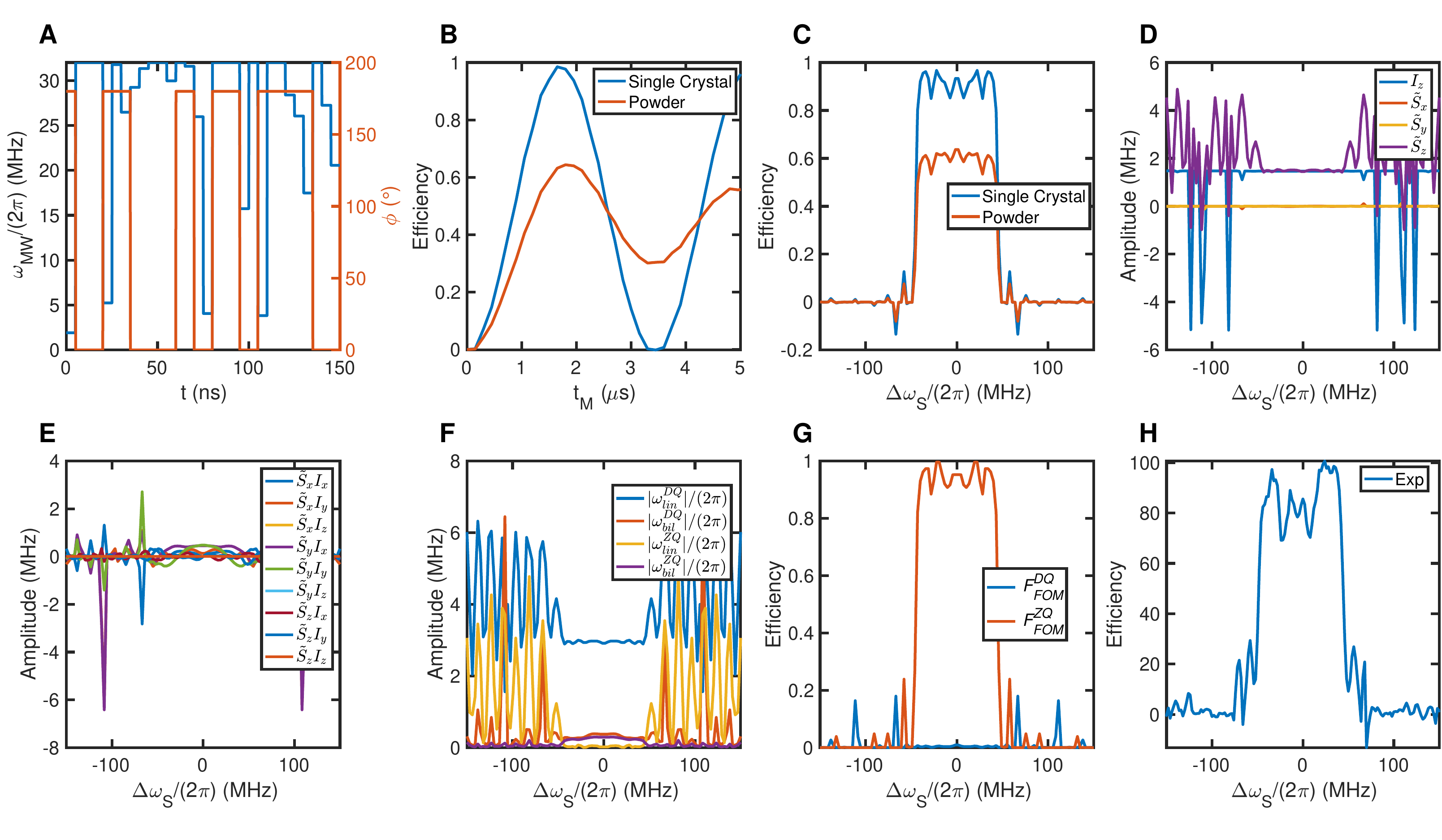}
    \caption{\textbf{Analysis of the $S_x$ $\rightarrow$ $I_z$ transfer cRW-OPT1 \cite{rCW_EEHT_DNP} pulsed DNP  experiment.} \textbf{(A)} Amplitudes and phases of 150 ns pulse sequence element. \textbf{(B)} Density operator calculated DNP transfer efficiency as function of total contact time $t_M = M t_m$ (maximum for $M$ = 13). \textbf{(C)} Density operator calculated offset profile. \textbf{(D-F)} Amplitude of linear and bilinear components in the effective Hamiltonian for a single pulse sequence element. \textbf{(G)} Calculation of figure-of-merit (FOM) function using the Hamiltian projections in (D-F). \textbf{(H)} Experimental offset profile.     }
    \label{Fig:fig_DNPxz3}
\end{figure}

\begin{figure}
    \centering
    \includegraphics[width=0.85\linewidth]{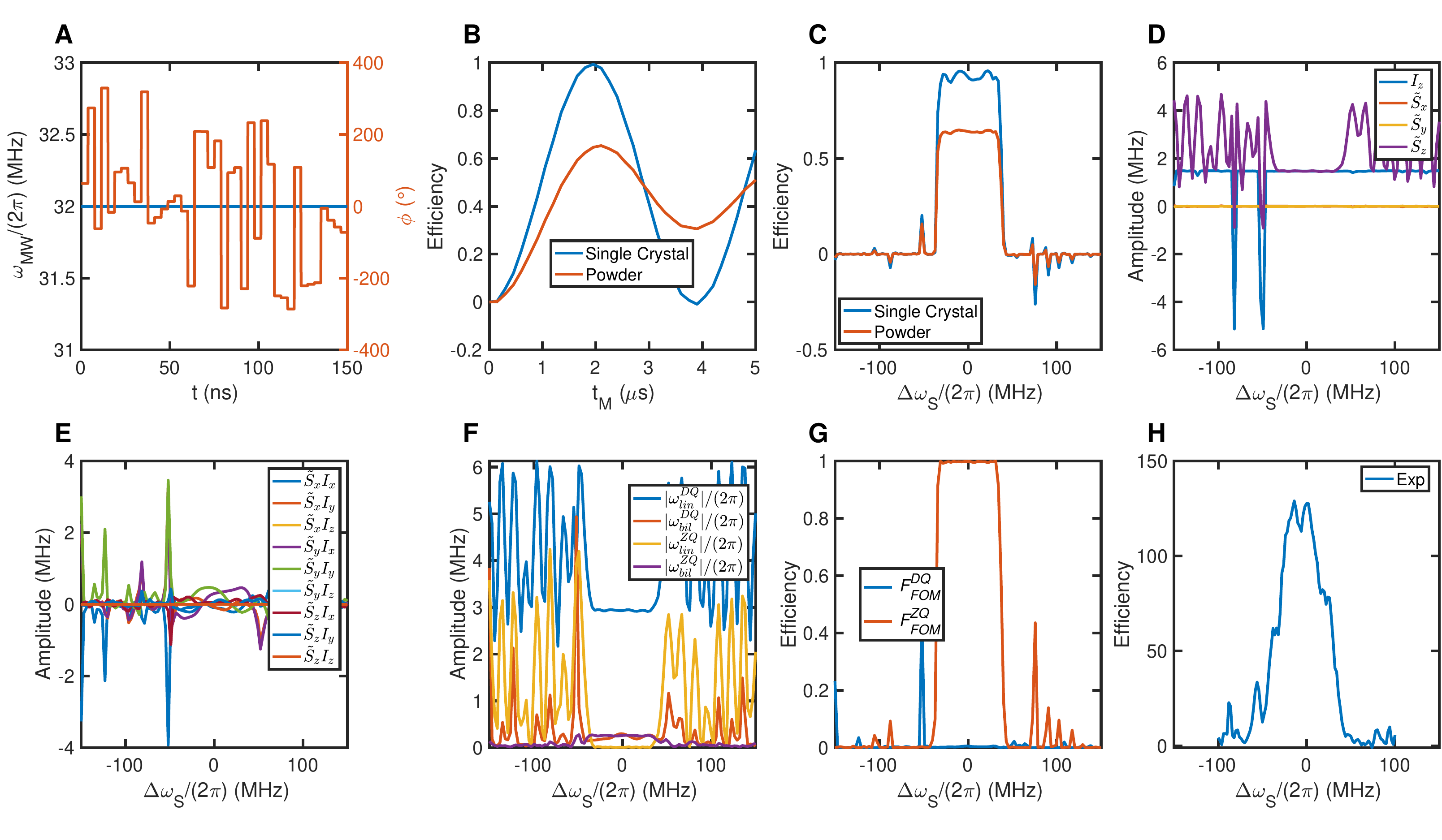}
    \caption{\textbf{Analysis of the $S_z$ $\rightarrow$ $I_z$ transfer FAST-EHT-64zz  pulsed DNP  experiment.} \textbf{(A)} Amplitudes and phases of 150 ns pulse sequence element. \textbf{(B)} Density operator calculated DNP transfer efficiency as function of total contact time $t_M = M t_m$ (maximum for $M$ = 13). \textbf{(C)} Density operator calculated offset profile. \textbf{(D-F)} Amplitude of linear and bilinear components in the effective Hamiltonian for a single pulse sequence element. \textbf{(G)} Calculation of figure-of-merit (FOM) function using the Hamiltian projections in (D-F). \textbf{(H)} Experimental offset profile.     }
    \label{Fig:fig_DNPzz2}
\end{figure}

 \begin{figure}
    \centering
    \includegraphics[width=0.85\linewidth]{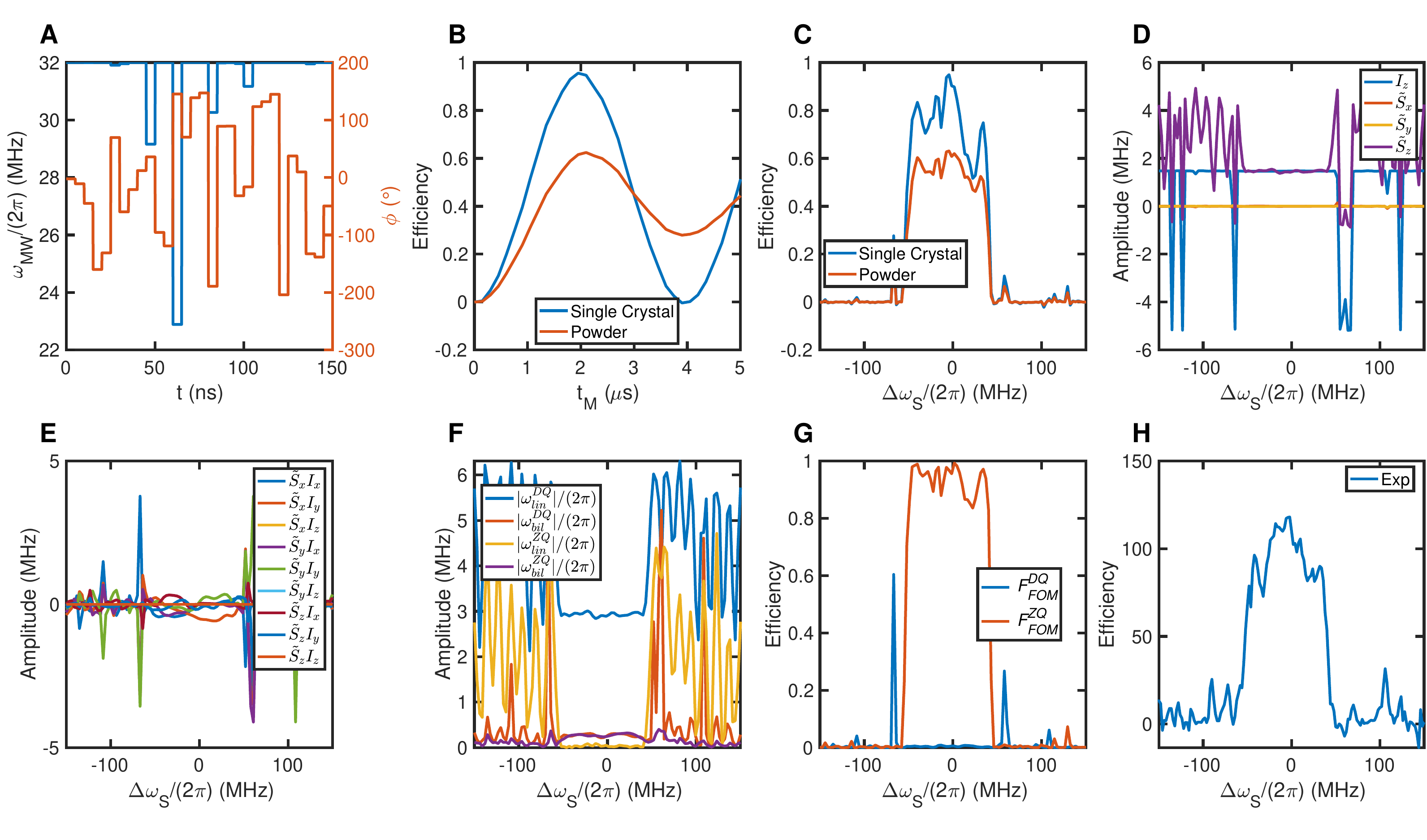}
    \caption{\textbf{Analysis of the $S_z$ $\rightarrow$ $I_z$ transfer LOOP \cite{LOOP_Carvalho:2026aa} pulsed DNP  experiment.} \textbf{(A)} Amplitudes and phases of 150 ns pulse sequence element. \textbf{(B)} Density operator calculated DNP transfer efficiency as function of total contact time $t_M = M t_m$ (maximum for $M$ = 13). \textbf{(C)} Density operator calculated offset profile. \textbf{(D-F)} Amplitude of linear and bilinear components in the effective Hamiltonian for a single pulse sequence element. \textbf{(G)} Calculation of figure-of-merit (FOM) function using the Hamiltian projections in (D-F). \textbf{(H)} Experimental offset profile.     }
    \label{Fig:fig_DNPzz3}
\end{figure}

\begin{figure}
    \centering
    \includegraphics[width=0.75\linewidth]{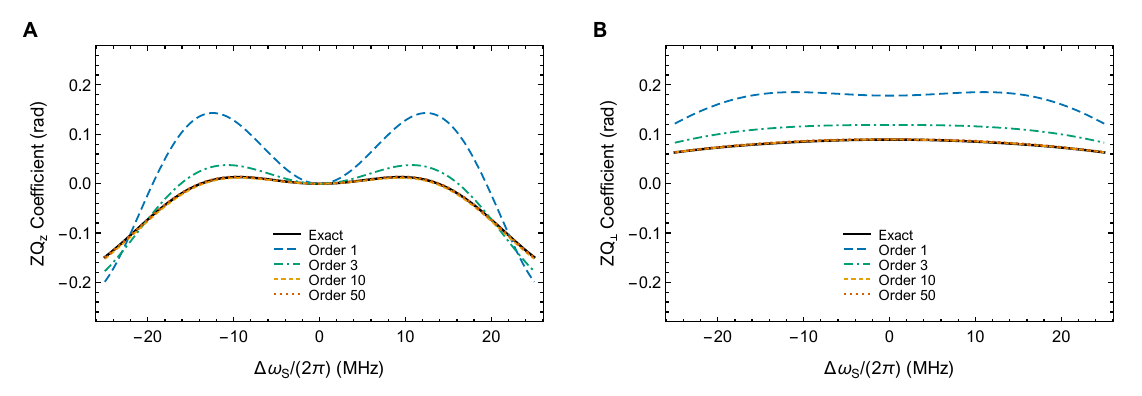}
    \caption{
    Convergence of FAST-EHT (expansion orders $N$ = 1, 3, 10, and 50) to the exact effective longitudinal $ZQ_z$ (\textbf{A}) and transverse $ZQ_\perp$ (\textbf{B}) phases per two-block cycle versus electron spin offset $\Delta\omega_S / 2\pi$. Simulated for a constant-amplitude, time-modulated two-block sequence with $\omega_1/(2\pi) = -32\text{ MHz}$, $\omega_2/(2\pi) = 32\text{ MHz}$, $\omega_{0I}/(2\pi) = 14.8\text{ MHz}$, and $B/(2\pi) = -1.27\text{ MHz}$. Block durations are set to $\tau_1 = 20.0\text{ ns}$ and $\tau_2 = 28.72\text{ ns}$ (cycle duration $T = 48.72\text{ ns}$), satisfying the $n_{\text{res}} = 1$ zero-quantum resonance condition $\omega_1\tau_1 + \omega_2\tau_2 + \omega_{0I}(\tau_1 + \tau_2) = 2\pi$. Because repeating the cycle $m$ times scales $ZQ_\perp$ and $ZQ_z$ identically, their single-cycle ratio directly fixes the maximum transfer efficiency. Here, $ZQ_\perp$ peaks at $\approx 0.089\text{ rad}$ per cycle on resonance ($\sim 0.29\text{ MHz}$, requiring $N \approx 35$ cycles for a $\pi$ transfer): transfer remains highly efficient across the compensated region ($|\Delta\omega_S/2\pi| \lesssim 15\text{ MHz}$, where $|ZQ_z| \ll ZQ_\perp$), drops to $50\%$ once $|ZQ_z|$ matches $ZQ_\perp$ at $|\Delta\omega_S/2\pi| \approx 20\text{ MHz}$ ($40\text{ MHz}$ total bandwidth), and is truncated beyond this threshold.
    }
    \label{Fig:fig14}
\end{figure}

\newpage
\section{Supplementary Tables}

In this section, we provide pulse sequences parameters for FAST-EHT optimal control derived pulse sequences as described in the main text.

\subsection{SORDOR inversion pulses}
\label{S11}

Below is given the RF phases (in degrees) for the FAST-EHT effective Hamiltonian optimized SORDOR inversion pulses (rf amplitude 10 kHz) presented in main text Figure 8.

{\tiny\renewcommand{\arraystretch}{0.8}
\setlength{\tabcolsep}{3pt}
\begin{longtable}{r|rrrrrr}
\caption{Pulse phases (in degrees) for FAST-EHT effective Hamiltonian optimal control designed SORDOR inversion pulses. All pulses use 10 kHz RF field strength. The pulse sequences are labeled by the length of the pulse sequence in $\mu$s and in parenthesis the targeted offset bandwidth in kHz. Each pulse has a time stamp going from 0 to the length of the pulse sequence in steps of 1 $\mu$s for pulse sequences of length 300, 1200, 1800, and 2700 $\mu$s or 2 $\mu s$ for the sequences with length 600 $\mu$s.}\label{tab:supp}\\
\hline
n & 300 $\mu$s (40 kHz) &  600 $\mu$s (120 kHz)  & 600 $\mu$s (160 kHz) & 1200 $\mu$s (400 kHz) & 1800 $\mu$s (500 kHz)& 2700 $\mu$s (600 kHz) \\
\hline
\endfirsthead
\multicolumn{7}{l}{\textit{(continued)}}\\
\hline
n & 300 $\mu$s (40 kHz) &  600 $\mu$s (120 kHz)  & 600 $\mu$s (160 kHz) & 1200 $\mu$s (400 kHz) & 1800 $\mu$s (500 kHz)& 2700 $\mu$s (600 kHz) \\
\hline
\endhead
\hline
\multicolumn{7}{r}{\textit{continued on next page}}\\
\endfoot
\hline
\endlastfoot
1 & 39.508993 & -213.848991 & -77.891469 & -4.236213 & 71.993553 & 80.607099 \\
2 & 33.646804 & 21.105737 & 134.747804 & 141.786150 & -115.650429 & -63.481151 \\
3 & 25.751329 & -33.270573 & 110.046853 & -132.166898 & 56.088695 & -236.844925 \\
4 & 16.051642 & 282.085021 & 311.504624 & -20.919043 & 11.836818 & 21.079711 \\
5 & 363.910548 & 181.256164 & 328.385075 & 39.162798 & 167.523205 & 249.215101 \\
6 & -10.747468 & -200.881753 & -191.905664 & -186.659825 & -43.070761 & 87.339839 \\
7 & -26.904394 & 116.943443 & 126.322009 & -157.258071 & 29.743473 & 15.136874 \\
8 & 317.072167 & 6.602506 & 255.172025 & 5.127467 & 109.715664 & -104.500628 \\
\end{longtable}
}

\subsection{DNP pulse sequences}
\label{S12}

{\tiny\renewcommand{\arraystretch}{0.8}
\setlength{\tabcolsep}{3pt}
\begin{longtable}{r|rr|rr|rr|rr}
\caption{Pulse amplitudes (Amp, in MHz) and phases (Phase, in degrees) for the sequences FAST-EHT $S_x$ $\to$ $I_z$ (xz) and $S_z$ $\to$ $I_z$ transfers optimized to cover an electron spin offset span (in MHz) marked by the number in the sequence name (in parenthesis is given the label used in main text Fig. 9b). All pulse sequence elements has a length of 150 ns, and are repeated $M$ times to achieve maximum transfer ($M$ depends on the hyperfine coupling, in the present study $M$ is in the order of 13-15). We note that the pulse sequences experimentally provides higher bandwidth than optimized for (e.g., around 200 MHz for the 192 MHz sequences), see Fig. 9 in main text.}\label{tab:amplphase}\\
\hline
  & \multicolumn{2}{c|}{FAST-EHT-192xz (xz1)} & \multicolumn{2}{c|}{FAST-EHT-64xz  (xz2)} & \multicolumn{2}{c|}{FAST-EHT-192zz (zz1)} & \multicolumn{2}{c}{FAST-EHT-64zz (zz2)} \\
n & Amp (MHz) & Phase ($^\circ$) & Amp (MHz) & Phase ($^\circ$) & Amp (MHz) & Phase ($^\circ$) & Amp (MHz) & Phase ($^\circ$) \\
\hline
\endfirsthead
\multicolumn{9}{l}{\textit{(continued)}}\\
\hline
  & \multicolumn{2}{c|}{FAST-EHT-192xz (xz1)} & \multicolumn{2}{c|}{FAST-EHT-64xz  (xz2)} & \multicolumn{2}{c|}{FAST-EHT-192zz (zz1)} & \multicolumn{2}{c}{FAST-EHT-64zz (zz2)}  \\
n & Amp (MHz) & Phase ($^\circ$) & Amp (MHz) & Phase ($^\circ$) & Amp (MHz) & Phase ($^\circ$) & Amp (MHz) & Phase ($^\circ$) \\
\hline
\endhead
\hline
\multicolumn{9}{r}{\textit{continued on next page}}\\
\endfoot
\hline
\endlastfoot
1 & 40.00 & 90.02 & 32.00 & 4292.95 & 16.89 & 165.60 & 32.00 & 63.46 \\
2 & 25.04 & 45.54 & 32.00 & -4221.54 & 40.00 & -137.29 & 32.00 & 273.54 \\
3 & 40.00 & 31.26 & 32.00 & 4726.12 & 40.00 & -155.04 & 32.00 & -62.77 \\
4 & 40.00 & 81.89 & 32.00 & -3271.25 & 38.09 & 143.38 & 32.00 & 328.94 \\
5 & 39.31 & 29.09 & 32.00 & -2242.47 & 40.00 & 88.19 & 32.00 & -16.57 \\
6 & 40.00 & -74.48 & 32.00 & 3865.86 & 37.94 & -169.06 & 32.00 & 95.31 \\
7 & 40.00 & -73.56 & 32.00 & -1159.71 & 40.00 & -24.91 & 32.00 & 105.90 \\
8 & 40.00 & 147.03 & 32.00 & 319.36 & 40.00 & -25.82 & 32.00 & 64.98 \\
\end{longtable}
}
\clearpage

\subsection{Experimental DNP Pulse Sequence Parameters}
\label{S33}

{\tiny\renewcommand{\arraystretch}{0.8}
\setlength{\tabcolsep}{3pt}
\begin{longtable}{r|r|r}
\caption{Experimentally optimized contact times (ns) and peak MW field strengths (MHz), where the peak field strength denotes the maximum amplitude of the scaled optimized waveform. Nominal (unscaled) MW field strengths values are given in parentheses.}\label{tab:conmw}\\
\hline
 Sequence & $t_\text{contact}$ (ns) & $\omega_\text{MW}/(2\pi)$ (MHz) \\
 \hline
 NOVEL & 900& 15.1(14.8)\\
 CRW-OPT1 & 1050& 34.9 (32.0)\\
 LOOP  & 1350& 32.1 (32.0)\\
 FAST-EHT-192xz (xz1) & 900& 44.5 (40.0)\\
 FAST-EHT-64xz (xz2) & 1050& 32.1 (32.0)\\
 FAST-EHT-192zz (zz1)  & 900& 34.9 (40)\\
 FAST-EHT-64zz (zz2)& 1050 & 33.5 (32.0)\\
\hline
\endlastfoot
\end{longtable}
}

  \renewcommand{\refname}{Supplementary References}  

\putbib
\end{bibunit}


\end{document}